\documentclass[aps,prxquantum,twocolumn,superscriptaddress,floatfix,longbibliography]{revtex4-2}

\usepackage{amsmath,amssymb,amsthm}
\usepackage{mathtools}
\usepackage{physics}
\usepackage{dsfont}
\usepackage{graphicx}
\usepackage{algpseudocode}
\usepackage[T1]{fontenc}
\usepackage[hidelinks]{hyperref}
\makeatletter\let\auto@bib@innerbib\relax\makeatother

\theoremstyle{plain}
\newtheorem{theorem}{Theorem}
\newtheorem{lemma}[theorem]{Lemma}
\newtheorem{corollary}[theorem]{Corollary}
\theoremstyle{definition}
\newtheorem{definition}[theorem]{Definition}
\newtheorem{problem}{Problem}

\newcommand{\N}{\mathbb{N}}
\newcommand{\calO}{\mathcal{O}}
\newcommand{\calV}{\mathcal{V}}
\newcommand{\calK}{\mathcal{K}}
\newcommand{\tO}{\widetilde{\mathcal{O}}}
\newcommand{\eps}{\varepsilon}

\newcommand{\Upsi}{U_\psi}
\newcommand{\xj}{x_j}
\newcommand{\Ngrid}{N}
\newcommand{\hc}[1]{\mathcal{A}_{#1}}
\newcounter{algorithm}
\renewcommand{\thealgorithm}{\arabic{algorithm}}
\newcommand{\algcaption}[2]{%
  \refstepcounter{algorithm}\label{#2}%
  {\small\textbf{Algorithm~\thealgorithm:} #1\par}%
  \vspace{2pt}\hrule\vspace{4pt}}

\begin{document}

\title{Efficient Quantum Legendre Readout of Differentiable Functions and Applications to Partial Differential Equations}

\author{David Aguirre}
\affiliation{Department of Physical Chemistry, University of the Basque Country UPV/EHU, Apartado 644, 48080 Bilbao, Spain}
\affiliation{BCAM - Basque Center for Applied Mathematics, Mazarredo, 14 E48009 Bilbao, Basque Country - Spain}

\author{Mikel Sanz}
\affiliation{Department of Physical Chemistry, University of the Basque Country UPV/EHU, Apartado 644, 48080 Bilbao, Spain}
\affiliation{BCAM - Basque Center for Applied Mathematics, Mazarredo, 14 E48009 Bilbao, Basque Country - Spain}
\affiliation{EHU Quantum Center, University of the Basque Country UPV/EHU, Apartado 644, 48080 Bilbao, Spain}

\begin{abstract}
Quantum algorithms for partial differential equations are among the most
promising applications of fault-tolerant quantum computers. Since they usually
encode the solution in the amplitudes of an $n$-qubit state, reading it out by
sampling requires a number of measurements exponential in $n$, which can cancel
the speedup. Although the solution is unknown before the readout, its
regularity can often be predicted from the problem itself, without solving it.
Using only this a priori information, we introduce quantum Legendre readout
(QLR), which approximately reconstructs the solution from its overlaps with
quantum states encoding Legendre polynomials. For a complex-valued function
sampled on a uniform grid of $2^{n}$ points, whose $k$-th derivative has
bounded variation, QLR returns an $\eps$-approximation with
$\tO(\eps^{-1-3/(2k+1)})$ queries to the solver in the 2-norm and
$\tO(\eps^{-1-5/(2k-1)})$ in the uniform norm, using $\calO(n+\log\eps^{-1})$
ancillas in both cases.
Unlike other efficient methods in the literature, QLR requires no periodicity,
sign or particular boundary conditions. It extends to functions of $d$
variables with square-integrable mixed derivatives of order $k$, using
$\tO(k^{3d/2}\eps^{-1-3/(2k)})$ queries and $\calO(dn+\log\eps^{-1})$
ancillas. The exponent of $\eps$ is thus independent of the dimension $d$, whereas the
best previously proved exponent grows linearly with it. Finally, we test QLR on
published three-dimensional direct numerical simulations of three wall-bounded
turbulent flows (channel, Couette and duct), at Reynolds numbers up to
$Re_\tau=5186$. These are canonical models of the turbulence that causes
friction drag on vehicles and in pipelines. To read their mean velocities, QLR
needs at least $130$ times fewer queries than the best published method at
$\eps=10^{-3}$, and up to $4100$ times fewer at $10^{-4}$.
\end{abstract}

\maketitle

\section{Introduction}
\label{sec:intro}

Partial differential equations govern the flow of fluids and plasmas, the
propagation of electromagnetic and acoustic waves, the transport of heat and
mass and the pricing of financial derivatives, and their numerical solution
accounts for a large part of scientific computing.  Quantum computers offer a
different route to these problems.  Quantum algorithms for linear systems
\cite{Harrow2009,Childs2017,Costa2022} and for ordinary and partial
differential equations
\cite{Berry2014,Berry2017,Cao2013,Montanaro2016,ChildsLiu2020,Childs2021,Linden2022}
store a field discretized on $\Ngrid=2^{n}$ grid points in only $n$ qubits
and, under conditions on sparsity, conditioning and dissipation, evolve or
solve for it at a cost polylogarithmic in $\Ngrid$.  Nonlinear equations are
treated by embedding them into larger linear systems, through Carleman
linearization \cite{LiuPNAS2021,Krovi2023}, the Koopman--von Neumann and
Liouville representations \cite{Joseph2020,JinLiuYu2023}, the backward
Kolmogorov equation for noise-averaged observables \cite{Bravyi2025}, or
homotopy perturbation and homotopy analysis methods \cite{Xue2021,Xue2025}.
The
compression is dramatic: the $1.2\times10^{11}$ points of the largest direct
numerical simulation of channel flow used in this work \cite{LeeMoser2015} fit
in $37$ qubits.  These prospects have made differential equations one of the
most studied candidate applications of fault-tolerant quantum computers, with
end-to-end resource estimates \cite{Jennings2023cost,Dalzell2023survey} and a
growing body of work on fluid dynamics, plasma physics and other engineering
workloads
\cite{Huang2025comparison,PattersonLapworth,Dewitte2025,Berntson2026plasma,Zhuang2025NS}.

All of these algorithms, however, deliver their answer in the same form.  The
solution $f$, sampled on a grid $\{\xj\}_{j=0}^{\Ngrid-1}$, is written in the
amplitudes of an $n$-qubit state,
\begin{equation}
  \label{eq:amplitude_encoding}
  \ket{\psi} \;=\; \frac{1}{\sqrt{\mathcal{N}}} \sum_{j=0}^{\Ngrid-1}
    f(\xj)\ket{j},
  \qquad
  \mathcal{N}=\sum_{j}\abs{f(\xj)}^2 .
\end{equation}
The exponential capacity of this encoding is what makes the solver fast, and
it is also what hides the answer.  A measurement of $\ket\psi$ returns a single
grid index, and every further copy of the state costs a further run of the
solver.  A single amplitude carries weight
$\abs{f(\xj)}^2/\mathcal{N}=\calO(2^{-n})$, so estimating one function value by
sampling takes $\Omega(2^{n})$ repetitions, and full state tomography takes
resources that grow exponentially with $n$ \cite{Haah2017}.  Access to the
solver as a unitary, rather than to copies of its output, improves the
dependence on the accuracy but not on the grid: $\tilde\Theta(\Ngrid/\eps)$
queries are necessary and sufficient to learn an arbitrary state to accuracy
$\eps$ \cite{ApeldoornTomography}.  Aaronson's ``fine print''
\cite{Aaronson2015} put the point plainly: a speedup in the solve step is
worthless if the measurement step gives it back.  We call the task of
reconstructing an approximation to $f$ from access to $\ket\psi$ the
\emph{readout problem}.  Recent end-to-end studies of quantum
differential-equation solvers estimate a few selected observables, compress the
field in a Fourier basis, or leave the readout outside the resource count
\cite{Berntson2026plasma,Goldack2026,Zhuang2025NS,Huang2025comparison,FourierReadout,Jennings2023cost};
Ref.~\cite{Dalzell2023survey} surveys the wider picture.  Observables suffice
for some questions, but many uses of a simulation need the field itself: to
visualize it, to post-process it into quantities not chosen in advance, or to
pass it to another model.  For these uses the readout is not an implementation
detail but a potential bottleneck of the whole pipeline.

Readout is possible at all because the states that solvers of physical problems
produce are not arbitrary.  Every efficient method proposed so far turns a
structural promise about $f$ into a representation with few parameters, and
estimates those parameters instead of the $\Ngrid$ amplitudes.  The question is
which promise a readout method may rely on.  Positivity, periodicity,
localization, sparsity in a fixed basis and low tensor rank are properties of a
particular solution, to be checked after the fact if at all.  Regularity is of
another kind.  For a broad class of differential equations it follows from the
equation: elliptic regularity turns smooth coefficients and data into smooth
solutions, and parabolic problems smooth their initial data instantaneously.
Nonlinear dissipative equations behave in the same way: on periodic domains,
solutions of the Navier--Stokes equations become analytic in space at every
positive time, in two dimensions for all times and in three for as long as
they stay regular, with a radius of analyticity bounded below in terms of the
data \cite{FoiasTemam1989}.  Regularity can therefore be certified before
solving, from the statement of the problem alone.  In some cases, such as the
periodic Navier--Stokes solutions just mentioned, it certifies analyticity.  In
most problems of practical interest, however, which are posed on bounded
domains with boundaries and data of limited regularity, it certifies only a
finite number of derivatives.  On a box $[a,b]^{d}$ the solution of an elliptic
problem generally has corner singularities even for smooth data, and parabolic
smoothing does not reach a boundary where the initial and boundary data are
incompatible, so what regularity theory delivers is a finite order $k$ of
differentiability.  Our method is therefore built for a finite $k$, while
covering the analytic case as well.  The output of a quantum solver, linear or nonlinear, is unknown
until it is read, and the only way to query it again is to run the solver
again; what is known in advance is the order of differentiability that the
equation and its data impose.  A readout method that converts this
information, and nothing else, into efficiency, with guarantees that weaken
with $k$ but do not fail, is the one that matches what a solver can promise.

The grid is the second piece of information available before solving, and it
deserves a justification of its own, because classical solvers rarely use
uniform meshes.  Their cost grows with the number of points, so they place the
points where the solution varies fastest: wall-normal stretching resolves
boundary layers, the Chebyshev and Gauss nodes of spectral methods cluster
towards the boundaries, and adaptive mesh refinement follows shocks and fronts
as they move \cite{BergerOliger1984}.  The channel simulations used in
Sec.~\ref{sec:examples}, for instance, concentrate their wall-normal points
near the walls \cite{LeeMoser2015}.  On a quantum computer the economics are
different.  The grid lives in the register, and each additional qubit halves
the spacing everywhere at once: $n$ qubits give the spacing $h=(b-a)2^{-n}$,
so a uniform grid fine enough for the thinnest layer of the solution costs only
$\calO\big(\log(1/h)\big)$ qubits.  In the turbulent channels of
Sec.~\ref{sec:examples}, for example, the velocity changes sharply in a thin
layer next to each wall.  A uniform grid fine enough to resolve this layer
needs only $8$ to $14$ qubits across the channel.  It has $2$ to $11$ times as
many points as the nonuniform grid of the classical simulation, but since each
qubit doubles the number of points, this costs at most four extra qubits.  The uniform grid also
simplifies the rest of the quantum pipeline.  The index $j$ is the binary label
of the node $\xj=a+jh$, so no map from index to position has to be computed in
superposition.  Initial and boundary data become functions of $j$ that
standard state-preparation and arithmetic circuits load directly
\cite{GroverRudolph,LogDepthPoly}.  Finite-difference operators become banded
matrices with constant diagonals away from the boundary, for which explicit
block encodings are known \cite{Camps2024} and which the quantum Fourier
transform diagonalizes on periodic domains.  For these reasons most quantum
solvers proposed so far discretize on uniform Cartesian grids, by finite
differences, finite elements on Cartesian meshes or Fourier spectral methods
\cite{Cao2013,Montanaro2016,Childs2021,Linden2022,Deiml2025}.  The refinement is
not entirely free.  The condition number of a discretized second-order operator,
such as the Laplacian, grows as $h^{-2}$, and the running time of the solver
grows with it.  Preconditioners can keep the condition number bounded as the
grid is refined.  The multilevel and wavelet preconditioners proposed for
quantum solvers \cite{Deiml2025,Bagherimehrab2026} do so by combining the fine
grid with a sequence of coarser grids, each with half as many points per
direction as the previous one, so they also rely on the grid being uniform.  A readout method should therefore work on
the uniform grid.  One that needs its samples at Chebyshev or Gauss nodes is
reading a different object, and producing that object costs as much as solving
the problem again.  Solvers that discretize on Chebyshev nodes by construction,
such as the spectral method of Ref.~\cite{ChildsLiu2020}, are the exception,
and for their output a Chebyshev readout is the natural one.

\begin{figure*}[t]
  \centering
  \includegraphics[width=\textwidth]{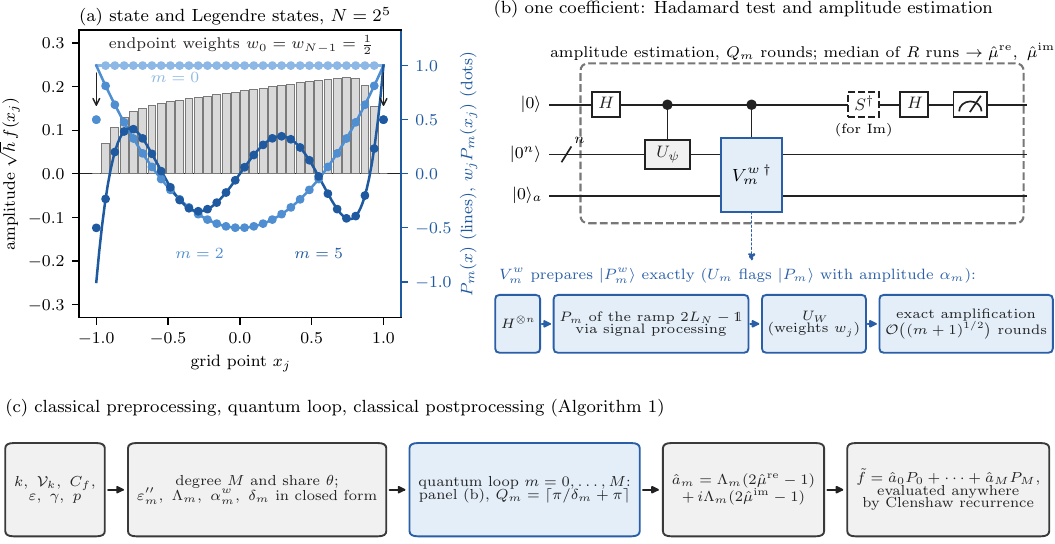}
  \caption{Quantum Legendre readout.  (a) A function with wall layers,
  encoded with amplitudes $\sqrt h\,f(x_j)$ on the uniform grid ($N=2^5$,
  bars), and the Legendre polynomials $P_m$, $m=0,2,5$ (lines), with the values
  $w_jP_m(x_j)$, proportional to the amplitudes of $\ket{P_m^{w}}$ (dots),
  halved at the endpoints.  (b) Circuit
  for one coefficient: a Hadamard test on $V_m^{w\dagger}(\mathds{1}_a\otimes\Upsi)$,
  read by amplitude estimation and a median of $R$ runs; $V_m^{w}$ prepares
  $\ket{P_m^{w}}$ exactly.  (c) The classical and quantum steps of
  Algorithm~\ref{alg:qlr}.}
  \label{fig:schematic}
\end{figure*}

In this article, we show that these two pieces of information, the order of
differentiability of the solution and the uniformity of the grid, are enough,
and that the grid itself dictates the basis in which to read.  A uniform grid samples the uniform measure on $[-1,1]$, whose orthogonal
polynomials are the Legendre polynomials $P_m$.  We therefore expand $f$ in the
Legendre basis and approximate each coefficient by replacing the integral that
defines it with the trapezoidal sum over the grid.  Up to a known factor, each
coefficient then becomes the overlap of $\ket\psi$ with a Legendre state,
whose amplitudes are the values of the polynomial on the grid, and the
quadrature error is exponentially small in the number of qubits.  Reading $f$
thus reduces to reading a short list of overlaps.  This is not interpolation of
equispaced samples, which is notoriously unstable
\cite{PlatteTrefethenKuijlaars}: the coefficients are computed by quadrature
on a grid much finer than their degree.  We call the method
\emph{quantum Legendre readout} (QLR).  Its
estimation machinery, overlaps with basis states read by Hadamard tests and
amplitude estimation, is that of the Fourier and Chebyshev readouts
\cite{Huang2025comparison,EfficientQST}; what changes is the basis, and with it
what differentiability buys.  The method uses no information beyond the two
above.  The number of coefficients is fixed before the first query, from $k$,
a bound on the variation of the $k$-th derivative and the target accuracy, so
the cost of reading is known before the solver runs, and the guarantee holds
for every function of the class rather than for the one at hand.
Figure~\ref{fig:schematic} summarizes the method: the grid and the Legendre
states, the circuit that reads one coefficient, and the classical steps that
fix the degree before any query and evaluate $\tilde f$ afterwards.

The Legendre states are cheap to prepare because $P_m$ is a polynomial of low
degree.  Amplitude encodings of polynomials and smooth functions can be
prepared in several ways
\cite{GroverRudolph,GonzalezConde,MarinSanchez,McArdleGilyenBerta,Moosa2024,RattewKoczor}.
We start from the logarithmic-depth encoding of the grid of
Ref.~\cite{LogDepthPoly}, which one round of amplitude amplification makes
exact.  A generalized quantum eigenvalue transform with $P_m$ then marks the
Legendre state with a known amplitude, and exact amplitude amplification
extracts it in $\calO(\sqrt{m+1})$ rounds.

Differentiability enters in one place, the number of coefficients that must be
read.  The two statements below summarize the guarantees.  Their formal
versions, with constants and precise hypotheses, are Theorem~\ref{thm:readout}
and Corollary~\ref{cor:readout_analytic} in Sec.~\ref{ssec:readout}, for one
variable, and Theorem~\ref{thm:multivariate} in
Sec.~\ref{ssec:multivariate_readout}, for $d$ variables.

\begin{theorem}[Informal]
\label{thm:informal}
Let $f$ be a function encoded in the amplitudes of an $n$-qubit state on a
uniform grid of $\Ngrid=2^{n}$ points, and suppose the $k$-th derivative of
$f$ has bounded variation.
Then $f$ can be reconstructed to accuracy $\eps$, in the $2$-norm or in the
uniform norm, from
\begin{equation*}
  \tO\big(\eps^{-1-\frac{3}{2k+1}}\big)
  \quad\text{and}\quad
  \tO\big(\eps^{-1-\frac{5}{2k-1}}\big)
\end{equation*}
queries to the state, respectively, where $\tO$ hides factors logarithmic in
$1/\eps$ and constants that depend on $f$ only through the total variation of
its $k$-th derivative.  In the uniform norm the count falls to
$\tO\big(\eps^{-1-5/(2k)}\big)$ when the error of the truncated Legendre
series is known to peak at a fixed distance from the endpoints, the constant
then depending also on that distance.
The output is a list of $\calO(\eps^{-2/(2k+1)})$ Legendre coefficients in the
$2$-norm, and of $\calO(\eps^{-2/(2k-1)})$, respectively $\calO(\eps^{-1/k})$,
in the uniform norm, fixed in advance; $f$ may be evaluated from them
anywhere.  The quantum
circuit uses $\calO\big(n+\log\eps^{-1}\big)$ ancillas and
its cost is polylogarithmic in the number of grid points $\Ngrid$.
Estimating the coefficients jointly rather than one at a time lowers the query
counts to
\begin{equation*}
  \tO\big(\eps^{-1-\frac{2}{2k+1}}\big)
  \quad\text{and}\quad
  \tO\big(\eps^{-1-\frac{4}{2k-1}}\big)
\end{equation*}
in the $2$-norm and in the uniform norm, at the price of one register per
coefficient, that is, of
$\calO\big(n+\eps^{-2/(2k+1)}\log\eps^{-1}\big)$ and
$\calO\big(n+\eps^{-2/(2k-1)}\log\eps^{-1}\big)$ ancillas, respectively.
If $f$ is analytic, only $\calO\big(\log\eps^{-1}\big)$ coefficients are needed
and the query count falls to $\tO(\eps^{-1})$, which is the Heisenberg
limit up to the factors hidden in $\tO$.
\end{theorem}

Three features of these guarantees deserve emphasis.  First, the readout is
linear in the amplitudes: Hadamard tests recover signs and phases, so $f$ may
be real or complex, at a constant factor in cost.  Second, nothing is assumed
at the boundary.  Fourier readout implicitly extends $f$ periodically; unless
$f$ and its derivatives match at the endpoints, the extension has jumps or
kinks, and the Gibbs phenomenon caps the decay of the coefficients however
differentiable $f$ is.  Legendre polynomials need no extension, so the decay is
set by $k$ alone, whatever the boundary conditions.  Third, the grid enters
only through the quadrature error, which fixes the number of qubits,
logarithmically, and not the number of queries.  In one variable QLR thus
reaches, without periodicity, positivity or conditions at the boundary, the
exponent $1+3/(2k+1)$ that Fourier readout with amplitude estimation
\cite{Huang2025comparison} attains only for periodic functions
(Table~\ref{tab:comparison}).

Many solutions of interest depend on several variables, and the readout must
not reintroduce the exponential cost that the encoding removed.  Truncating the
Legendre series of a function of $d$ variables at degree $M$ in each variable
keeps $(M+1)^{d}$ coefficients, so that their number grows as $\eps^{-d/k}$
and the exponent of the query count grows with $d$.  We avoid this by assuming bounded mixed
derivatives, the natural multivariate form of differentiability for tensor
grids, and truncating on a hyperbolic cross, whose size grows with the
accuracy almost as in one variable.

\begin{theorem}[Informal, $d$ variables]
\label{thm:informal_multi}
Let $f$ be a function of $d$ variables encoded in the amplitudes of a
$dn$-qubit state on a uniform tensor grid of $2^{dn}$ points, and suppose the
mixed derivatives of $f$ of order at most $k$ in each variable are square
integrable, $f$ is bounded, and its first partial derivatives are bounded and
of uniformly bounded variation along lines parallel to the axes. Then $f$ can
be reconstructed to accuracy $\eps$ in the $2$-norm from
\begin{equation*}
  \tO\big(k^{3d/2}\,\eps^{-1-\frac{3}{2k}}\big)
\end{equation*}
queries to the state, where $\tO$ hides a constant that depends on $f$ through
its mixed derivatives and factors polylogarithmic in $k^{d}/\eps$.  The
prefactor $k^{3d/2}$ and the power of these logarithms grow with $d$, but the
power of $1/\eps$ does not.
The output is a list of $\tO(k^{d}\eps^{-1/k})$ Legendre coefficients and the
circuit uses $\calO\big(dn+\log\eps^{-1}\big)$ ancillas.  Estimating the
coefficients jointly lowers the query count to
\begin{equation*}
  \tO\big(k^{d}\,\eps^{-1-\frac{1}{k}}\big),
\end{equation*}
at the price of one register per coefficient, that is, of
$\tO\big(dn+k^{d}\eps^{-1/k}\big)$ ancillas.  If $f$ is analytic in
each variable and bounded on a Bernstein polyellipse, we need only
polylogarithmically many coefficients in $1/\eps$,
and the query count falls to $\tO(\eps^{-1})$, the Heisenberg
limit, as in one dimension.
\end{theorem}

The joint estimates of Theorems~\ref{thm:informal}
and~\ref{thm:informal_multi} use the gradient method of Huggins
\emph{et al.}~\cite{Huggins2022} (Corollary~\ref{cor:joint}).

Table~\ref{tab:comparison} places QLR beside the methods reviewed in
Sec.~\ref{ssec:prior}.  In one variable, the best exponent available so far on
a uniform grid without periodicity or positivity, for functions of finite
regularity, was the $2$ of the cosine readout, however differentiable $f$ is.
This is what the Chebyshev method of Su, Xiong and Yang \cite{EfficientQST}
computes on uniform-grid data, and what Fourier readout with amplitude
estimation \cite{Huang2025comparison} gives when applied to the even extension
of $f$.  For analytic functions QLR reaches the Heisenberg limit
$\tO(\eps^{-1})$, which CDF--Chebyshev extraction also reaches for real-valued
analytic functions with bounds on derivatives of all orders
\cite{ExponentiallyImproved,RendonSmid}.  The separation is largest in several
variables and at finite order of differentiability, the case that regularity
theory actually certifies.  For non-periodic functions with bounded mixed
derivatives, the published Fourier readouts work on the even extension.  Their
proved costs
are then $\tO(\eps^{-1-d})$ queries with amplitude estimation and
$\tO(\eps^{-2-2d/3})$ shots by sampling \cite{Huang2025comparison}, so the best
proved exponent, $\min\{1+d,\,2+2d/3\}$, grows linearly with $d$; the remaining
methods require a fixed sign or derivatives of all orders
(Table~\ref{tab:comparison}).  The exponent of QLR, $1+3/(2k)$, is
the same for every $d$ and tends to the Heisenberg value $1$ as $k$ grows.  A
sketch in Ref.~\cite{Huang2025comparison} suggests that Fourier readout by
sampling adapts to the significant modes, which would bring its cost down to
$\tO(\eps^{-8/3})$ in every dimension; even then, the exponent of QLR is smaller for every $k$.  For
a function of three variables with eight mixed derivatives, for instance, the
exponents are $1.19$ for QLR, $4$ for the best proved guarantee and $2.67$ for
the sketched one.

We test the method on three realistic problems from fluid dynamics: the mean
velocity of turbulent flow in a plane channel, driven by a pressure gradient
between two parallel walls; in plane Couette flow, driven by two walls moving
in opposite directions; and in rectangular ducts, where the corners induce
secondary motions that redistribute momentum.  These are the canonical
problems of wall-bounded turbulence, whose thin wall layers set the friction
drag and the transport of heat and momentum in pipes, ducts and along vehicle
surfaces \cite{Pope2000}, and their mean velocity is the kind of output a
quantum solver of the Navier--Stokes equations would be asked for.  No quantum
computer can run such a solver yet, so published direct numerical simulations
(DNS) of channel, Couette and duct flow
\cite{LeeMoser2015,LeeMoser2018,Vinuesa2014duct,Vinuesa2018duct} stand in for
its output and provide the ground truth against which errors are measured.
The counts are numbers of solver runs; the cost of each run belongs to the
solver and is not included (Sec.~\ref{sec:examples}).  Wall layers are where a
cosine expansion converges slowly and where Legendre polynomials, whose nodes
crowd towards the endpoints, do well.  We compare QLR with the cosine
readout \cite{EfficientQST,FourierReadout,Huang2025comparison}, which is the best of the published methods for these problems: among
those that apply, it has the best proved exponent, and in our tests the
Fourier and CDF--Chebyshev readouts need more queries still.  At accuracy
$10^{-3}$ QLR needs $132$--$595$ times fewer queries than the cosine readout
for the profiles and $290$--$572$ times fewer for the duct cross-sections, and
at $10^{-4}$ up to $4133$ times fewer; the gap widens with the accuracy and,
with one exception, with the Reynolds number.  Against CDF--Chebyshev
extraction the profiles need $5.2\times10^{3}$ to $7.2\times10^{5}$ times
fewer queries.  Counts fixed in
advance from a priori bounds, evaluated for the profiles on analytic wall-flow
models, keep QLR ahead in every case, and a classical simulation of the
complete algorithm, with every amplitude-estimation outcome drawn from its
exact distribution, meets the error guarantee in all $52\,000$ runs.

The method has limits.  It needs an explicit bound on the variation
$\calV_k$; a bound that is loose by a factor $c$ raises the $2$-norm count by a
factor of at most about $c^{3/(2k+1)}$, but regularity theory does not always
supply the constant.  Coefficients estimated one at a time cost the
three-halves power of their number.  The joint estimator removes the extra half
power, but at the price of a much larger number of ancillas, one register per
coefficient, and of running as one deep coherent circuit.  The advantage in several variables is one of
scaling: the prefactor $k^{3d/2}$ grows with the order of differentiability
used.  Finally, a normalized state determines $f$ only up to a constant
factor, so quantities that depend on the absolute size of $f$, such as the
friction at the walls in our examples, also need the norm of $f$, which the
solver must provide.

Section~\ref{sec:setting} sets up the problem and reviews prior methods,
Secs.~\ref{sec:qlr}--\ref{sec:multivariate} construct the method and prove its
guarantees, Sec.~\ref{sec:examples} presents the turbulence benchmarks and
Sec.~\ref{sec:conclusion} concludes and discusses future directions.  Proofs and the details of
the examples are in the appendices.

\section{The readout problem}
\label{sec:setting}

\subsection{Setting and notation}
\label{ssec:encoding}

Let $n\in\N$ and $\Ngrid=2^{n}$.
Unless stated otherwise we work on the uniform grid
\begin{equation}
  \label{eq:uniform_grid}
  \xj = \frac{2j}{\Ngrid - 1}-1 \in [-1,1],
  \qquad j = 0,\dots,\Ngrid-1,
\end{equation}
with spacing $h=2/(\Ngrid - 1)$, and a real- or complex-valued function $f$ on
$[-1,1]$ is amplitude-encoded as the state \eqref{eq:amplitude_encoding}.  This
costs no generality: a function $g$ on a bounded interval $[a,b]$ is carried to
$f(x)=g\big(\tfrac{b-a}{2}x+\tfrac{a+b}{2}\big)$ by an affine change of
variable, which maps the uniform grid of $[a,b]$ onto \eqref{eq:uniform_grid}
point by point and leaves the state unchanged.  Reading out $g$ is reading out
$f$, and only the norms scale, by a power of $(b-a)/2$.

The encoding is blind to the scale of $f$: $f$ and $cf$ produce the same state
for every $c>0$, so no measurement can recover more than the ray $\{cf\}$.  We
fix its representative by the norm the state itself carries,
\begin{equation}
  \label{eq:normalization}
  h\sum_{j=0}^{\Ngrid-1}\abs{f(\xj)}^{2}=1 .
\end{equation}
The left-hand side is a Riemann sum for $\int_{-1}^{1}\abs{f}^{2}$: each grid
point carries the weight $h$, the length of the interval it represents.  For
$f\in C^{1}$ the two differ by $\calO(h)$, so \eqref{eq:normalization} is the
discrete counterpart of $\norm{f}_{2}=1$, and with it the amplitudes of
$\ket\psi$ are exactly $\sqrt h\,f(\xj)$.  It is a convention,
not a restriction on $f$: recovering an unnormalized $f$ only requires the
classical number
\begin{equation*}
  \Big(h\sum_{j=0}^{\Ngrid-1}\abs{f(\xj)}^{2}\Big)^{1/2}
  =\norm{f}_{2}+\calO(h) .
\end{equation*}

We assume access to a \emph{state-preparation oracle}, a unitary $\Upsi$ with
$\Upsi\ket{0^{n}} = \ket\psi$, of depth $D_\psi$ and size (number of gates)
$C_\psi$, together with its inverse and controlled versions, which we assume to
have the same depth and size up to constant factors.  The \emph{depth} of a
circuit is the length of its longest sequence of gates, and the \emph{total
sequential depth} of an algorithm is the sum of the depths of all the circuits
it runs one after another, repetitions included.  Besides the number of queries
to $\Upsi$, these are the quantities our complexities bound.  For solvers built
from block encodings the preparation succeeds only within a block,
$\bra{0}_{a}\Upsi\ket{0}\ket{0}_{a}=a_\psi\ket\psi$ with
$0<\abs{a_\psi}\le1$.  Every overlap we measure is then multiplied by
$a_\psi$: reaching a given accuracy takes $1/\abs{a_\psi}$ times more queries,
which is also the cost of amplifying the block, and the estimates have to be
divided by $a_\psi$.  We keep the factor $1/\abs{a_\psi}$ implicit and take
$a_\psi$ to be known and positive, as it is when the solver supplies it or when
it is estimated beforehand by amplitude estimation \cite{RendonSmid}.  In the
applications we have in mind $\Upsi$ is the quantum solver itself, so one query
is one run of the solver, and nothing about $\ket\psi$ is known beforehand
except the regularity of the solution it encodes.

For $d$ variables we use $n_\ell$ qubits and $\Ngrid_\ell=2^{n_\ell}$ grid
points per dimension.  A multi-index $\mathbf j=(j_1,\dots,j_d)$ labels the
tensor grid point
\begin{equation}
  \label{eq:multivariate_grid}
  \mathbf x_{\mathbf j}=(x_{j_1},\dots,x_{j_d})\in[-1,1]^{d} ,
\end{equation}
each coordinate being taken from the grid \eqref{eq:uniform_grid} of its own
axis, and the encoding becomes
\begin{equation}
  \label{eq:multivariate_encoding}
  \ket{\psi} = \frac{1}{\sqrt{\mathcal N}}
  \sum_{\mathbf j} f(\mathbf x_{\mathbf j})\,\ket{\mathbf j} ,
  \qquad
  \ket{\mathbf j}=\ket{j_1}\cdots\ket{j_d} ,
\end{equation}
with $\mathcal N=\sum_{\mathbf j}\abs{f(\mathbf x_{\mathbf j})}^{2}$.

Throughout, $\eps$ denotes the target accuracy on the reconstructed function, in
the norm stated in each theorem.  We use the continuous and discrete $L^{2}$
norms
\begin{align}
  \label{eq:norms}
  \norm{f}_{2} &= \Big(\int_{[-1,1]^{d}}\abs{f(\mathbf x)}^{2}\,
  d\mathbf x\Big)^{1/2},\\
  \norm{f}_{2,\Ngrid_1,\dots,\Ngrid_d}
    &= \Big(\sum_{\mathbf j}\abs{f(\mathbf x_{\mathbf j})}^{2}\Big)^{1/2},
    \nonumber
\end{align}
the sum running over the tensor grid \eqref{eq:multivariate_grid}, and the
supremum norm
$\norm{f}_\infty=\sup_{\mathbf x\in[-1,1]^{d}}\abs{f(\mathbf x)}$.  In $d$
variables the normalization \eqref{eq:normalization} becomes
\begin{equation}
  \label{eq:normalization_d}
  h_1\cdots h_d\,\norm{f}_{2,\Ngrid_1,\dots,\Ngrid_d}^{2}=1 ,
\end{equation}
with $h_\ell=2/(\Ngrid_\ell-1)$ the spacing of the $\ell$-th axis, and the
Riemann-sum estimate holds along every axis: for $f\in C^{1}$,
\begin{equation}
  \label{eq:norms_riemann}
  h_1\cdots h_d\,\norm{f}_{2,\Ngrid_1,\dots,\Ngrid_d}^{2}
  =\norm{f}_{2}^{2}+\calO\Big(\sum_{\ell=1}^{d}h_\ell\Big) .
\end{equation}
When every axis carries the same number of points, $\Ngrid_\ell=\Ngrid$ and
$h_\ell=h$, we write $\norm{f}_{2,\Ngrid^{d}}$, and \eqref{eq:norms_riemann}
reads $h^{d}\norm{f}_{2,\Ngrid^{d}}^{2}=\norm{f}_{2}^{2}+\calO(dh)$.  

The regularity of $f$ is measured by the variation of its derivatives.  For a
real- or complex-valued function $u$ on $[-1,1]$, the \emph{total variation}
is
\begin{equation}
  \label{eq:variation}
  \calV(u)=\sup\sum_{i=1}^{r}\abs{u(y_i)-u(y_{i-1})} ,
\end{equation}
the supremum running over all partitions $-1=y_0<y_1<\dots<y_r=1$; the same
expression with the partitions of a subinterval $I$ defines the variation
$\calV_I(u)$ on $I$, and variation is additive over adjacent intervals.  The
function $u$ is \emph{of bounded variation} if $\calV(u)<\infty$.  When we say
that $f^{(k)}$, $k\ge1$, is of bounded variation, we mean that
$f,f',\dots,f^{(k-1)}$ are absolutely continuous on $[-1,1]$ and that
$f^{(k)}$, which then exists almost everywhere, agrees almost everywhere with a
function of bounded variation, the representative we use.  We shall make
repeated use of two standard properties of the variation:
$\calV(u)=\int_{-1}^{1}\abs{u'}$ when $u$ is absolutely continuous, and
\begin{equation}
  \label{eq:variation_product}
  \calV(uv)\le\norm{u}_{\infty}\calV(v)+\norm{v}_{\infty}\calV(u) ,
\end{equation}
which follows from writing $u(y_i)v(y_i)-u(y_{i-1})v(y_{i-1})
=u(y_i)\big(v(y_i)-v(y_{i-1})\big)+v(y_{i-1})\big(u(y_i)-u(y_{i-1})\big)$.

With this notation the problem we solve is the following.

\begin{problem}[Readout of an amplitude-encoded function]
\label{prob:readout}
Let $f$ be a function on $[a,b]^{d}$, real or complex valued, normalized as
in \eqref{eq:normalization_d}, sampled on the uniform grid of
$\Ngrid^{d}=2^{dn}$ points and amplitude-encoded in a state
$\ket\psi$, accessible only through a state-preparation oracle $\Upsi$ and its
inverse and controlled versions. Given an accuracy $\eps\in(0,1]$, a norm
$\norm{\cdot}_{p}$ and a failure probability $\gamma$, produce a classical
description of a function $\tilde f$ with
\begin{equation}
  \label{eq:problem}
  \norm{f-\tilde f}_{p}\le\eps
  \qquad\text{with probability at least }1-\gamma ,
\end{equation}
using a number of queries to $\Upsi$ that is polylogarithmic in $\Ngrid$, and
assuming about $f$ nothing beyond its regularity.
\end{problem}

The output is a classical description, not a state: a list of coefficients
from which $f$ may be evaluated at any point, including points off the grid.
The accuracy is measured in a function norm over the whole domain, at every
point in the uniform norm and on average in the $2$-norm. 
\subsection{Prior readout methods}
\label{ssec:prior}

Table~\ref{tab:comparison} lists the readout methods with a stated complexity,
each with the hypothesis it converts into efficiency and its cost in one and in
$d$ variables.

With no assumption on $f$ one may reconstruct the amplitude vector itself.
Given the state-preparation unitary and its inverse, van Apeldoorn
\emph{et al.}~\cite{ApeldoornTomography} obtain an $\eps$-accurate $\ell_{2}$
description of an $\Ngrid$-dimensional pure state with
$\tilde\Theta(\Ngrid/\eps)$ queries, and an $\ell_{\infty}$ one with
$\tilde\Theta\big(\min\{\sqrt{\Ngrid}/\eps,\,1/\eps^{2}\}\big)$, both optimal
in that model.  These are errors on the amplitudes $\sqrt h\,f(\xj)$, not on
$f$.  In $\ell_2$ the two coincide up to the Riemann-sum error of
\eqref{eq:norms_riemann}, but in $\ell_\infty$ an amplitude error $\eps$ is an
error $\eps/\sqrt h$ on the values of $f$.  A uniform error $\eps$ on $f$
therefore requires amplitude accuracy $\eps\sqrt h$, which costs
$\tilde\Theta(\Ngrid/\eps)$ queries, as the $\ell_2$ description does.
Access to the unitary buys a quadratic improvement in $\eps$
over sampling, but not the dependence on $\Ngrid$, which no assumption-free
method can avoid, and the output is a list of grid values rather than a
function.  Real-space readout (RSR) samples $\ket\psi$ in the computational
basis and histograms the outcomes.  The histogram estimates the probabilities
$\abs{\psi_j}^{2}$, so RSR recovers only $\abs{f}$, not the sign or phase of
$f$, with error $\eps$ in $L^2$ after $\calO(\Ngrid/\eps^{2})$ shots; it is useful only when $f$ is localized on
$J\ll\Ngrid$ grid points \cite{Huang2025comparison}.  Its accelerated variant
(RSQAE) returns $J$ signed point values at cost $\tO(J\sqrt{\Ngrid}/\eps)$
\cite{Huang2025comparison,RQAE}.  Approximate real-space readout (ARSR)
measures only the most significant qubits, which coarse-grains $f$ exactly, and
reconstructs by interpolation with a grid-independent
$\calO\big((1/\eps)^{2+d/2}\big)$ shots for $d$-dimensional $C^{2}$ functions,
but it requires $f$ to have a fixed sign \cite{Huang2025comparison}.

For smooth periodic $f$ the inverse quantum Fourier transform concentrates the
amplitude on few modes, which are then sampled (FSR) or estimated one by one
with amplitude estimation (FSQAE) \cite{FourierReadout,Huang2025comparison,Givois2022}.
Within its class this is the most practical method today.  For non-periodic $f$
the Gibbs phenomenon degrades the decay of the coefficients and the advantage
is lost.

Two methods use polynomial bases.  Su, Xiong and Yang \cite{EfficientQST}
estimate expansion coefficients as overlaps of $\ket\psi$ with Chebyshev basis
states, measured by Hadamard tests (QST-CP).  The method relabels the samples
on the uniform grid as samples at Chebyshev nodes, so on the solver's grid it
computes the discrete cosine transform of the data.  It is a \emph{cosine
readout}, the Fourier method applied to the even extension of $f$.  The
derivative of that extension jumps at the endpoints, so the coefficients decay
only quadratically, however smooth $f$ is.  Reaching accuracy $\eps$ therefore
takes $\calO(\eps^{-2/3})$ modes, and reading them with amplitude estimation
costs $\tO(\eps^{-2})$ queries.  The original Fourier space readout
\cite{FourierReadout,Huang2025comparison} uses the same idea, with a circuit
that mirrors the state to build the even extension, but it estimates the
modes by sampling rather than by amplitude estimation, which raises the cost
to $\tO(\eps^{-8/3})$ shots.  This is the comparator we use in
Sec.~\ref{sec:examples}, with amplitude estimation.  Rend\'on \cite{ExponentiallyImproved} and Rend\'on
and \v{S}m\'{\i}d \cite{RendonSmid} instead sample the cumulative distribution
$\int_{-1}^{\hat x}\abs{f}^{2}$ by amplitude estimation, interpolate it at
Chebyshev nodes and differentiate, reaching the Heisenberg limit
$\tO(1/\eps)$ for real-valued analytic functions.

Other methods rest on a different promise or return less than the function.
Nishi \emph{et al.}~\cite{OverlapReadout} expand $f$ in a non-orthogonal
dictionary of Lorentzian states, efficient for spectra and resonances; Miyamoto
and Ueda \cite{MiyamotoUeda} write the coefficient tensor of a multivariate
expansion as a matrix product state, trading the curse of dimensionality for a
low-rank promise; Ichiki \emph{et al.}~\cite{IchikiPOD} learn a
proper-orthogonal-decomposition basis from classically precomputed snapshots,
which needs no smoothness but an $\calO(\Ngrid)$ offline campaign; and
Williams \emph{et al.}~\cite{AddressingReadout} and the PolyQROM model
\cite{PolyQROM} train variational circuits that output a label or a compressed
representation.  The dictionary, tensor-network and variational methods come
with no a priori bound on cost or accuracy: the number of queries is set by an
optimization loop whose convergence is not established, or no bound is given on
how many dictionary states a class of functions needs.  They cannot be compared
with the others and are absent from Table~\ref{tab:comparison}.  A further
family reads scalars or low-dimensional features at provable cost: means and
moments by Hadamard and SWAP tests \cite{Henderson2024,MiyamotoKubo,KuboVQA},
statistics of flow fields on hardware \cite{Goldack2026}, expectation values
through classical shadows \cite{HuangShadows}, whose sample count grows as
$1/\eps^{2}$ and which are efficient for few observables but not for $\Ngrid$
amplitudes \cite{ExponentiallyImproved}, $L^\infty$ estimates of a probability
distribution in $\calO(1/\eps)$ by multidimensional amplitude estimation
\cite{DevereuxDatta2025}, and Hadamard-random-forest reconstruction of
real-valued states with $\calO(n)$ measurement settings \cite{SongHRF}.

Every method that beats $\calO(\Ngrid)$ with a guarantee therefore pays with an
assumption beyond smoothness (periodicity, positivity, real values,
localization, low rank, a known solution manifold or samples on a non-uniform
grid) or, like the cosine readout, gains nothing from smoothness beyond the
first derivative and stays at $\eps^{-2}$.  Neither polynomial-basis method
expands $f$ in the orthogonal polynomials of the measure the grid samples.  In
a common regularity index, the best exponent available so far for functions of
finite regularity on a uniform grid is the $1+3/(2k+1)$ of FSQAE, which
requires periodicity.  QLR reaches the same exponent on the uniform grid
without periodicity, positivity or a non-uniform grid.  In $d$ variables the
exponents of FSQAE and QST-CP grow with $d$, because they truncate on a tensor
set, while that of QLR does not (last column of Table~\ref{tab:comparison}).

\begin{table*}[t]
\caption{Readout methods for a function $f$ amplitude-encoded on a uniform
  grid of $\Ngrid=2^{n}$ points per variable, in one variable and in $d$
  variables.  In one variable the regularity index $k\ge1$ means that
  $f^{(k)}$ is of bounded variation, periodically so in the Fourier rows.
  There the Fourier coefficients decay like $\abs{j}^{-(k+1)}$, and the
  regularity parameter $s=2/(2p-1)$ of \cite{Huang2025comparison}, defined for
  coefficients decaying like $\abs{j}^{-p}$, equals $2/(2k+1)$.  In $d$
  variables the Fourier and QST-CP entries assume coefficients decaying like
  $\prod_\ell\abs{j_\ell}^{-p}$, as in \cite{Huang2025comparison}, with the same
  $p$, and the QLR entries assume square-integrable mixed derivatives of order
  $k$ in each variable (Theorem~\ref{thm:multivariate}); a dash means that no
  multivariate cost is available.  Complexities are those stated in the cited
  work, with one exception: QST-CP is stated in \cite{EfficientQST} as
  $\calO\big(4M/(3\eps)\big)$ Hadamard-test repetitions in one variable and
  $\calO\big((4M/3)^{d}/(d!\,\eps)\big)$ in $d$ variables, for a truncation
  order $M$ on the total-degree set of $\calO(M^{d}/d!)$ polynomials, with no
  bound on $M$ in terms of $\eps$.  Its entries are the end-to-end counts when
  $M$ is chosen from the decay of the coefficients and the coefficients are
  estimated with amplitude estimation; they coincide with the FSQAE count
  $\tO(\eps^{-1-3ds/2})$ of \cite{Huang2025comparison}.  With
  samples at Chebyshev nodes the Chebyshev coefficients decay like
  $j^{-(k+1)}$ and the count is that of FSQAE, in the Chebyshev-weighted
  $2$-norm; with samples on the uniform grid the method is a cosine readout
  (see the text), whose coefficients decay at best with $p=2$; its cost is also
  that of FSQAE applied to the even extension \cite{Huang2025comparison}.  The
  FSR entries in $d$ variables are the proved bounds of
  \cite{Huang2025comparison}; a sketch there suggests that sampling adapts to
  the significant modes, which would make them $\tO(\eps^{-2-s})$ for every
  $d$, that is, $\tO(\eps^{-8/3})$ with the even extension.  RSQAE returns
  the values of $f$ at $J$ chosen grid points.  All costs count calls to $\Upsi$.  In
  RSR, ARSR, FSR and POD readout each call is a separate shot, one preparation
  followed by a measurement, and needs neither the inverse nor the controlled
  version of $\Upsi$; the other methods chain the calls coherently, with
  $\Upsi^{\dagger}$ and controlled $\Upsi$, inside amplitude estimation or
  tomography.  $\tO$ suppresses factors polylogarithmic in $\Ngrid$ and $1/\eps$.  RSR
  returns $\abs{f}$ at the grid points; RSQAE, tomography and POD readout
  return values of $f$ at grid points, the other methods a function that can be
  evaluated anywhere.  Where a work states
  guarantees in more than one norm we quote the one in the $2$-norm; the entry
  for \cite{ApeldoornTomography} is its $\ell_{2}$ guarantee on the vector of
  amplitudes.  In the CDF row the bound on the derivatives holds for every
  order, the counts are those of \cite[Thm.~III.2]{RendonSmid}, whose
  preconditioning removes the factor $\max f/\min f$ of
  \cite{ExponentiallyImproved}, and $M=\calO(L+\log\eps^{-1})$ is the number
  of interpolation nodes per variable; in the POD row $n_b$ is the number of
  basis functions and $\chi$ the largest bond dimension of their encodings.
  The entries for this work are those of Theorem~\ref{thm:readout},
  Corollary~\ref{cor:joint}, which needs one register per coefficient, and
  Corollary~\ref{cor:readout_analytic} in one variable, and of
  Theorem~\ref{thm:multivariate}, Corollary~\ref{cor:joint} and
  Corollary~\ref{cor:multivariate_analytic} in $d$ variables.}
\label{tab:comparison}
\begin{ruledtabular}
\begin{tabular}{lllll}
Method & Ref. & Assumption on $f$ & Cost, one variable & Cost, $d$ variables \\
\hline
Real-space sampling (RSR) & \cite{Huang2025comparison} &
  none, but returns only $\abs{f}$ & $\calO\big(\Ngrid\,\eps^{-2}\big)$ &
  $\calO\big(2^{dn}\eps^{-2}\big)$ \\
Real-space with QAE (RSQAE) & \cite{Huang2025comparison,RQAE} &
  $f$ real & $\tO\big(J\sqrt{\Ngrid}\,\eps^{-1}\big)$ &
  $\tO\big(J\,2^{dn/2}\eps^{-1}\big)$ \\
Unitary tomography & \cite{ApeldoornTomography} &
  none & $\tilde\Theta\big(\Ngrid\,\eps^{-1}\big)$ &
  $\tilde\Theta\big(2^{dn}\eps^{-1}\big)$ \\
Approximate real-space (ARSR) & \cite{Huang2025comparison} &
  $f\in C^{2}$, fixed sign & $\calO\big(\eps^{-5/2}\big)$ &
  $\calO\big(\eps^{-2-d/2}\big)$ \\
Fourier (FSR) & \cite{FourierReadout,Huang2025comparison} &
  periodic, $f^{(k)}$ of bounded variation &
  $\tO\big(\eps^{-2-2/(2k+1)}\big)$ & $\tO\big(\eps^{-2-2d/(2k+1)}\big)$ \\
Fourier, even extension (FSR) & \cite{FourierReadout,Huang2025comparison} &
  $f'$ of bounded variation &
  $\tO\big(\eps^{-8/3}\big)$ & $\tO\big(\eps^{-2-2d/3}\big)$ \\
Fourier with QAE (FSQAE) & \cite{Huang2025comparison} &
  periodic, $f^{(k)}$ of bounded variation &
  $\tO\big(\eps^{-1-3/(2k+1)}\big)$ & $\tO\big(\eps^{-1-3d/(2k+1)}\big)$ \\
QST-CP, Chebyshev-node data & \cite{EfficientQST} &
  $f^{(k)}$ of bounded variation & $\tO\big(\eps^{-1-3/(2k+1)}\big)$ &
  $\tO\big(\eps^{-1-3d/(2k+1)}\big)$ \\
QST-CP, uniform-grid data (cosine) & \cite{EfficientQST,Huang2025comparison} &
  $f'$ of bounded variation & $\tO\big(\eps^{-2}\big)$ &
  $\tO\big(\eps^{-1-d}\big)$ \\
CDF--Chebyshev & \cite{ExponentiallyImproved,RendonSmid} &
  $f$ real, analytic, $\norm{f^{(j)}}_\infty\le L^{j+1}$ & $\tO\big(M^{4}\eps^{-1}\big)$ &
  $\tO\big(2^{d/2}M^{4d}\eps^{-1}\big)$ \\
POD readout & \cite{IchikiPOD} &
  precomputed basis, $\calO(\Ngrid)$ offline &
  $\tO\big(n_b^{2}\chi^{2}\eps^{-2}\big)$ & -- \\
\hline
QLR (this work) & &
  $f^{(k)}$ of bounded variation &
  $\tO\big(\eps^{-1-3/(2k+1)}\big)$ & $\tO\big(k^{3d/2}\eps^{-1-3/(2k)}\big)$ \\
QLR, joint estimation (this work) & &
  $f^{(k)}$ of bounded variation &
  $\tO\big(\eps^{-1-2/(2k+1)}\big)$ & $\tO\big(k^{d}\eps^{-1-1/k}\big)$ \\
QLR (this work) & &
  $f$ analytic on a Bernstein ellipse & $\tO\big(\eps^{-1}\big)$ &
  $\tO\big(\eps^{-1}\big)$ \\
\end{tabular}
\end{ruledtabular}
\end{table*}

\section{Quantum Legendre readout}
\label{sec:qlr}

\subsection{Legendre states and the dictionary}
\label{ssec:dictionary}

The Legendre polynomials $\{P_m\}_{m\ge0}$ are the orthogonal polynomials on
$[-1,1]$ for the uniform (Lebesgue) weight, the unique family with
$\deg P_m=m$ satisfying \cite[Table~18.3.1]{DLMF}
\begin{equation}
  \int_{-1}^{1}P_m(x)P_{m'}(x)\,dx=\frac{2}{2m+1}\,\delta_{mm'} ,
  \label{eq:leg_ortho}
\end{equation}
normalized by $P_m(1)=1$, which also fixes $\norm{P_m}_\infty=1$
\cite[\S18.14]{DLMF}.  Any $f\in L^{2}([-1,1])$ admits the expansion
\begin{equation}
  f=\sum_{m\ge0}a_m P_m ,
  \qquad
  a_m=\Big(m+\tfrac12\Big)\int_{-1}^{1}f(x)P_m(x)\,dx ,
  \label{eq:leg_coeff}
\end{equation}
so that reading out $f$ reduces to estimating the coefficients $a_m$ up to a
truncation order.  We choose this basis rather than the Chebyshev one because
its weight is the uniform measure, which is what the equispaced grid samples.

The \emph{Legendre state} carries the values of $P_m$ on the grid,
\begin{equation}
  \ket{P_m} = \frac{1}{\norm{P_m}_{2,N}}
  \sum_{j=0}^{N-1}P_m(x_j)\ket{j} .
  \label{eq:P_m}
\end{equation}
We shall not write the values $P_m(x_j)$ into the amplitudes directly.  We
start instead from the uniform superposition, whose amplitudes all equal
$1/\sqrt N$, and multiply the $j$-th of them by $P_m(x_j)$.  Since
$\abs{P_m}\le1$ this can only shrink the amplitudes, so what comes out is
$\ket{P_m}$ times a number smaller than one, and the smaller that number the
more the preparation costs.  We call it the \emph{filling factor}, after the
filling fraction of Ref.~\cite{McArdleGilyenBerta}: its square is
the average of $P_m^{2}$ over the grid, and measures how much of the band
$\abs{P_m}\le1$ the polynomial fills,
\begin{equation}
  \label{eq:alpha_m}
  \alpha_m=\frac{\norm{P_m}_{2,N}}{\sqrt N}
  =\Big(\frac1N\sum_{j=0}^{N-1}P_m(x_j)^{2}\Big)^{1/2}\le1 .
\end{equation}
Theorem~\ref{thm:legendre_prep} below shows that $\alpha_m$ is exactly the
amplitude with which $\ket{P_m}$ is produced from the uniform superposition, and
that for $N\ge8(m+1)^{3/2}+1$ it obeys $\alpha_m^{2}\ge1/\big(2(2m+1)\big)$, so
that raising it to one costs only $\calO(\sqrt{m+1})$ rounds of amplification.

The overlap of $\ket\psi$ with $\ket{P_m}$ weights every grid point equally,
which is the trapezoidal rule except at the two endpoints, where the rule has
weight one half.  We build the trapezoidal weights into the state itself and
use
\begin{align}
  \label{eq:Pmw}
  \ket{P_m^{w}}&=\frac{1}{\sqrt\Ngrid\,\alpha_m^{w}}\sum_{j=0}^{\Ngrid-1}
  w_jP_m(x_j)\ket j ,\\
  w_j&=\begin{cases}\frac12, & j\in\{0,\Ngrid-1\},\\ 1, & \text{otherwise},
  \end{cases}\nonumber
\end{align}
where the weighted filling factor $\alpha_m^{w}$ normalizes the state,
\begin{equation}
  \label{eq:alpha_w}
  \alpha_m^{w}=\Big(\frac1\Ngrid\sum_{j=0}^{\Ngrid-1}w_j^{2}P_m(x_j)^{2}\Big)^{1/2}
  =\Big(\alpha_m^{2}-\frac{3}{2\Ngrid}\Big)^{1/2} .
\end{equation}
The second form holds because $w_j^{2}-1=-\frac34$ at the two endpoints, where
$P_m(\pm1)^{2}=1$, and it shows that $\alpha_m^{w}$ is known exactly, as
$\alpha_m$ is.  On states the weights act through the diagonal operator
$W=\mathrm{diag}(w_j)$, and $W\alpha_m\ket{P_m}=\alpha_m^{w}\ket{P_m^{w}}$.

Under the normalization \eqref{eq:normalization} the amplitudes of
$\ket\psi$ are $\sqrt h\,f(\xj)$, so, up to a known factor,
$\braket{P_m^{w}}{\psi}$ is the sum of $fP_m$ over the closed grid with the
trapezoidal weights, that is, the trapezoidal approximation
$T_h(fP_m)$ of the integral that defines $a_m$.  Coefficient and overlap
therefore differ by a factor known in closed form and by the error of the rule,
which we call the \emph{residue}.

\begin{lemma}[Dictionary between coefficients and overlaps]
\label{lem:dictionary}
Let $m\ge0$ and $\Ngrid\ge8(m+1)^{3/2}+1$.  Then
\begin{align}
  \label{eq:dictionary}
  a_m&=\Lambda_m\braket{P_m^{w}}{\psi}+\Delta_m ,\\
  \Lambda_m&=\Big(m+\tfrac12\Big)\sqrt{h\Ngrid}\,\alpha_m^{w} ,\nonumber
\end{align}
where $\alpha_m^{w}$ is the weighted filling factor \eqref{eq:alpha_w}, so that
$\Lambda_m$ is known exactly, and $\Lambda_m=\Theta(\sqrt{m+1})$.
The residue is the error of the trapezoidal rule applied to $fP_m$,
\begin{equation}
  \label{eq:delta_def}
  \Delta_m=\Big(m+\tfrac12\Big)
  \Big(\int_{-1}^{1}fP_m-T_h(fP_m)\Big) .
\end{equation}
If moreover $f'$ is of bounded variation, then
\begin{align}
  \label{eq:delta_bound}
  \abs{\Delta_m}&\le\Big(m+\tfrac12\Big)(m+1)^{2}\,h^{2}\,
  C_f ,\\
  C_f&=\norm{f}_{\infty}+\norm{f'}_{\infty}+\mathcal V(f') ,\nonumber
\end{align}
where $\mathcal V(f')$ is the total variation \eqref{eq:variation} of $f'$ and $f$ is normalized as
in \eqref{eq:normalization}; in particular
\begin{equation}
  \label{eq:delta_O}
  \abs{\Delta_m}=\calO\big((m+1)^{3}h^{2}\,C_f\big) .
\end{equation}
\end{lemma}

The proof is in Appendix~\ref{app:proofs_qlr}.  The factor $\Lambda_m$
contains the exact $\alpha_m^{w}$ rather than the integral it approximates, so
the conversion from overlap to coefficient carries no quadrature error.
Bounded variation of $f'$ is the weakest hypothesis we make on $f$.

The endpoint weights are what make the residue small.  With the plain state
$\ket{P_m}$ the overlap would keep the two half endpoint contributions that the
trapezoidal rule removes, and the residue would contain the endpoint defect
$-(m+\frac12)\frac{\sqrt h}{2}\big(\psi_0P_m(-1)+\psi_{\Ngrid-1}P_m(1)\big)$.
The amplitudes $\abs{\psi_0},\abs{\psi_{\Ngrid-1}}\le1$ alone bound it only by
$(m+\frac12)\sqrt h$; under the hypothesis of \eqref{eq:delta_bound} the
endpoint amplitudes are $\sqrt h\,f(\pm1)$ and the defect is of order
$(m+\frac12)\,h\,\norm{f}_{\infty}$.  The weights remove it exactly, and the
residue drops from order $h$ to order $h^{2}$ at no cost in queries.  The price
is that the order-$h^{2}$ bound needs the constant $C_f$, finite whenever $f'$
has bounded variation, which enters only the size of the grid.  In both cases
the residue is deterministic, and since $h=2/(\Ngrid-1)$ with $\Ngrid=2^{n}$ it
is exponentially small in the number of qubits.

The trapezoidal weights are the first of a family.  Gregory weights, which
correct the rule on $r$ nodes at each end, give a residue of order $h^{r+1}$
when $f^{(r)}$ is of bounded variation, with the same number of queries and
$\calO(nr)$ more gates per preparation; Appendix~\ref{app:proofs_qlr} gives
the weights explicitly.  We use the trapezoidal rule throughout, since it needs
only $f'$ of bounded variation.

\subsection{Exact preparation of the Legendre states}
\label{sec:ramp}

We build the Legendre states by generalized quantum signal processing
\cite{GilyenQSVT,MotlaghWiebe} on a block encoding of the grid, following
Ref.~\cite{LogDepthPoly}.  The scheme, filtering the uniform superposition
through a polynomial of a diagonal block encoding and amplifying by the filling
factor, is the one McArdle, Gily\'en and Berta use to prepare smooth functions
\cite{McArdleGilyenBerta}; what we need in addition is that every step be
exact.  Reference~\cite{LogDepthPoly}
encodes the diagonal matrix of the $\Ngrid$ grid points by a prepare--select
circuit of depth $\calO(\log n)$, but only with a weight $p_n<1$, the circuit
applying the identity the rest of the time.  It then pushes the weight towards
one by generic amplitude amplification, which leaves an error that has to be
carried through every later step.  The weight is in fact available in closed
form,
\begin{equation*}
  p_n=\big(1-2^{-n}\big)\prod_{j=1}^{n}\frac{2^{j}}{2^{j}+1} ,
\end{equation*}
increasing with $n$ from $p_1=\tfrac13$ to $p_\infty=0.41942\ldots$, so a
single round of \emph{exact} amplitude amplification, Lemma~\ref{lem:exact_aa}
of Appendix~\ref{app:ramp}, raises it to one, and the encoding of the grid,
and with it every Legendre state, is exact.  Lemma~\ref{lem:exact_ramp} in the
same appendix states this precisely and gives the circuit, of depth
$\calO(\log n)$ and size $\calO(n)$.

The Legendre state is then obtained in two steps.  First, the generalized
quantum eigenvalue transform of \cite[Thm.~5]{LogDepthPoly} applies the
polynomial $P_m$ to this encoding of the grid.  The resulting circuit, applied
to the uniform superposition, prepares $\ket{P_m}$ with amplitude $\alpha_m$, in
the branch marked by the all-zero state of the ancillas.  Second, since $\alpha_m$ is known exactly,
exact amplitude amplification raises that amplitude to one in
$\calO(\sqrt{m})$ rounds, so that $\ket{P_m}$ is prepared deterministically.
Theorem~\ref{thm:legendre_prep} states both steps.

\begin{theorem}[Preparation of the Legendre state]
  \label{thm:legendre_prep}Let $m\ge1$ and let $N\ge8(m+1)^{3/2}+1$.  There
  exists a unitary $U_m$, acting on the $n$-qubit register together with
  $\calO(n)$ ancillas, that prepares $\ket{P_m}$ exactly, flagged by the
  all-zero state of the ancilla register,
\begin{align}
  \label{eq:Um}
  U_m\big(\ket{0}_{a}\otimes\ket{0^{n}}\big)
  &=\alpha_m\,\ket{0}_{a}\otimes\ket{P_m}+\ket{*},\\
  \big(\bra{0}_{a}\otimes\mathds{1}\big)\ket{*}&=0 ,\nonumber
\end{align}
where $\alpha_m$ is the filling factor \eqref{eq:alpha_m}.  The flag is thus
found with probability $\alpha_m^{2}$, and
\begin{equation}
  \label{eq:success_prob}
  \alpha_m^{2}\ge\frac{1}{2(2m+1)} .
\end{equation}
The circuit $U_m$ has depth $\calO(m\log n)$ and size $\calO(nm)$.
Consequently there exists a unitary $V_m$, built from $\calO(\sqrt m)$
applications of $U_m$ and $U_m^{\dagger}$ and one further ancilla qubit, such
that
\begin{equation}
  \label{eq:Vm}
  V_m\big(\ket{0}_{a}\otimes\ket{0^{n}}\big)=\ket{0}_{a}\otimes\ket{P_m} ,
\end{equation}
the ancilla register $a$ now including that qubit: the Legendre state is
prepared exactly and deterministically.  The circuit $V_m$ has depth
$\calO\big(m^{3/2}\log n\big)$ and size $\calO\big(nm^{3/2}\big)$.
\end{theorem}

The theorem excludes $m=0$, for which no transform is needed: $P_0\equiv1$, so
$\ket{P_0}=\ket{s}=H^{\otimes n}\ket{0^{n}}$ is prepared exactly and
deterministically by one layer of Hadamard gates, with $\alpha_0=1$.  We set
$U_0=V_0=H^{\otimes n}$, acting trivially on the ancillas, so that \eqref{eq:Um}
and \eqref{eq:Vm} hold for $m=0$ as well, with $\ket{*}=0$.

The passage from $U_m$ to $V_m$ needs the amplitude $\alpha_m$ of the flagged
branch exactly, and we have it: $\alpha_m^{2}$ is the grid average of $P_m^{2}$,
a polynomial with rational coefficients evaluated at rational nodes, which the
closed form of the power sums $\sum_jx_j^{k}$ gives exactly in $\calO(m^{2})$
operations.  Since the flagged branch carries $\ket{P_m}$ itself, the amplified
state is $\ket{P_m}$ exactly.  The bound \eqref{eq:success_prob} only shows
that the number of rounds is $\calO(\sqrt m)$ and is not tight; numerically
$\alpha_m^{2}(2m+1)$ is close to one, so $V_m$ uses about
$\frac\pi4\sqrt{2m+1}$ rounds.  Here exact means up to the compilation of the
rotation angles into a discrete gate set, an error independent of $\Ngrid$
that we do not track, as for $\Upsi$.

The weighted state $\ket{P_m^{w}}$ is obtained by applying the weights to the
flagged output of $U_m$ and amplifying once.

\begin{corollary}[Weighted Legendre state]
\label{cor:weighted}
Let $m\ge0$ and $N\ge8(m+1)^{3/2}+1$, with $U_0=H^{\otimes n}$ as above.  Then
there exists a unitary $V_m^{w}$, built from $\calO(\sqrt{m+1})$ applications
of $U_m$, of
$U_m^{\dagger}$ and of a circuit $U_W$ of two multiply controlled rotations
on the $n$-qubit register and one further ancilla, such that
\begin{equation}
  \label{eq:Vmw}
  V_m^{w}\big(\ket{0}_{a}\otimes\ket{0^{n}}\big)=\ket{0}_{a}\otimes\ket{P_m^{w}} ,
\end{equation}
the ancilla register $a$ including the qubits added here.  The flagged
amplitude it amplifies is $\alpha_m^{w}$ of \eqref{eq:alpha_w}, and
\begin{equation}
  \label{eq:alpha_w_bound}
  \big(\alpha_m^{w}\big)^{2}\ge\frac{1}{2(2m+1)} .
\end{equation}
The circuit $V_m^{w}$ has depth $\calO\big((m+1)^{3/2}\log n\big)$ and size
$\calO\big(n(m+1)^{3/2}\big)$.
\end{corollary}

The circuit $V_m^{w}$ is not built on top of $V_m$: the product $U_WU_m$ is
amplified once, with amplitude $\alpha_m^{w}$, so it costs the same as $V_m$.
The weights cost no queries.  They act on the Legendre side of the overlap, and
the subnormalization they introduce is absorbed by the exact amplification,
whose amplitude \eqref{eq:alpha_w} is known.  The proofs of
Theorem~\ref{thm:legendre_prep} and Corollary~\ref{cor:weighted} are in
Appendix~\ref{app:proofs_qlr}.

\subsection{Estimating one coefficient}
\label{sec:estimation}

We allow $f$ to be complex valued, as it is for a solver of the Schr\"odinger
equation or of any problem posed in the frequency domain, and assume access to
the oracle $\Upsi$ of Sec.~\ref{ssec:encoding} and to its controlled version,
of depth $D_\psi$.  Since $P_m$ is real, $\Re a_m$ and $\Im a_m$ are the
Legendre coefficients of $\Re f$ and of $\Im f$, and the two are read by the
same circuit in two variants.  A Hadamard test on the circuit
$G=V_m^{w\dagger}(\mathds{1}_a\otimes\Upsi)$ finds its control qubit in
$\ket0$ with probability $\frac12\big(1+\Re\braket{P_m^{w}}{\psi}\big)$, and
inserting an $S^{\dagger}$ on the control qubit gives
$\frac12\big(1+\Im\braket{P_m^{w}}{\psi}\big)$.  Amplitude estimation
estimates this probability with error $\eps'$ using $\calO(1/\eps')$ queries,
rather than the $\calO(1/\eps'^{2})$ of repeated sampling, and a median of
repetitions makes the failure probability exponentially small.  By the
dictionary \eqref{eq:dictionary}, the error of an estimate of $a_m$ is
$\Lambda_m$ times the error of the overlap plus the residue $\Delta_m$.  We
leave one sixteenth of the accuracy $\varepsilon$ to $\Delta_m$, so the
overlap must be estimated to accuracy $15\varepsilon/(16\Lambda_m)$.  Any
split of the error would work; this one trades a few qubits for fewer queries.
Since $\Delta_m$ decreases as $\Ngrid^{-2}$, dividing it by $16$ takes only two
more qubits, while almost the whole budget goes to the estimation, which is
paid in queries.

\begin{theorem}[Estimation of a Legendre coefficient]
\label{thm:coefficient}
Let $m$ and $\Ngrid$ be as in Corollary~\ref{cor:weighted}, let
$\varepsilon\in(0,1]$ and $\gamma\in(0,1)$, and let $\Ngrid$ be large
enough that $\abs{\Delta_m}\le\varepsilon/16$, which by \eqref{eq:delta_bound}
holds for $\Ngrid=\Omega\big((m+1)^{3/2}(C_f/\varepsilon)^{1/2}\big)$ when $f'$ is of
bounded variation.  Then there is a quantum
algorithm that outputs an estimate $\hat a_m$ with
\begin{equation}
  \label{eq:am_error}
  \abs{\hat a_m-a_m}\le\varepsilon
\end{equation}
with probability at least $1-\gamma$, using
\begin{equation}
  \label{eq:am_queries}
  \calO\Big(\frac{\sqrt{m+1}}{\varepsilon}\,\log\frac1\gamma\Big)
\end{equation}
controlled applications of $\Upsi$ and of the circuit $V_m^{w}$ of
Corollary~\ref{cor:weighted}, with total sequential depth
\begin{equation}
  \label{eq:am_cost}
  \calO\!\left(\frac{\sqrt{m+1}}{\varepsilon}
  \left(D_\psi+(m+1)^{3/2}\log n\right)
  \log\frac1\gamma\right) .
\end{equation}
\end{theorem}

The total sequential depth \eqref{eq:am_cost} is that of
$\calO(\log(1/\gamma))$ amplitude-estimation runs performed one after another;
each run is a single circuit, whose depth is \eqref{eq:am_cost} without the
factor $\log(1/\gamma)$.  Versions of amplitude estimation without quantum phase
estimation \cite{AaronsonRall,Grinko2021,RallFuller} keep the $1/\eps'$
scaling up to logarithms and remove the phase register; low-depth versions
\cite{GiurgicaTiron2022} shorten each circuit at the price of more queries,
which matters when $D_\psi$ is large.  We keep the textbook version because
its constants are explicit.  The total number of gates is \eqref{eq:am_cost} with
$D_\psi$ replaced by $C_\psi$ and $\log n$ by $n$.  The proof, with the explicit constants used in
Sec.~\ref{sec:examples}, is in Appendix~\ref{app:proofs_qlr}.

\section{Reading out a function of one variable}
\label{sec:reconstruction}

\subsection{Truncation}
\label{ssec:truncation}

Recovering $f$ means keeping finitely many coefficients.  Truncating the
expansion \eqref{eq:leg_coeff} at degree $M$,
\begin{equation}
  \label{eq:truncation}
  f_M=\sum_{m=0}^{M}a_mP_m ,
\end{equation}
already commits an error that no amount of quantum precision can remove.  How
fast it vanishes is a question of classical approximation theory, settled for
our regularity class by the following bounds.

\begin{theorem}[Truncation error {\cite[Thms.~3.1, 3.5 and 3.8]{WangNewBounds2023}}]
\label{thm:truncation}
Let $k\ge1$, let $f$ be real-valued, and suppose that $f,f',\dots,f^{(k-1)}$
are absolutely continuous on $[-1,1]$ and that $f^{(k)}$ is of bounded
variation, with total variation $\calV_k=\calV\big(f^{(k)}\big)$ as in
\eqref{eq:variation}.  Then for
every $M\ge k+1$,
\begin{align}
  \label{eq:trunc_error}
  \|f-f_M\|_{\infty} &\le
  \begin{cases}
    \dfrac{4\mathcal{V}_1}{\sqrt{2\pi(M-1)}}, & \text{if } k=1, \\[12pt]
    \begin{aligned}
      &\frac{2\mathcal{V}_k}{(k-1)\sqrt{2\pi(M+1-k)}} \\
      &\quad\times\prod_{i=1}^{k-1}\left(M-i+\tfrac{1}{2}\right)^{-1},
    \end{aligned} & \text{if } k > 1,
  \end{cases} \\
  \label{eq:trunc_error_2}
  \|f-f_M\|_{2} &\le \frac{\mathcal{V}_k}{\sqrt{\pi(k+\tfrac{1}{2})}\;(M-k)^{k+1/2}} .
\end{align}
Moreover, for every $M\ge k$,
\begin{equation}
  \label{eq:trunc_weighted}
  \max_{\abs{x}\le1}(1-x^{2})^{1/4}\abs{f(x)-f_M(x)}
  \le\frac{2\calV_k}{\pi k}\prod_{j=1}^{k}\big(M-j+\tfrac12\big)^{-1} .
\end{equation}
\end{theorem}

The weighted bound \eqref{eq:trunc_weighted} has the rate $M^{-k}$ of the best
approximation.  The Legendre polynomials, and with them the truncation error,
are largest near the endpoints, and the weight $(1-x^{2})^{1/4}$ removes that
excess.  The bound thus controls the error with rate $M^{-k}$ in the interior
but not at the endpoints, which is why it gives a degree only when the error
peaks in the interior.  Solving the three bounds for $M$ gives explicit
degrees.

\begin{corollary}[Truncation degree]
\label{cor:trunc_degree}
Under the hypotheses of Theorem~\ref{thm:truncation} and for $\eta>0$, one has
$\norm{f-f_M}_{2}\le\eta$ at $M=M_2(\eta)$ and $\norm{f-f_M}_{\infty}\le\eta$
at $M=M_\infty(\eta)$, where
\begin{align}
  M_2(\eta)&=k+\left\lceil\Big(\frac{\calV_k}
  {\sqrt{\pi(k+\frac12)}\,\eta}\Big)^{\frac{2}{2k+1}}\right\rceil ,\nonumber\\
  \label{eq:trunc_degree}
  M_\infty(\eta)&=k+\left\lceil\Big(\frac{c_k\,\calV_k}
  {\sqrt{2\pi}\,\eta}\Big)^{\frac{2}{2k-1}}\right\rceil ,
\end{align}
with $c_1=4$ and $c_k=2/(k-1)$ for $k\ge2$.  If moreover there are
$\tau\in[0,1)$ and an integer $M_0$ such that, for every $M\ge M_0$, the
maximum of $\abs{f-f_M}$ on $[-1,1]$ is attained in $[-\tau,\tau]$, then
$\norm{f-f_M}_{\infty}\le\eta$ already at
\begin{equation}
  \label{eq:trunc_degree_tau}
  M^{\tau}_\infty(\eta)=\max\bigg\{M_0,\ k+\left\lceil\Big(\frac{2\,\calV_k}
  {\pi k\,(1-\tau^{2})^{1/4}\,\eta}\Big)^{\frac1k}\right\rceil\bigg\} .
\end{equation}
For complex $f$ the three degrees hold at $\eta/2$ when $\Re f$ and $\Im f$
each satisfy the hypotheses with variation at most $\calV_k$.
\end{corollary}

The proof of Corollary~\ref{cor:trunc_degree} is in
Appendix~\ref{app:proofs_1d}.  The unconditional uniform bound \eqref{eq:trunc_error} has the rate
$M^{-k+1/2}$, half an order slower than the rate $M^{-k}$ of the best
polynomial approximation in the same class, and it is the only uniform bound
with explicit constants that we know for the whole class.  The rate $M^{-k}$ is
available in two weaker forms.  With explicit constants it holds under the
interior hypothesis of \eqref{eq:trunc_degree_tau}, through the weighted bound
\eqref{eq:trunc_weighted} \cite[Thm.~3.8]{WangNewBounds2023}.  Without that
hypothesis, \cite[Thm.~4]{WangFaster2020} states
$\norm{f-f_M}_{\infty}\le K\,M^{-k}$ for every $f$ of the class, with a
constant $K$ that is not evaluated.  The algorithm must
fix its degree before any query, from $k$, $\calV_k$ and $\eps$ alone, so it can
use only explicit bounds.  We therefore take every degree from
Corollary~\ref{cor:trunc_degree}, and state the uniform-norm complexities with
$M_\infty(\eta)$, of order $(\calV_k/\eta)^{2/(2k-1)}$, and, when the interior
hypothesis holds, with $M^{\tau}_\infty(\eta)$, of order $(\calV_k/\eta)^{1/k}$.

The hypothesis of the theorem is implied by plain differentiability: when
$f^{(k)}$ is absolutely continuous, $\calV_k=\int_{-1}^{1}\abs{f^{(k+1)}(x)}\,dx$,
so that $f\in C^{k+1}([-1,1])$ gives $\calV_k\le2\norm{f^{(k+1)}}_{\infty}$.  A
complex-valued $f$ is covered by applying the theorem to $\Re f$ and to $\Im f$
separately: if each satisfies the hypotheses with variation at most $\calV_k$,
then $\norm{f-f_M}_{p}\le\norm{\Re f-(\Re f)_M}_{p}+\norm{\Im f-(\Im f)_M}_{p}$
obeys the three bounds with the constants doubled, and the degrees of
Corollary~\ref{cor:trunc_degree} are taken at $\eta/2$. We carry both norms
because readout schemes are compared under both: the uniform norm controls $f$
pointwise, and the $2$-norm is the one in which quantum states are naturally
close.  

When $f$ extends analytically off the interval, the algebraic decay of the
error is replaced by a geometric one, and the truncation degree collapses from
a power of $1/\varepsilon$ to a logarithm.

\begin{theorem}[Truncation degree, analytic case]
\label{thm:truncation_analytic}
Let $\rho>1$ and let $f$ be analytic inside and on the Bernstein ellipse
$E_\rho$ with foci $\pm1$ and semiaxes summing to $\rho$, and set
\begin{equation}
  \label{eq:Drho}
  D_\rho=\frac{2\,L(E_\rho)}{\pi\sqrt{\rho^{2}-1}}\,
  \max_{z\in E_\rho}\abs{f(z)} ,
\end{equation}
$L(E_\rho)$ being the length of the circumference of $E_\rho$.  Then for every $M\ge0$,
\begin{align}
  \label{eq:trunc_analytic_inf}
  \norm{f-f_M}_{\infty}&\le\frac{D_\rho}{\rho^{M}}
  \left[\frac{(M+1)^{1/2}}{\rho-1}+\frac{(M+1)^{-1/2}}{(\rho-1)^{2}}\right],\\
  \label{eq:trunc_analytic_2}
  \norm{f-f_M}_{2}&\le\frac{D_\rho}{\sqrt{\rho^{2}-1}}\,\rho^{-M} ,
\end{align}
and \eqref{eq:trunc_analytic_inf} is optimal, in that it cannot be improved in
any negative power of $M$.  Consequently, for $\varepsilon\in(0,1]$ and for
either norm the accuracy $\norm{f-f_M}_{p}\le\varepsilon$ is reached at the
same degree
\begin{equation}
  \label{eq:trunc_degree_analytic}
  M=M_\rho=\calO_\rho\!\left(1+
  \frac{\log(1+D_\rho/\varepsilon)}{\log\rho}\right) ,
\end{equation}
the constant implied by $\calO$ depending on $\rho$.
\end{theorem}

The uniform-norm bound \eqref{eq:trunc_analytic_inf} and its optimality are
Theorem~2 of Ref.~\cite{WangFaster2020}; the $2$-norm bound and the degree
follow from the coefficient bound of the same reference and are proved in
Appendix~\ref{app:proofs_1d}.

The geometric rate of Theorem~\ref{thm:truncation_analytic} does not
contradict the impossibility theorem for equispaced data
\cite{PlatteTrefethenKuijlaars}, by which polynomial interpolation from
equispaced samples diverges for many analytic functions and no stable method
converges geometrically in the number of samples.  QLR does not interpolate
the samples.  It computes the coefficients $a_m$ by quadrature, whose error,
the residue \eqref{eq:delta_bound}, decreases only algebraically in $\Ngrid$,
as $\Ngrid^{-2}$.  What converges geometrically is the truncated Legendre
series as its degree $M$ grows; the queries pay for $M$, while the grid only has
to be fine enough for the residue, which costs qubits.

\subsection{End-to-end readout}
\label{ssec:readout}

With the truncation degree fixed, the readout of the whole function is a matter
of running Theorem~\ref{thm:coefficient} once per coefficient and adding the
resulting errors.

\begin{theorem}[Readout of the function]
\label{thm:readout}
Let $\Re f$ and $\Im f$ each satisfy the hypotheses of
Theorem~\ref{thm:truncation} for some $k\ge1$, with variation at most
$\calV_k$, this being no restriction for real $f$, and put $\nu=1$ for real
and $\nu=2$ for complex $f$.  Let $\ket\psi$ encode $f$
on the grid \eqref{eq:uniform_grid} through the oracle $\Upsi$ of
Sec.~\ref{ssec:encoding}, of depth $D_\psi$.  Let $\varepsilon\in(0,1]$,
$\gamma\in(0,1)$ and $p\in\{2,\infty\}$, let $\theta\in(0,1)$ be the share of
the error left to the truncation, and let $M$ be a degree with
$\norm{f-f_{M}}_{p}\le\theta\varepsilon$.  The explicit degrees of
Corollary~\ref{cor:trunc_degree}, computable before any query from $k$,
$\calV_k$ and $\varepsilon$, are such degrees; with the shares
\begin{equation}
  \label{eq:theta_opt}
  \theta_2=\frac{3}{2k+4} ,
  \qquad
  \theta_\infty=\frac{5}{2k+4} ,
  \qquad
  \theta^{\tau}_\infty=\frac{5}{2k+5}
\end{equation}
they are
\begin{equation}
  \label{eq:readout_degrees}
  \begin{aligned}
  M_2&=M_2(\theta_2\varepsilon/\nu)
     =\calO\big(1+(\calV_k/\varepsilon)^{2/(2k+1)}\big) , &&p=2 ,\\
  M_\infty&=M_\infty(\theta_\infty\varepsilon/\nu)
     =\calO\big(1+(\calV_k/\varepsilon)^{2/(2k-1)}\big) , &&p=\infty ,
  \end{aligned}
\end{equation}
and, when $\Re f$ and $\Im f$ also satisfy the interior hypothesis of
Corollary~\ref{cor:trunc_degree},
$M^{\tau}_\infty=M^{\tau}_\infty(\theta^{\tau}_\infty\varepsilon/\nu)
=\calO\big(M_0+1+(\calV_k/\varepsilon)^{1/k}\big)$ for $p=\infty$, the
constants depending on $k$ and $\tau$.  Let $\Ngrid=2^{n}$ satisfy
$\Ngrid\ge8(M+1)^{3/2}+1$ and
\begin{align}
  \label{eq:readout_grid}
  \Ngrid&=\Omega\Big(M^{2}\Big(\frac{C_f}{\varepsilon}\Big)^{1/2}\Big) ,
   &&p=\infty ,\\
  \Ngrid&=\Omega\Big(M^{3/2}\Big(\frac{C_f}{\varepsilon}\Big)^{1/2}\Big) ,
   &&p=2 ,\nonumber
\end{align}
with $C_f$ the constant of \eqref{eq:delta_bound}. Then there is a quantum
algorithm that outputs $M+1$ classical numbers $\hat a_0,\dots,\hat a_{M}$
such that the polynomial $\tilde f=\sum_{m=0}^{M}\hat a_m P_m$ obeys
$\norm{f-\tilde f}_{p}\le\varepsilon$ with probability at least $1-\gamma$.  It
acts on the $n$-qubit register together with
$\calO\big(n+\log((M+1)/\varepsilon)\big)$ ancillas, and uses
\begin{align}
  \label{eq:readout_queries}
  &\calO\!\left(\frac{(M+1)^{5/2}}{(1-\theta)\varepsilon}
  \log\frac{M+1}{\gamma}\right) ,
  &&p=\infty ,\\
  &\calO\!\left(\frac{(M+1)^{3/2}}{(1-\theta)\varepsilon}
  \log\frac{M+1}{\gamma}\right) ,
  &&p=2 ,\nonumber
\end{align}
controlled queries to $\Upsi$.  Its total sequential depth is $D_\psi$ times
\eqref{eq:readout_queries} plus the Legendre-side term
\begin{align}
  \label{eq:readout_cost}
  &\calO\!\left(\frac{(M+1)^{4}}{(1-\theta)\varepsilon}
  \log n\,\log\frac{M+1}{\gamma}\right) ,
  &&p=\infty ,\\
  &\calO\!\left(\frac{(M+1)^{3}}{(1-\theta)\varepsilon}
  \log n\,\log\frac{M+1}{\gamma}\right) ,
  &&p=2 .\nonumber
\end{align}
\end{theorem}

The proof is in Appendix~\ref{app:proofs_1d}.  The total sequential depth adds
up the $M+1$ coefficient estimations, performed one after another.  The deepest
single circuit is one amplitude-estimation run for the coefficient of degree
$M$, of depth
$\calO\big((M+1)^{3/2}\varepsilon^{-1}(D_\psi+(M+1)^{3/2}\log n)\big)$
for $p=\infty$ and
$\calO\big((M+1)^{1/2}\varepsilon^{-1}(D_\psi+(M+1)^{3/2}\log n)\big)$ for $p=2$,
and its phase register accounts for the $\log(1/\varepsilon)$ in the number of
ancillas.  The shares \eqref{eq:theta_opt} minimize the leading algebraic
factor of the query count for the corresponding degree, treating the logarithms
as slowly varying, so the exact finite-precision optimum can shift slightly;
any fixed $\theta$ changes the counts by a constant factor only.

Inserting the explicit degrees \eqref{eq:readout_degrees} into
\eqref{eq:readout_queries}, the solver is queried
\begin{align}
  \label{eq:readout_explicit}
  &\calO\!\left(\frac1\varepsilon\Big[1+\Big(\frac{\calV_k}{\varepsilon}\Big)^{\frac{3}{2k+1}}\Big]
   \log\frac{1+\calV_k/\varepsilon}{\gamma}\right) ,
  &&p=2 ,\\
  &\calO\!\left(\frac1\varepsilon\Big[1+\Big(\frac{\calV_k}{\varepsilon}\Big)^{\frac{5}{2k-1}}\Big]
   \log\frac{1+\calV_k/\varepsilon}{\gamma}\right) ,
  &&p=\infty ,\nonumber
\end{align}
times, the constants depending on $k$, and with the interior degree
$M^{\tau}_\infty$
\begin{equation*}
  \calO\!\left(\frac1\varepsilon\Big[M_0+1+\Big(\frac{\calV_k}{\varepsilon}\Big)^{\frac1k}\Big]^{5/2}
  \log\frac{M_0+1+\calV_k/\varepsilon}{\gamma}\right)
\end{equation*}
times in the uniform norm, the constants depending also on $\tau$.  At fixed
$\calV_k$ these are $\varepsilon^{-1-3/(2k+1)}$, $\varepsilon^{-1-5/(2k-1)}$ and
$\varepsilon^{-1-5/(2k)}$ up to logarithms.  Each exponent decreases with the
smoothness of $f$ and approaches the Heisenberg-limited $\calO(\varepsilon^{-1})$
as $k\to\infty$.  In the $2$-norm the explicit degree $M_2$ has the order of the
true truncation error, so nothing is lost.  In the uniform norm the explicit
degree $M_\infty$ comes from the bound of rate $M^{-k+1/2}$; the interior
degree $M^{\tau}_\infty$ lowers the power of $1/\varepsilon$ at the price of the
interior hypothesis, a property of $f$ to be known in advance.

The same algorithm covers the analytic class unchanged, only the truncation
degree being different.

\begin{corollary}[Readout of an analytic function]
\label{cor:readout_analytic}
Let $\Re f$ and $\Im f$ each satisfy the hypotheses of
Theorem~\ref{thm:truncation_analytic} for some $\rho>1$, and let
$\varepsilon$, $\gamma$, $p$ and $\Upsi$ be as in
Theorem~\ref{thm:readout}, with the share $\theta=\tfrac13$ in both norms.  Then the conclusion of
Theorem~\ref{thm:readout} holds in both norms with $M=M_\rho$, the logarithmic
degree \eqref{eq:trunc_degree_analytic} at accuracy $\theta\varepsilon$: the
algorithm uses
\begin{align}
  \label{eq:readout_analytic}
  &\calO\!\left(\frac{(M_\rho+1)^{5/2}}{\varepsilon}
   \log\frac{M_\rho+1}{\gamma}\right) ,
  &&p=\infty ,\\
  &\calO\!\left(\frac{(M_\rho+1)^{3/2}}{\varepsilon}
   \log\frac{M_\rho+1}{\gamma}\right) ,
  &&p=2 ,\nonumber
\end{align}
controlled queries to $\Upsi$, and its total sequential depth is $D_\psi$ times
\eqref{eq:readout_analytic} plus
\begin{align}
  \label{eq:readout_cost_analytic}
  &\calO\!\left(\frac{(M_\rho+1)^{4}\log n}{\varepsilon}
   \log\frac{M_\rho+1}{\gamma}\right) ,
  &&p=\infty ,\\
  &\calO\!\left(\frac{(M_\rho+1)^{3}\log n}{\varepsilon}
   \log\frac{M_\rho+1}{\gamma}\right) ,
  &&p=2 .\nonumber
\end{align}
\end{corollary}

Inserting the degree \eqref{eq:trunc_degree_analytic} into
\eqref{eq:readout_analytic}, the solver is queried
\begin{align}
  \label{eq:readout_analytic_explicit}
  &\calO\!\left(\frac{L_\rho^{3/2}}{\varepsilon}\log\frac{L_\rho}{\gamma}\right) ,
  &&p=2 ,\\
  &\calO\!\left(\frac{L_\rho^{5/2}}{\varepsilon}\log\frac{L_\rho}{\gamma}\right) ,
  &&p=\infty ,\nonumber
\end{align}
times, with $L_\rho=1+\log(1+D_\rho/\varepsilon)/\log\rho$ and the constants
depending on $\rho$.  Both counts are $1/\varepsilon$ times powers of
$\log(1/\varepsilon)$, so the readout of an analytic function is
Heisenberg-limited up to polylogarithms, in either norm, for an arbitrary
complex $f$.  The factor $1/\log\rho$ in $L_\rho$ grows as $\rho\to1$, that
is, as $f$ approaches a function that is not analytic on a neighborhood of
$[-1,1]$.

The output of Theorem~\ref{thm:readout} and Corollary~\ref{cor:readout_analytic}
is $M+1$ numbers, with $M=M_\rho$ in the analytic case.  The polynomial
$\tilde f$ can be evaluated anywhere on $[-1,1]$ in $\calO(M)$ operations,
differentiated or integrated without further access to the quantum computer.
The cost depends on $\Ngrid$ only through $n=\log_2\Ngrid$, which enters the
depth through $\log n$ and the size and the number of ancillas linearly, and,
apart from $D_\psi$, the encoded function enters only through $\calV_k$ and
$k$, or through $\rho$ and $D_\rho$ in the analytic case.  Algorithm~\ref{alg:qlr} collects the whole procedure.

\begin{figure}[t]
\algcaption{Quantum Legendre readout (QLR)}{alg:qlr}
{\small
\begin{algorithmic}[1]
\Statex \textbf{Input:} controlled access to $\Upsi$; smoothness order $k$ and
  variation bound $\calV_k$; an estimated bound on $C_f$ of
  \eqref{eq:delta_bound}; accuracy $\varepsilon$; failure probability
  $\gamma$; norm $p\in\{2,\infty\}$.
\Statex \textbf{Output:} $\hat a_0,\dots,\hat a_{M}$ such that
  $\tilde f=\sum_{m\le M}\hat a_mP_m$ obeys $\norm{f-\tilde f}_{p}\le\varepsilon$
  with probability at least $1-\gamma$.
\Statex \vspace{1pt}\hrule\vspace{2pt}
\Statex \emph{Classical preprocessing.}
\State $\theta\gets\theta_p$ of \eqref{eq:theta_opt}; $M\gets$ the explicit
  degree of Corollary~\ref{cor:trunc_degree} at accuracy $\theta\varepsilon$
  ($\theta\varepsilon/2$ for complex $f$), that is $M_2$ or $M_\infty$ of
  \eqref{eq:readout_degrees}, or $M^{\tau}_\infty$ with
  $\theta=\theta^{\tau}_\infty$ when the interior hypothesis is known to hold; take $\varepsilon''_m$ and
  $\gamma'$ from \eqref{eq:budget_split} in Appendix~\ref{app:proofs_1d}; check $\Ngrid\ge8(M+1)^{3/2}+1$ and
  $(M+\frac12)(M+1)^{2}h^{2}C_f\le\varepsilon''_M/16$; set $\nu=1$ for real and $\nu=2$ for complex $f$.
\State For every $m\le M$ evaluate in closed form the conversion factor
  $\Lambda_m$ of \eqref{eq:dictionary} and the weighted filling factor
  $\alpha_m^{w}$ of \eqref{eq:alpha_w} exactly, at $\calO(m^{2})$ cost each,
  the constant $p_n$ of \eqref{eq:pn} in Appendix~\ref{app:ramp}, and the estimation target
  $\delta_m=15\varepsilon''_m/(32\sqrt\nu\,\Lambda_m)$.
\Statex \emph{Quantum loop.}
\For{$m=0,\dots,M$}
  \State Block-encode the ramp $2L_{\Ngrid}-\mathds{1}$ exactly, with one
    round of exact amplification (Lemma~\ref{lem:exact_ramp} of Appendix~\ref{app:ramp}), and apply
    generalized quantum signal processing to $P_m$, obtaining $U_m$, which
    flags $\ket{P_m}$ with amplitude $\alpha_m$
    (Thm.~\ref{thm:legendre_prep}); for $m=0$, $U_0=H^{\otimes n}$.
  \State Apply the trapezoidal weights $W$ with two multiply controlled
    rotations and amplify with $\calO(\sqrt{m+1})$ exact rounds (Lemma~\ref{lem:exact_aa} of Appendix~\ref{app:ramp}), giving $V_m^{w}$
    which prepares the weighted state $\ket{P_m^{w}}$ exactly
    (Cor.~\ref{cor:weighted}).
  \State $G\gets V_m^{w\dagger}\big(\mathds{1}_{a}\otimes\Upsi\big)$.
  \State Hadamard test on $G$, then amplitude estimation with
    $Q_m=\lceil\pi/\delta_m+\pi\rceil$ rounds; the median of $R$
    repetitions, $R$ the smallest odd integer with binomial tail
    \eqref{eq:R_median} of Appendix~\ref{app:proofs_qlr} at most $\gamma'/\nu$, gives $\hat\mu^{\rm re}$.
  \State Repeat with $S^{\dagger}$ on the control qubit to get
    $\hat\mu^{\rm im}$; omit this step when $f$ is real.
  \State $\hat a_m\gets\Lambda_m\big[(2\hat\mu^{\rm re}-1)
    +i\,(2\hat\mu^{\rm im}-1)\big]$, without the imaginary term when $f$ is
    real.
\EndFor
\Statex \emph{Classical postprocessing.}
\State \Return the coefficients $\hat a_0,\dots,\hat a_M$, from which
  $\tilde f$ is evaluated at any point by Clenshaw recurrence in $\calO(M)$
  operations.
\end{algorithmic}}
\end{figure}

\section{Several variables}
\label{sec:multivariate}

Solvers for partial differential equations in $d$ spatial variables deliver
their solution on a tensor grid, one register per variable, as in
\eqref{eq:multivariate_encoding}.  Readout then faces a second exponential
besides the one in $n$: a $d$-variate expansion truncated at degree $M$ in each
variable has $(M+1)^{d}$ coefficients.

We take $n_\ell=n$ and $\Ngrid_\ell=\Ngrid=2^{n}$ grid points per axis, so that
$h=2/(\Ngrid-1)$ as before; unequal registers change nothing but the notation.
For a multi-index $\mathbf m=(m_1,\dots,m_d)\in\N_0^{d}$ we write
\begin{align}
  \label{eq:tensor_legendre}
  P_{\mathbf m}(\mathbf x)&=\prod_{\ell=1}^{d}P_{m_\ell}(x_\ell) ,\\
  a_{\mathbf m}&=\prod_{\ell=1}^{d}\Big(m_\ell+\tfrac12\Big)
  \int_{[-1,1]^{d}}f\,P_{\mathbf m}\,d\mathbf x ,\nonumber
\end{align}
so that $f=\sum_{\mathbf m}a_{\mathbf m}P_{\mathbf m}$, the tensor Legendre
polynomials being an orthogonal basis of $L^{2}([-1,1]^{d})$.  The quantum part
of QLR extends directly.  Since $P_{\mathbf m}$ is a product of one-variable
polynomials, its state is a product of one-variable Legendre states, one per
register, each prepared by the circuit of Sec.~\ref{sec:ramp}, and the $d$
circuits run in parallel.  The number of coefficients needs a different
truncation.  For functions with bounded mixed derivatives, the coefficients
that matter are those whose degrees have a small product $m_1m_2\cdots m_d$,
rather than a small maximum.  Keeping only those, a set known as the
hyperbolic cross (Sec.~\ref{ssec:hyperbolic}), reduces the count from
$(M+1)^{d}$ to about $M(\log M)^{d-1}$.

\subsection{Tensor states and the residue}
\label{ssec:tensor_states}

The tensor product
$\ket{P_{\mathbf m}^{w}}=\bigotimes_{\ell}\ket{P_{m_\ell}^{w}}$ of the weighted
states of Corollary~\ref{cor:weighted} is a product state across the $d$
registers.  Its amplitude on $\ket{\mathbf j}$ is proportional to
$w_{\mathbf j}P_{\mathbf m}(\mathbf x_{\mathbf j})$, with
$w_{\mathbf j}=\prod_\ell w_{j_\ell}$ the weights of the tensor-product
trapezoidal rule, and the circuits $V_{m_\ell}^{w}$ applied to the $d$
registers separately produce it exactly and deterministically, in depth
$\calO\big(\max_\ell(m_\ell+1)^{3/2}\log n\big)$ (Lemma~\ref{lem:tensor_prep}
in Appendix~\ref{app:proofs_multi}).  The dictionary tensorizes with it.
With $f$ normalized as in \eqref{eq:normalization_d} and
$\Lambda_{\mathbf m}=\prod_\ell\Lambda_{m_\ell}$, with $\Lambda_m$ the
conversion factor of \eqref{eq:dictionary}, one has
\begin{equation}
  \label{eq:tensor_dictionary}
  a_{\mathbf m}=\Lambda_{\mathbf m}\braket{P_{\mathbf m}^{w}}{\psi}
  +\Delta_{\mathbf m} ,
\end{equation}
where the residue $\Delta_{\mathbf m}$ is the error of the tensor-product
trapezoidal rule applied to $fP_{\mathbf m}$.  Its size is governed by the
constant $C_{f,d}$ of \eqref{eq:Cfd} in Appendix~\ref{app:proofs_multi}, the
one-dimensional constant $C_f$ of
\eqref{eq:delta_bound} computed along lines parallel to the axes: it bounds
$f$, its partial derivative $\partial_\ell f$ and the variation of
$\partial_\ell f$ along every such line, and it is finite, for instance,
whenever $f\in C^{2}([-1,1]^{d})$.  Lemma~\ref{lem:tensor_residue} in
Appendix~\ref{app:proofs_multi} gives the bound
\begin{equation}
  \label{eq:delta_tensor_bound}
  \abs{\Delta_{\mathbf m}}\le2^{d-1}h^{2}
  \prod_{\ell=1}^{d}\Big(m_\ell+\tfrac12\Big)
  \sum_{\ell=1}^{d}(m_\ell+1)^{2}\;C_{f,d} ,
\end{equation}
which reduces to \eqref{eq:delta_bound} at $d=1$.  Each factor $\Lambda_{m_\ell}$ of $\Lambda_{\mathbf m}$ is
$\Theta\big(\sqrt{m_\ell+1}\big)$ by Lemma~\ref{lem:dictionary}, and
$\Lambda_{\mathbf m}$ is computed classically at cost
$\calO\big(\sum_\ell m_\ell^{2}\big)$.

\subsection{Hyperbolic cross truncation}
\label{ssec:hyperbolic}

The remaining exponential is classical.  Truncating on the full tensor block
$\{\mathbf m:\max_\ell m_\ell\le M\}$ keeps $(M+1)^{d}$ coefficients, and no
readout method that estimates them one by one can avoid paying for each.  The
standard escape is to assume \emph{bounded mixed smoothness} and truncate on
the hyperbolic cross
\cite{BungartzGriebel,DungTemlyakovUllrich,ShenWang2010}
\begin{align}
  \label{eq:hyperbolic_cross}
  \hc{M}&=\Big\{\mathbf m\in\N_0^{d}:\
  \prod_{\ell=1}^{d}\max\{1,m_\ell\}\le M\Big\} ,\\
  f_{\hc{M}}&=\sum_{\mathbf m\in\hc{M}}a_{\mathbf m}P_{\mathbf m} .\nonumber
\end{align}
The function class matched to \eqref{eq:hyperbolic_cross} is the
Legendre-weighted Korobov space of order $k\in\N$,
\begin{equation}
  \label{eq:korobov}
  \calK^{k}=\Big\{f:\ \partial^{\mathbf k}f\in
  L^{2}_{\omega^{\mathbf k}}\big([-1,1]^{d}\big)
  \ \text{ for }\ \abs{\mathbf k}_{\infty}\le k\Big\} ,
\end{equation}
where $\omega^{\mathbf k}(\mathbf x)=\prod_{\ell}(1-x_\ell^{2})^{k_\ell}$, with
seminorm
\begin{equation}
  \label{eq:korobov_seminorm}
  \calV_{k,d}:=\abs{f}_{\calK^{k}}
  =\Big(\sum_{\abs{\mathbf k}_{\infty}=k}\
  \int_{[-1,1]^{d}}\abs{\partial^{\mathbf k}f}^{2}\,
  \omega^{\mathbf k}\,d\mathbf x\Big)^{1/2} .
\end{equation}
Only derivatives of order at most $k$ \emph{in each variable} enter
\eqref{eq:korobov_seminorm}, mixed ones included, rather than those of total
order at most $k$, and this mixed regularity is what makes the cross work.  In
one variable \eqref{eq:korobov_seminorm} is the weighted Sobolev condition
$f^{(k)}\in L^{2}_{(1-x^{2})^{k}}$, which is implied by, but weaker than, the
hypothesis of Theorem~\ref{thm:truncation}.

To decide which coefficients to read, we need a set of indices whose
truncation error can be bounded in advance from $\calV_{k,d}$ alone.  Such a
set follows from writing the seminorm in terms of the coefficients.  The
derivatives of the Legendre polynomials are again orthogonal polynomials, for
the weights $(1-x^{2})^{j}$ that appear in \eqref{eq:korobov_seminorm}
\cite[\S18.9]{DLMF}, so expanding $f$ in the Legendre basis and using
Parseval's identity turns the seminorm into a weighted sum of the squared coefficients $\abs{a_{\mathbf m}}^{2}$, Eq.~\eqref{eq:weighted_identity}
below, with weights known in closed form,
\begin{equation}
  \label{eq:kappa}
  \kappa_{\mathbf m}=\sum_{\abs{\mathbf k}_\infty=k}\
  \prod_{\ell=1}^{d}\lambda_{k_\ell}(m_\ell) ,\qquad
  \norm{P_{\mathbf m}}_{2}^{2}=\prod_{\ell=1}^{d}\frac{2}{2m_\ell+1} ,
\end{equation}
where $\lambda_j(m)=(m+j)!/(m-j)!$ if $m\ge j$ and $\lambda_j(m)=0$ otherwise.
The truncation error is the part of that sum carried by the discarded
coefficients, so keeping the indices whose weight lies below a threshold
$\tau$, the set $\mathcal I_\tau$ of Lemma~\ref{lem:cross}, bounds it
explicitly, in terms of $\calV_{k,d}$ and $\tau$ alone.  The hyperbolic cross then bounds how many indices
$\mathcal I_\tau$ contains and its largest degree.

\begin{lemma}[Korobov truncation]
\label{lem:cross}
Let $d\ge1$, $k\ge1$ and $f\in\calK^{k}$.  Then
\begin{equation}
  \label{eq:weighted_identity}
  \sum_{\mathbf m}\abs{a_{\mathbf m}}^{2}\,\norm{P_{\mathbf m}}_{2}^{2}\,
  \kappa_{\mathbf m}=\calV_{k,d}^{2} ,
\end{equation}
and for every $\tau>0$ the set
$\mathcal I_\tau=\{\mathbf m:\kappa_{\mathbf m}<\tau\}$ obeys
\begin{equation}
  \label{eq:cross_error}
  \norm{f-f_{\mathcal I_\tau}}_{2}\le\frac{\calV_{k,d}}{\sqrt\tau} .
\end{equation}
Define also $\mathcal I_0=\{\mathbf m:\kappa_{\mathbf m}=0\}$. If
$\calV_{k,d}=0$, \eqref{eq:weighted_identity} implies that
$f=f_{\mathcal I_0}$ exactly; this kernel contains the tensor polynomials
with $m_\ell<k$ for every $\ell$.
Moreover $\mathcal I_\tau\subseteq\hc{M}$ for every integer
$M\ge\max\big\{k^{d}\tau^{1/(2k)},\,\max\{1,k-1\}^{d}\big\}$, and for every
$M\ge1$
\begin{equation}
  \label{eq:cross_card}
  \abs{\hc{M}}\le2M\,(2+\ln M)^{d-1} .
\end{equation}
\end{lemma}

In one variable $\kappa_m=\lambda_k(m)$ increases with $m$, so $\mathcal I_\tau$
is an initial segment $\{0,\dots,M\}$, and the lemma gives, for every
$M\ge k-1$,
\begin{equation}
  \label{eq:weighted_tail}
  \norm{f-f_M}_{2}\le\bigg(\frac{(M+1-k)!}{(M+1+k)!}\bigg)^{\!1/2}
  \calV_{k,1} .
\end{equation}

Accuracy $\eta$ in the $2$-norm is therefore reached on $\mathcal I_\tau$ with
$\tau=(\calV_{k,d}/\eta)^{2}$, a set that lies in the cross of size
\begin{align}
  \label{eq:cross_degree}
  M&=\max\Big\{\Big\lceil k^{d}\Big(\frac{\calV_{k,d}}{\eta}\Big)^{1/k}\Big\rceil,\
  \max\{1,k-1\}^{d}\Big\} ,\\
  \abs{\mathcal I_\tau}&\le2M\,(2+\ln M)^{d-1}
  =\calO\!\big(M(2+\ln M)^{d-1}\big) ,\nonumber
\end{align}
The number of coefficients is thus almost independent of $d$.  The dimension survives in the power of the
logarithm and in the factor $k^{d}$ of $M$, neither of which touches the
exponent of $1/\eta$, against the $M^{d}$ of a tensor truncation.  The proof of
Lemma~\ref{lem:cross} is in Appendix~\ref{app:proofs_multi}.

\subsection{Readout in \texorpdfstring{$d$}{d} dimensions}
\label{ssec:multivariate_readout}

The readout in $d$ variables lists $\mathcal I_\tau$ classically before any
query, since the weights $\kappa_{\mathbf m}$ are known in closed form, and
estimates each $a_{\mathbf m}$ with $\mathbf m\in\mathcal I_\tau$ as in one
variable (Theorem~\ref{thm:coefficient}), with the tensor Legendre state
$\ket{P_{\mathbf m}^{w}}$ and the dictionary \eqref{eq:tensor_dictionary}.

\begin{theorem}[Multivariate readout]
\label{thm:multivariate}
Let $f$ on $[-1,1]^{d}$ belong to the Korobov space $\calK^{k}$ of
\eqref{eq:korobov} with $k\ge1$ and seminorm
$\calV_{k,d}$ as in \eqref{eq:korobov_seminorm}, let $f$ satisfy the
hypotheses of Lemma~\ref{lem:tensor_residue} of
Appendix~\ref{app:proofs_multi}, and let
$\ket\psi$ encode $f$ on the tensor grid through the oracle $\Upsi$ of
Sec.~\ref{ssec:encoding}, of depth $D_\psi$.  Let
$\varepsilon\in(0,1]$ and $\gamma\in(0,1)$, let $\theta=3/(2k+3)$ be the share
of the error left to the truncation, let
$\tau=\big(\calV_{k,d}/(\theta\varepsilon)\big)^{2}$, let $\mathcal I_\tau$ be
the set of Lemma~\ref{lem:cross}, including its zero-threshold convention
when $\calV_{k,d}=0$, and let $M$ be the value
\eqref{eq:cross_degree} at $\eta=\theta\varepsilon$, and let $\Ngrid=2^{n}$
satisfy $\Ngrid\ge4\max\{2,d\}(M+1)^{3/2}+1$ and
\begin{equation}
  \label{eq:multi_Ngrid}
  \Ngrid=\Omega\!\left(6^{d/4}\sqrt d\,M^{5/4}\abs{\mathcal I_\tau}^{1/4}
  \Big(\frac{C_{f,d}}{\varepsilon}\Big)^{1/2}\right) ,
\end{equation}
so that $n=\calO\big(d+\log(1+C_{f,d}/\varepsilon)+\log(M+1)
+d\log(2+\ln(M+1))\big)$.
Then there is a quantum algorithm that outputs $\abs{\mathcal I_\tau}$ classical
numbers $\hat a_{\mathbf m}$ such that
$\tilde f=\sum_{\mathbf m\in\mathcal I_\tau}\hat a_{\mathbf m}P_{\mathbf m}$ obeys
$\norm{f-\tilde f}_{2}\le\varepsilon$ with probability at least $1-\gamma$.  It
acts on the $dn$-qubit register together with
$\calO\big(dn+\log(\abs{\mathcal I_\tau}/\varepsilon)\big)$ ancillas and uses
\begin{equation}
  \label{eq:multi_queries}
  \calO\!\left(\frac{M^{3/2}}{\varepsilon}
  (2+\ln M)^{\frac{3(d-1)}{2}}\;
  \log\frac{\abs{\mathcal I_\tau}}{\gamma}\right)
\end{equation}
controlled queries to $\Upsi$, and its total sequential depth is $D_\psi$ times
\eqref{eq:multi_queries} plus the total sequential depth of preparing the Legendre states,
equal to \eqref{eq:multi_queries} multiplied by
$\calO\big(M^{3/2}\log n\big)$ per query.  The deepest single circuit is one
amplitude-estimation run, of depth
$\calO\big(\abs{\mathcal I_\tau}^{1/2}\varepsilon^{-1}
(D_\psi+M^{3/2}\log n)\big)$.
\end{theorem}

Inserting the degree \eqref{eq:cross_degree}, for which
$M\le k^{d}\big[1+(\calV_{k,d}/(\theta\varepsilon))^{1/k}\big]$, into
\eqref{eq:multi_queries}, the solver is queried
\begin{equation}
  \label{eq:multi_explicit}
  \calO\!\left(\frac{k^{3d/2}}{\varepsilon}
  \Big[1+\Big(\frac{\calV_{k,d}}{\theta\varepsilon}\Big)^{\frac1k}\Big]^{\frac32}
  \ell^{\frac{3(d-1)}{2}}\Big(\ell+d\ln\ell+\log\frac1\gamma\Big)\right)
\end{equation}
times, with
$\ell=2+d\ln k+\ln\big(1+(\calV_{k,d}/(\theta\varepsilon))^{1/k}\big)$.  At
fixed $k$, $d$ and $\calV_{k,d}$ this is $\varepsilon^{-1-3/(2k)}$ up to
logarithms, for every $d$: the dimension does not enter the exponent.  The
count never falls below that of reading the $k^{d}$ coefficients whose degrees
are all below $k$: the seminorm does not see them, so they are always read, and
the second entry of \eqref{eq:cross_degree} keeps $M$ large enough to include
them.  The
theorem holds for $d=1$ as well, and there it gives the same $1+3/(2k)$; the
smaller exponent $1+3/(2k+1)$ of Theorem~\ref{thm:readout} comes from its
stronger hypothesis.

The dimension does enter the constants, and some of them grow faster than
exponentially with $d$.  The $\varepsilon^{-d/k}$ that a tensor truncation
would incur has become the factor $(2+\ln M)^{3(d-1)/2}$, the three-halves
power of the logarithmic part of the size of the cross.  At fixed $d$ it is
$\log^{3(d-1)/2}(1/\varepsilon)$, but at fixed $\varepsilon$ it grows
exponentially with $d$, and since $\ln M\ge d\ln k$ when
$\calV_{k,d}/(\theta\varepsilon)\ge1$, its base itself grows with $d$ when
$k\ge2$.  To it adds the factor $k^{3d/2}$ of $M^{3/2}$, which comes from
placing $\mathcal I_\tau$ inside a cross.  Part of this growth cannot be
avoided: as noted above, the $k^{d}$ coefficients whose degrees are all below
$k$ must always be read, so $\abs{\mathcal I_\tau}\ge k^{d}$.

The grid condition \eqref{eq:multi_Ngrid} carries the factor $6^{d/4}\sqrt d$, but it
enters only the number of qubits, which grows by $\calO(d)$ per axis.  The
truncation error itself carries no constant, and state preparation adds no
factor exponential in $d$, since the depth of preparing a tensor state grows
only with the largest degree present.

The Fourier readouts of Ref.~\cite{Huang2025comparison} also rely on mixed
smoothness, but they truncate on a tensor set, so their proved exponents grow
with $d$: $1+3d/(2k+1)$ for periodic functions and, through the even extension,
$\min\{1+d,\,2+2d/3\}$ for non-periodic ones (Table~\ref{tab:comparison}).
The exponent $1+3/(2k)$ of QLR does not.

\subsection{Analytic functions of \texorpdfstring{$d$}{d} variables}
\label{ssec:multivariate_analytic}

Analytic functions are cheaper to read, but they call for a different index
set.  In the Korobov class the coefficients decay with the product of the
degrees, which is why we kept the indices with a small product, the hyperbolic
cross.  For an analytic $f$ they decay geometrically in the sum of the
degrees, roughly as $\rho^{-\abs{\mathbf m}_{1}}$.  The indices to keep
are then those with a small \emph{total} degree $\abs{\mathbf m}_{1}$, the
simplices
\begin{align}
  \label{eq:simplex}
  \mathcal T_{T}&=\big\{\mathbf m\in\N_0^{d}:\ \abs{\mathbf m}_{1}\le T\big\},\\
  \abs{\mathcal T_{T}}&=\binom{T+d}{d} .\nonumber
\end{align}
The cross would keep indices such as $(M,0,\dots,0)$, whose coefficient is
already negligible, and drop $(2,2,\dots,2)$ once $2^{d}>M$, whose
coefficient is not.  Extending the one-variable coefficient bound of
\cite[Lem.~2]{WangFaster2020} to $d$ variables, one variable at a time, gives
the truncation error on $\mathcal T_T$; the proof is in
Appendix~\ref{app:proofs_multi}.

\begin{lemma}[Total-degree truncation of analytic functions]
\label{lem:simplex}
Let $\rho>1$ and let $\Re f$ and $\Im f$ be analytic in each variable inside
and on the Bernstein ellipse $E_\rho$ and bounded on the polyellipse
$E_\rho^{\times d}$, and set
\begin{equation}
  \label{eq:Drho_d}
  D_{\rho,d}=\left(\frac{2\,L(E_\rho)}{\pi\sqrt{\rho^{2}-1}}\right)^{\!d}
  \max_{\mathbf z\in E_\rho^{\times d}}\abs{f(\mathbf z)} ,
\end{equation}
the $d$-dimensional form of \eqref{eq:Drho}.  Then for every $T\ge0$
\begin{equation}
  \label{eq:simplex_error}
  \norm{f-f_{\mathcal T_{T}}}_{2}
  \le\frac{D_{\rho,d}}{(1-\rho^{-2})^{d/2}}\,
  (T+2)^{\frac{d-1}{2}}\,\rho^{-(T+1)} ,
\end{equation}
so that accuracy $\varepsilon$ is reached at
\begin{align}
  \label{eq:simplex_degree}
  T=\calO_\rho\Bigg(1+\frac{1}{\log\rho}\bigg(\log\Big(1+
  \frac{D_{\rho,d}}{\varepsilon}\Big)+d\log d\bigg)\Bigg) .
\end{align}
\end{lemma}

At $d=1$, \eqref{eq:simplex_error} is exactly \eqref{eq:trunc_analytic_2},
and the total degree $T$ is logarithmic in $1/\varepsilon$.  With
Lemma~\ref{lem:simplex}, Theorem~\ref{thm:multivariate} adapts directly: we
truncate on $\mathcal T_{T}$ instead of $\mathcal I_\tau$ and adjust the grid to
the new index set.

\begin{corollary}[Readout of an analytic function of $d$ variables]
\label{cor:multivariate_analytic}
Let $f$ satisfy the hypotheses of Lemma~\ref{lem:simplex}, let $\ket\psi$,
$\varepsilon$ and $\gamma$ be as in Theorem~\ref{thm:multivariate}, let
$\theta=\tfrac13$, and let
$T$ be as in \eqref{eq:simplex_degree} at accuracy $\theta\varepsilon$.  Let
$\Ngrid=2^{n}$ satisfy $\Ngrid\ge4\max\{2,d\}(T+1)^{3/2}+1$ and
\begin{equation}
  \label{eq:simplex_Ngrid}
  \begin{aligned}
  \Ngrid=\Omega\bigg(&\Big(2+\frac{4T}{d}\Big)^{d/4}\sqrt d\,(T+1)
  \binom{T+d}{d}^{\!1/4}\\
  &\times\Big(\frac{C_{f,d}}{\varepsilon}\Big)^{1/2}\bigg) ,
  \end{aligned}
\end{equation}
with $C_{f,d}$ the constant \eqref{eq:Cfd} of Appendix~\ref{app:proofs_multi},
finite because $f$ is analytic on
a neighborhood of $[-1,1]^{d}$, so that
$n=\calO\big(d\log(2+T/d)+\log(1+C_{f,d}/\varepsilon)\big)$.  Then, with
$\mathcal I_\tau$ replaced by $\mathcal T_{T}$ and \eqref{eq:multi_Ngrid} by
\eqref{eq:simplex_Ngrid}, the conclusion of Theorem~\ref{thm:multivariate}
holds and the algorithm uses
\begin{align}
  \label{eq:multi_analytic}
  \calO\!\left(\binom{T+d}{d}^{\!3/2}\frac{1}{\varepsilon}\,
  \log\frac{\abs{\mathcal T_{T}}}{\gamma}\right)
\end{align}
controlled queries to $\Upsi$, which is $\tO(1/\varepsilon)$.
\end{corollary}

Readout of an analytic function of $d$ variables is therefore
Heisenberg-limited up to polylogarithms, exactly as in one dimension, the
dimension entering only through the powers of those logarithms and through the
constants, and the number of qubits stays logarithmic in $1/\varepsilon$.  The
proof of Corollary~\ref{cor:multivariate_analytic} is in
Appendix~\ref{app:proofs_multi}.

\subsection{Joint estimation of the coefficients}
\label{ssec:joint}

The algorithms above give every coefficient its own amplitude estimation, so
their queries add up over the index set $I$ and grow as $\abs{I}^{3/2}$.  The
overlaps can also be estimated together.  With one more qubit $\mathsf c$, let
\begin{equation}
  \label{eq:joint_obs}
  \begin{aligned}
  O_{m}&=\ket1\!\bra0_{\mathsf c}\otimes V_{m}^{w\dagger}
  +\ket0\!\bra1_{\mathsf c}\otimes V_{m}^{w},\\
  \ket\Psi&=\tfrac{1}{\sqrt2}\big(\ket0_{\mathsf c}\ket\psi
  +\ket1_{\mathsf c}\ket{0^{n}}\big),
  \end{aligned}
\end{equation}
the Legendre ancillas being in $\ket0$ in both branches, and the tensor
circuits of Lemma~\ref{lem:tensor_prep} of Appendix~\ref{app:proofs_multi}
in place of $V_m^{w}$ in $d$ variables.  Then $\bra\Psi O_{m}\ket\Psi=\Re\braket{P_{m}^{w}}{\psi}$, and the
same operator with $\ket1\!\bra0_{\mathsf c}$ and $\ket0\!\bra1_{\mathsf c}$
multiplied by $-i$ and $i$ gives the imaginary part.  Each $O_{m}$ is
Hermitian and unitary, and $\ket\Psi$ costs one controlled query to $\Upsi$,
so the algorithm of Huggins \emph{et al.}~\cite{Huggins2022}, which estimates
$K$ such expectation values to a common precision $\delta$ with
$\tO(\sqrt K/\delta)$ queries by gradient estimation \cite{GilyenGradient},
applies.

\begin{corollary}[Joint estimation]
\label{cor:joint}
Under the hypotheses of Theorem~\ref{thm:readout} or of
Corollary~\ref{cor:readout_analytic}, with the same degree $M$ ($M_\rho$ in the
latter), share $\theta$ and grid, there is a quantum algorithm that outputs
$\hat a_0,\dots,\hat a_M$ with
$\norm{f-\sum_{m\le M}\hat a_mP_m}_{p}\le\eps$ with probability at least
$1-\gamma$, using
\begin{equation}
  \label{eq:joint_queries}
  \tO\Big(\frac{M+1}{(1-\theta)\eps}\log\frac{M+1}{\gamma}\Big) ,\qquad
  \tO\Big(\frac{(M+1)^{2}}{(1-\theta)\eps}\log\frac{M+1}{\gamma}\Big)
\end{equation}
controlled queries to $\Upsi$ and $\Upsi^{\dagger}$ for $p=2$ and $p=\infty$,
where $\tO$ hides factors polylogarithmic in $(M+1)/\eps$, and
$\calO\big(n+(M+1)\log((M+1)/\eps)\big)$ ancillas.  Each query comes with one
controlled application of every $V_m^{w}$, $m\le M$, and of its inverse, of
total depth $\calO\big((M+1)^{5/2}\log n+(M+1)\log((M+1)/\eps)\big)$.  Under
the hypotheses of Theorem~\ref{thm:multivariate} or of
Corollary~\ref{cor:multivariate_analytic} the same holds in $d$ variables on
$I=\mathcal I_\tau$ or $I=\mathcal T_T$, with
$\tO\big(\abs{I}\log(\abs{I}/\gamma)/((1-\theta)\eps)\big)$ queries,
$\calO\big(dn+\abs{I}\log(\abs{I}/\eps)\big)$ ancillas and depth
$\calO\big(\abs{I}((M+1)^{3/2}\log n+\log(\abs{I}/\eps))\big)$ per query,
$M$ being the largest degree in $I$.
\end{corollary}

With the explicit degrees of Theorems~\ref{thm:readout}
and~\ref{thm:multivariate}, the query counts of individual and joint
estimation are
\begin{center}
\renewcommand{\arraystretch}{1.3}
\begin{tabular}{lcc}
  \hline\hline
  & individual & joint \\
  \hline
  $2$-norm & $\tO\big(\eps^{-1-3/(2k+1)}\big)$ & $\tO\big(\eps^{-1-2/(2k+1)}\big)$ \\
  uniform norm & $\tO\big(\eps^{-1-5/(2k-1)}\big)$ & $\tO\big(\eps^{-1-4/(2k-1)}\big)$ \\
  uniform, $M^{\tau}_\infty$ & $\tO\big(\eps^{-1-5/(2k)}\big)$ & $\tO\big(\eps^{-1-2/k}\big)$ \\
  $d$ variables & $\tO\big(k^{3d/2}\eps^{-1-3/(2k)}\big)$ & $\tO\big(k^{d}\eps^{-1-1/k}\big)$ \\
  \hline\hline
\end{tabular}
\end{center}
The analytic counts stay $\tO(1/\eps)$.  The uniform norm gains
less because there the coefficient errors add in modulus, weighted by
$\Lambda_m$, so every overlap must be resolved to about $\eps/(M+1)^{3/2}$.
The price is paid in space and on the Legendre side.  The gradient algorithm
keeps one register of $\calO(\log((M+1)/\eps))$ qubits per overlap.  Each query
applies all the Legendre circuits, so the Legendre-side depth per query grows
from $\calO((M+1)^{3/2}\log n)$ to $\calO((M+1)^{5/2}\log n)$, and the whole
computation is one coherent circuit of depth
$\tO\big((M+1)(D_\psi+(M+1)^{5/2}\log n)/\eps\big)$ in the $2$-norm instead of
independent amplitude-estimation runs.  When a query is a run of the solver,
saving queries is usually worth that price.

The trade between qubits and queries can also be tuned.  Splitting the
coefficients into groups of $B$ and estimating the groups one after another,
each jointly, reuses the same registers: the ancillas fall to
$\calO\big(n+B\log((M+1)/\eps)\big)$, while the queries become
$\tO\big((M+1)^{3/2}/(\sqrt B\,\eps)\big)$ in the $2$-norm and
$\tO\big((M+1)^{5/2}/(\sqrt B\,\eps)\big)$ in the uniform norm, with $dn$ and
$\abs{I}$ in place of $n$ and $M+1$ in $d$ variables.  $B=1$ recovers the counts
of individual estimation and $B=M+1$ is Corollary~\ref{cor:joint}.  In
between, with $B=(M+1)^{\beta}$, the exponent of $1/\eps$ moves linearly from
the left column of the table to the right one as $\beta$ goes from $0$ to $1$,
so the readout can use exactly the qubits available.  The proofs are in
Appendix~\ref{app:proofs_multi}.

\subsection{Averages of a multidimensional state}
\label{ssec:average}

In many applications the complete field is not needed, only part of it,
typically a lower-dimensional average: the mean velocity of a turbulent flow,
averaged over its homogeneous directions, which is what we read in
Sec.~\ref{sec:examples}; the zonal mean of an atmospheric field, averaged over
longitude; the density of a plasma, the integral of its Vlasov distribution
over velocities; or the marginal of a probability density evolved by a
Fokker--Planck equation, in finance or population dynamics.  For QLR such an average is cheap.
Because $P_0\equiv1$, its Legendre coefficients are coefficients of the full
field, those with index $0$ in the averaged variables, so QLR reads them
directly, as overlaps with $\ket{P_0^{w}}$ on the averaged registers and with
$\ket{P_{\mathbf m}^{w}}$ on the others, without reading the rest of the
field.  The cost is that of a readout in the remaining variables, set by the
regularity of the average alone; the averaged directions enter only through
the grid.

\begin{corollary}[Readout of an average]
\label{cor:average}
Let $f$ on $[-1,1]^{d}$ satisfy the hypotheses of
Lemma~\ref{lem:tensor_residue} of Appendix~\ref{app:proofs_multi}, write $\mathbf x=(\mathbf y,\mathbf t)$ with
$\mathbf y\in[-1,1]^{d-p}$ and $\mathbf t\in[-1,1]^{p}$, and let
$\bar f(\mathbf t)=2^{-(d-p)}\int_{[-1,1]^{d-p}}f(\mathbf y,\mathbf t)\,d\mathbf y$.
Let $J\subset\N_0^{p}$ be finite, $I=\{(\mathbf0,\mathbf m):\mathbf m\in J\}$,
and suppose that
$\norm{\bar f-\bar f_J}_{2}\le2^{-(d-p)/2}\theta\eps$ for some
$\theta\in(0,1)$, with $\bar f_J$ the Legendre truncation of $\bar f$ on $J$,
and that $\Ngrid$ satisfies the grid conditions of
Theorem~\ref{thm:multivariate} with $\abs{J}$ in place of $\abs{\mathcal I_\tau}$
and $M$ the largest degree in $J$.  Then the algorithm of Theorem~\ref{thm:multivariate} run on $I$ returns
$\hat a_{\mathbf0,\mathbf m}$ such that
$\tilde{\bar f}=\sum_{\mathbf m\in J}\hat a_{\mathbf0,\mathbf m}P_{\mathbf m}$
obeys
\begin{equation}
  \label{eq:average_error}
  \norm{\bar f-\tilde{\bar f}}_{L^{2}([-1,1]^{p})}\le2^{-(d-p)/2}\,\eps
\end{equation}
with probability at least $1-\gamma$, using about
$13.4\,\nu^{3/2}R\,\abs{J}^{3/2}/\big((1-\theta)\eps\big)$ controlled queries
to $\Upsi$, with $R\le4.11\ln(\nu\abs{J}/\gamma)+2$ the number of
amplitude-estimation runs per coefficient, given in \eqref{eq:am_explicit} of
Appendix~\ref{app:proofs_qlr}.
\end{corollary}

The factor $2^{-(d-p)/2}$ is the natural scale: by the Cauchy--Schwarz
inequality $\norm{\bar f}_{2}\le2^{-(d-p)/2}\norm{f}_{2}$, with equality when
$f$ does not depend on $\mathbf y$.  The average is also a quantity that an
overlap method delivers directly, whereas sampling the $\mathbf t$ registers,
amplitude-based readout and tomography of the reduced state all return the
marginal $\int\abs{f}^{2}d\mathbf y$, from which $\int f\,d\mathbf y$ cannot be
recovered when $f$ changes sign.  The proofs of Theorem~\ref{thm:multivariate} and of
Corollary~\ref{cor:average} are in Appendix~\ref{app:proofs_multi}.

\section{Application: mean velocity of wall-bounded turbulence}
\label{sec:examples}

A quantum solver pays off only where classical simulation is out of reach,
and equations in one or two variables are routinely solved classically, so a
meaningful example starts from a field in at least three variables.  As
discussed in Sec.~\ref{ssec:average}, what is wanted from such a field is often
not the field itself but a lower-dimensional average, which QLR reads at the
cost of a readout in the remaining variables.  Our examples are of this kind:
the field is a three-dimensional turbulent flow, and we read its mean
velocity, a function of one or two variables.

When a fluid moves along a solid wall, such as water in a pipe or air over a
wing or a ship hull, it sticks to the wall, and its speed rises from zero to
its bulk value across a thin layer next to it.  At high speeds the flow is
turbulent, full of chaotic eddies of many sizes, and this near-wall turbulence
greatly increases friction: it is responsible for much of the drag on aircraft
and ships and of the energy spent pumping fluids through pipelines
\cite{Pope2000}.  Researchers study it in a few simple geometries that
isolate the wall layer, and we use three of them: the channel, a fluid pushed
by pressure between two parallel plates; Couette flow, a fluid
dragged by two plates moving in opposite directions; and the duct, a pipe of
rectangular cross-section.  Their mean velocity, the average over time and
over the directions in which the flow is statistically uniform, depends only
on the distance to the walls in the channel and Couette flow, and on the
position in the cross-section in the duct.  Its slope at the wall sets the
friction and its integral the flow rate, and it is the main quantity that
engineering turbulence models predict.  Its steep layers near the walls also
suit Legendre polynomials: the nodes of the Legendre polynomial of degree $M$
crowd near the ends of the interval, the closest at a distance of order
$M^{-2}$, while the basis of the best published method
\cite{EfficientQST,FourierReadout,Huang2025comparison}, with the same number
of functions, resolves the interval uniformly, on a scale of order $M^{-1}$.  We read
channel and Couette profiles (Sec.~\ref{ssec:ex_profiles}) and duct cross-sections
(Sec.~\ref{ssec:ex_duct}), compare counts
fixed before reading, and simulate the complete algorithm.

In the intended use the state is the output of a quantum solver of the
Navier--Stokes equations, or of a statistically steady model of the mean flow,
and nothing about it is known before it is read except its regularity.  No
quantum computer can run such a solver yet, so we replace its output by a
classical reference: the mean velocities of published direct numerical
simulations (DNS) \cite{LeeMoser2015,LeeMoser2018,Vinuesa2014duct,Vinuesa2018duct},
classical simulations that solve the Navier--Stokes equations on grids fine
enough to resolve every scale of the turbulence.  These means also give the
exact errors of every truncation.  The counts below are therefore numbers of solver runs:
they are what reading adds on top of the solver, and the cost of each run
belongs to the solver.  That cost is a question for the solver side.  Efficient
quantum algorithms for nonlinear dynamics are established in dissipative
regimes \cite{LiuPNAS2021,Krovi2023}, while for chaotic dynamics producing the
normalized state becomes exponentially expensive in the integration time
\cite{Lewis2024chaotic}.  QLR does not change that cost, since it depends on
the solver only through the regularity of the solution.  Two caveats concern the examples themselves.  First, the mean velocity is an
average over time as well as over the homogeneous directions.  A solver that
returns the flow at one instant gives, after averaging over those directions,
only an approximation of the mean, with statistical fluctuations that shrink
as the box grows; the exact mean requires averaging over many instants, or a
solver of a model for the mean flow itself, such as the Reynolds-averaged
equations.  Second, QLR needs regularity bounds known in advance, and for
turbulent mean profiles no theorem provides them; the guaranteed counts of
Sec.~\ref{ssec:ex_guaranteed} for the profiles therefore use analytic models of the wall
flow, which give such bounds explicitly.
We use turbulence because the DNS provide accurate references over a wide range
of wall-layer thicknesses, and thin wall layers also arise in linear
convection--diffusion problems.  The counts at $\eps=10^{-3}$, from $3\times10^{7}$ to
$2\times10^{10}$ runs, place these readouts in the fault-tolerant regime.  The
Reynolds numbers are those of the available DNS, and statements beyond that
range are extrapolations from the stated models.

\subsection{Protocol}
\label{ssec:ex_protocol}

\paragraph{Cost model.}
A query is one controlled call to the state-preparation oracle $\Upsi$.  We use
the failure probability $\gamma=0.05$ and the explicit amplitude-estimation
constants of \eqref{eq:am_explicit} in Appendix~\ref{app:proofs_qlr}, and
every method receives its own optimal error share $\theta$.  All counts in
this section estimate the coefficients one by one, as in
Algorithm~\ref{alg:qlr}, without the joint estimation of
Sec.~\ref{ssec:joint}, whose constants are not explicit.  A method that
estimates the coefficients of an index set $I$ one by one needs a number of
queries that grows as $\abs{I}^{3/2}$ (Corollary~\ref{cor:average}), so its
count is fixed by the set it must read, and differences between sets are
amplified: ten times fewer coefficients means about thirty times fewer
queries.  We count queries in three ways, which differ in how that set is
chosen.

\emph{Measured:} each method keeps the smallest set of its own prescribed
shape (the lowest degrees for the profiles, the simplex or the hyperbolic
cross for the ducts) whose truncation error, computed from the DNS
coefficients, is below $\theta\eps$.  This is the set the method needs for this
flow, but it is known only after the coefficients are.

\emph{Guaranteed:} the set is fixed before reading, from an a priori bound on
the truncation error, one that uses only regularity information available in
advance, as in Secs.~\ref{sec:reconstruction} and~\ref{sec:multivariate}.  This
is what a user can certify without seeing the data.

\emph{Oracle:} the smallest set of any shape, keeping the largest coefficients
until the error is below $\theta\eps$.  It assumes the coefficients are known
and cannot be realized; we use it only to check that the comparison does not
depend on the choice of shape.  The code that produces every count of this
section is openly available \cite{QLRcode}.

\paragraph{Comparators and data.}
The main comparator is the cosine readout \cite{EfficientQST}, the best
published method for these problems, which is what
QST-CP computes on the solver's uniform grid; on Chebyshev-node data it would
reach the exponent of QLR (Table~\ref{tab:comparison}), but producing such data
is not the solver's task.  We also evaluate Fourier and CDF--Chebyshev readout
\cite{FourierReadout,Huang2025comparison,ExponentiallyImproved,RendonSmid}.
Cosine and Fourier readout receive the same overlap-estimation machinery and
error allocation as QLR, so that the comparison isolates the index set.
Tables~\ref{tab:profiles} and~\ref{tab:duct} compare the measured counts of QLR
and the cosine readout through their ratio $Q_{\rm cos}/Q_{\rm QLR}$,
and Table~\ref{tab:guaranteed} compares their guaranteed counts in the same
way.  With the joint
estimator of Corollary~\ref{cor:joint} both counts would grow as $\abs{I}$, and
the advantage would fall to the ratio of the index sets, $14$--$43$ at
$\eps=10^{-3}$.  The profiles use published DNS means for channels and Couette flow
\cite{LeeMoser2015,LeeMoser2018} and for rectangular ducts
\cite{Vinuesa2014duct,Vinuesa2018duct}; the guaranteed counts for the profiles use
analytic wall-flow models.  Appendix~\ref{app:examples} gives the models, the
mode sets, the interpolation of the data and the coefficient calculations.

\paragraph{The grid.}
Classical simulations of wall turbulence place more points near the walls,
where the velocity changes fastest, while QLR assumes a uniform grid.  We
therefore model the quantum solver with a uniform grid fine enough to capture
the thinnest layer of the flow, the one in contact with the wall.  Across the
channel this takes between $2^{8}$ and $2^{14}$ points, that is $8$--$14$
qubits in the direction normal to the wall, the number growing with the
Reynolds number.  The full three-dimensional grid, with the two directions
along the wall, is far larger, up to about $10^{11}$ points or $37$ qubits in
our largest case, but those directions are averaged, and QLR applies no
Legendre circuit there.  QLR also needs the grid to be fine enough that the
residue of Sec.~\ref{ssec:dictionary}, the difference between the overlap
measured on the grid and the exact coefficient, stays below its share of the
error.  For the profiles, the bound \eqref{eq:delta_bound} asks for $15$--$25$
qubits, while the residue actually observed needs only $9$--$18$.  A uniform
grid is not free for the solver: it has $2$--$11$ times as many points across
the channel as the classical grids, and it makes diffusive equations harder to
solve.  That cost belongs to the solver and is outside this comparison;
Appendix~\ref{app:ex_numerics} gives the details.

\paragraph{Averages and the energy fraction.}
In both examples we read an average of the flow, as in
Sec.~\ref{ssec:average}.  The mean profile of a channel or of Couette flow is
the velocity along the flow, averaged over the two directions parallel to the
walls; the mean velocity of a duct is averaged along the duct.  These averaged
directions are periodic in the simulations, and on their registers QLR uses
the uniform superposition $H^{\otimes n}\ket{0^{n}}$, whose overlap is the
rectangle rule, accurate to every order in $h$ for a smooth periodic function,
so they add a negligible residue.

One more factor enters the cost.  The quantum state is normalized as a whole,
turbulent fluctuations included, so the mean carries only a fraction
\begin{equation}
  \label{eq:norm_fraction}
  \phi=\frac{\norm{\bar f\otimes1}_{2}^{2}}{\norm{f}_{2}^{2}}\le1
\end{equation}
of its squared norm.  To read the mean with error $\eps$ relative to its own
size, QLR must therefore work at the slightly finer accuracy $\eps\sqrt\phi$.
For the channel and the ducts $\phi\approx0.99$, so the factor is negligible;
for Couette flow, whose mean velocity vanishes at the center, it is
$0.66$--$0.82$.  We compute $\phi$ from the published DNS statistics
(Appendix~\ref{app:ex_numerics}).

\subsection{Mean velocity profiles: channel and Couette flow}
\label{ssec:ex_profiles}

The flows obey the incompressible Navier--Stokes equations
\begin{equation}
  \label{eq:navier_stokes}
  \partial_t\mathbf u+(\mathbf u\cdot\nabla)\mathbf u
  =-\frac1\rho\nabla p+\nu\nabla^{2}\mathbf u ,\qquad
  \nabla\cdot\mathbf u=0 ,
\end{equation}
for the velocity $\mathbf u$, the pressure $p$, the density $\rho$ and the
kinematic viscosity $\nu$, with the fluid at rest relative to each wall and
periodic conditions along the walls.  The channel is driven by a pressure
gradient, and Couette flow by walls moving in opposite directions.  The
friction Reynolds number $Re_\tau=u_\tau h/\nu$, with $h$ the half-gap and
$u_\tau$ the friction velocity set by the shear stress at the wall, is the
ratio between the half-gap and the thickness of the layer next to the wall,
the viscous length $\nu/u_\tau$; at $Re_\tau=5186$ that layer is about $5000$
times thinner than the half-gap.

\begin{figure*}[t]
  \centering
  \includegraphics[width=\textwidth]{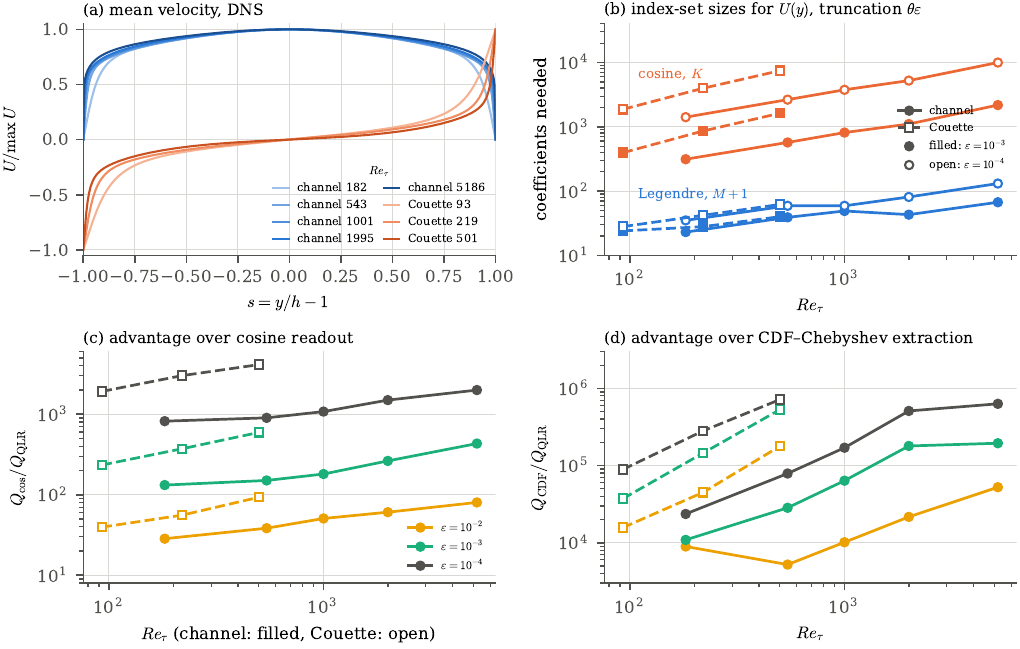}
  \caption{Mean velocity profiles.  (a) Mean velocity of turbulent channel flow (blue)
  and plane Couette flow (orange) from DNS
  \cite{LeeMoser2015,LeeMoser2018}, normalized by its maximum; the wall
  layers thin as $Re_\tau$ grows.  (b) Number of Legendre coefficients $M+1$
  and of cosine modes $K$ needed for truncation error $\theta\eps$, each at
  its optimal share, at $\eps=10^{-3}$ (filled) and $10^{-4}$ (open).  (c) Ratio of the query
  counts of the cosine readout and QLR.  (d) Ratio of the query counts of
  CDF--Chebyshev extraction~\cite{ExponentiallyImproved,RendonSmid}, with
  all of its constants set to one and its optimal shift, and QLR.  In (c)
  and (d) colors mark the accuracy, filled circles the channel and open
  squares Couette flow.}
  \label{fig:profiles}
\end{figure*}

We read the mean velocity along the flow, $U(y)$, across a channel or between
the moving walls of Couette flow (Fig.~\ref{fig:profiles}a), with the coordinate across the gap mapped to
$s=y/h-1\in[-1,1]$.  The channel profile is even and nonnegative; the Couette
profile is odd and changes sign, which tests that QLR recovers signed
coefficients.  We use the DNS of Lee and Moser over $Re_\tau=182$--$5186$ for
channels and $93$--$501$ for Couette flow \cite{LeeMoser2015,LeeMoser2018}.
They publish each profile from the wall to the center, as values and slopes at
their grid points.  We extend it to the whole gap by symmetry, evenly for the
channel and oddly for Couette flow, and between grid points we use the cubic
that matches the values and slopes at both ends; Appendix~\ref{app:ex_numerics}
gives the details.

\squeezetable
\begin{table*}[t]
\caption{Mean velocity profiles of channel and Couette flow from DNS
  \cite{LeeMoser2015,LeeMoser2018}.  All counts are measured
  (Sec.~\ref{ssec:ex_protocol}).  $\phi$ is the energy fraction
  \eqref{eq:norm_fraction} of the profile in the three-dimensional state;
  $M+1$ is the number of Legendre coefficients and $K$ the number of cosine
  modes \cite{EfficientQST} (low-pass set) for truncation error $\theta\eps$
  relative to $\norm{U}_2$, each method at the share $\theta$ that minimizes
  its own count; $Q_{\rm QLR}$ is the number of controlled queries to $\Upsi$
  for accuracy $\eps=10^{-3}$, with the factor $\phi$ included; the last three
  columns give the ratio $Q_{\rm cos}/Q_{\rm QLR}$ of the query counts, the
  cosine readout being granted the constants of QLR.  To check that the
  interpolation between DNS points does not affect the results, we recomputed
  the table after discarding every second DNS point: the only change is the
  entry marked $^\dagger$, which becomes $46$ and lowers the ratio at
  $\eps=10^{-4}$ in that row from $3016$ to about $2600$.}
\label{tab:profiles}
\begin{ruledtabular}
\begin{tabular}{lrc ccc ccc c ccc}
 & & & \multicolumn{3}{c}{$M+1$} & \multicolumn{3}{c}{$K$} & &
 \multicolumn{3}{c}{$Q_{\rm cos}/Q_{\rm QLR}$} \\
flow & $Re_\tau$ & $\phi$ & $10^{-2}$ & $10^{-3}$ & $10^{-4}$ &
 $10^{-2}$ & $10^{-3}$ & $10^{-4}$ & $Q_{\rm QLR}$ &
 $10^{-2}$ & $10^{-3}$ & $10^{-4}$ \\
\hline
channel & $182$  & $0.991$ & $11$ & $23$ & $35$  & $65$  & $313$  & $1413$ & $2.9\times10^{7}$ & $28$ & $132$ & $820$  \\
channel & $543$  & $0.994$ & $19$ & $39$ & $59$  & $135$ & $571$  & $2647$ & $7.1\times10^{7}$ & $38$ & $150$ & $902$  \\
channel & $1001$ & $0.994$ & $25$ & $49$ & $59$  & $209$ & $813$  & $3765$ & $1.1\times10^{8}$ & $51$ & $181$ & $1078$ \\
channel & $1995$ & $0.995$ & $33$ & $43$ & $81$  & $295$ & $1105$ & $5233$ & $1.4\times10^{8}$ & $61$ & $263$ & $1497$ \\
channel & $5186$ & $0.996$ & $43$ & $67$ & $131$ & $399$ & $2177$ & $9993$ & $2.2\times10^{8}$ & $80$ & $432$ & $1995$ \\
Couette & $93$   & $0.821$ & $16$ & $24$ & $28$  & $96$  & $396$  & $1872$ & $3.4\times10^{7}$ & $40$ & $234$ & $1920$ \\
Couette & $219$  & $0.751$ & $24$ & $28$ & $42^\dagger$ & $186$ & $860$ & $3978$ & $6.5\times10^{7}$ & $56$ & $372$ & $3016$ \\
Couette & $501$  & $0.662$ & $22$ & $40$ & $62$  & $342$ & $1628$ & $7478$ & $1.2\times10^{8}$ & $93$ & $595$ & $4133$ \\
\end{tabular}
\end{ruledtabular}
\end{table*}

\paragraph{Results.}
At $\eps=10^{-3}$ QLR uses $23$--$67$ coefficients for the channel and
$24$--$40$ for Couette flow (Table~\ref{tab:profiles} and
Fig.~\ref{fig:profiles}b,c).  With the same
overlap-estimation machinery, the cosine readout needs $132$--$432$ times more
queries for channels and $234$--$595$ times more for Couette flow, and at
$\eps=10^{-4}$ the ratios rise to $820$--$1995$ and $1920$--$4133$.  At
$Re_\tau=5186$ and $\eps=10^{-3}$, QLR uses $2.2\times10^{8}$ queries, about
$540$ times fewer than the $1.2\times10^{11}$ points of the DNS grid, and at
$\eps=10^{-2}$ about $1.2\times10^{4}$ times fewer; a readout that resolves
the grid point by point needs at least one shot per point
(Table~\ref{tab:comparison}).  These are measured comparisons on DNS profiles;
counts fixed a priori follow in Sec.~\ref{ssec:ex_guaranteed}.

\paragraph{Why the gap opens with the Reynolds number.}
The cosine readout extends the profile evenly beyond the walls, which creates a
kink wherever the profile meets a wall with a nonzero slope.  Its coefficients
then decay only as $k^{-2}$, and a higher $Re_\tau$ makes the slope at the
wall steeper and that slow tail heavier.  Legendre polynomials resolve the
endpoints more densely, and their counts grow more slowly: for the analytic
wall-flow models used in the a priori analysis, the Bernstein-ellipse
parameter shrinks only as $\rho-1=\calO(Re_\tau^{-1/2})$.
Appendix~\ref{app:ex_extended_results} quantifies both trends.

\paragraph{CDF--Chebyshev readout.}
CDF--Chebyshev extraction \cite{ExponentiallyImproved,RendonSmid} needs
$5.2\times10^{3}$--$6.3\times10^{5}$ times more queries than QLR for channels
and $1.6\times10^{4}$--$7.2\times10^{5}$ times more for Couette flow
(Fig.~\ref{fig:profiles}d, Appendix~\ref{app:ex_cdf}).

\paragraph{Quantities derived from the profile.}
In practice one often wants a few numbers derived from the mean profile rather
than the profile itself: the bulk velocity $U_b$, which sets the flow rate, the
centerline velocity $U_c$, and the friction at the wall, which sets the drag.
Each is a linear functional of the profile and can be computed from the
coefficients QLR returns, but two points limit what can be read.

The first is scale.  The state encodes the normalized field $u/\norm{u}$
(Sec.~\ref{ssec:encoding}), so QLR returns the coefficients of $u/\norm{u}$
and cannot distinguish $u$ from $cu$, $c>0$.  It gives ratios directly: the
coefficient of the constant $P_0$ is $a_{\mathbf 0}=U_b/\norm{u}$, and from it
the profile in units of the bulk velocity,
$U(s)/U_b=\sum_ma_{0,0,m}P_m(s)/a_{\mathbf 0}$, or the ratio $U_c/U_b$.  Each
costs only the coefficients it involves; $a_{\mathbf 0}$ alone, to $0.5\%$,
costs about $1.9\times10^{4}$ queries at every $Re_\tau$ of
Table~\ref{tab:profiles}.

The second is the derivative.  The friction at the wall is set by the slope
there, $\tau_w=\rho\nu(dU/dy)_w$, and reading a slope is harder than reading
values: the slope of $P_m$ at the wall is $m(m+1)/2$, so the degree must
resolve the thin layer next to the wall, and the coefficient errors are
amplified by a power of $M$.  The skin-friction coefficient
$c_f=2(u_\tau/U_b)^{2}$ is moreover not a ratio of the kind above, since it
changes when $u$ is replaced by $cu$.  The solver must therefore supply one
physical number, the Reynolds number of the run or the norm $\norm{u}$;
Appendix~\ref{app:ex_wall} gives both routes and their costs.

\subsection{Mean velocity in rectangular ducts}
\label{ssec:ex_duct}

\begin{figure*}[t]
  \centering
  \includegraphics[width=\textwidth]{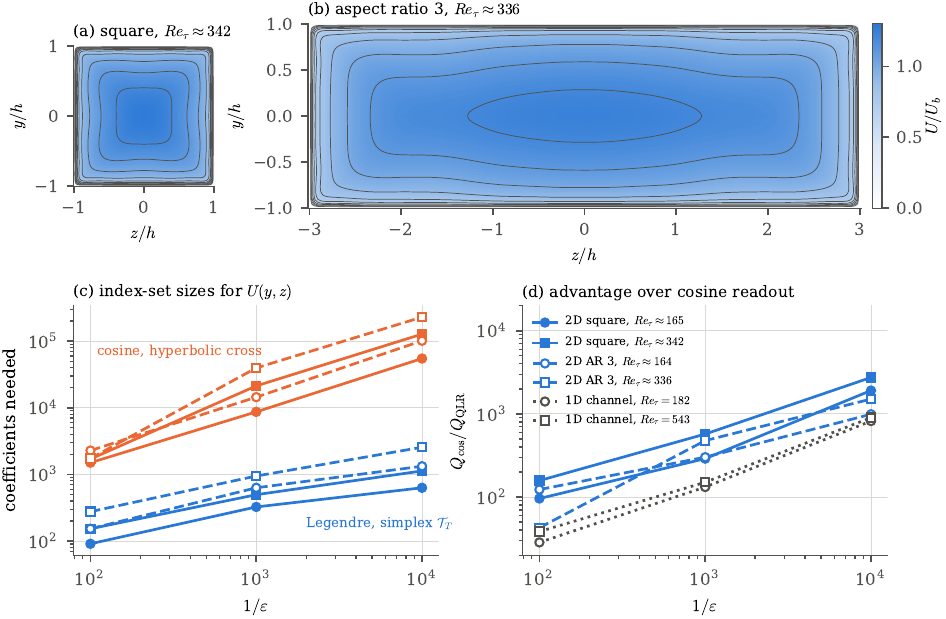}
  \caption{Mean velocity in rectangular ducts.  (a, b) Mean streamwise velocity $U/U_b$ of the
  square duct and of the duct of aspect ratio $3$ at $Re_\tau\approx340$
  (DNS~\cite{Vinuesa2014duct,Vinuesa2018duct}); the isovels bulge towards
  the corners, the imprint of the secondary flow.  (c) Number of
  coefficients needed for truncation error $\theta\eps$, each method at its
  optimal share: Legendre on the simplex (blue) and cosine on its best structured set (orange),
  for the square duct (solid) and aspect ratio $3$ (dashed) at the lower
  (circles) and higher (squares) Reynolds number.  (d) Ratio of the query
  counts of the cosine readout and QLR, against the same ratio for the
  one-dimensional channel profile of Sec.~\ref{ssec:ex_profiles} (dotted).}
  \label{fig:duct}
\end{figure*}

The flow obeys the same equations \eqref{eq:navier_stokes} in a straight pipe
of rectangular cross-section, with the fluid at rest on the four walls and
periodic conditions along the pipe.  We read the mean velocity along the duct,
$U(y,z)$, over the cross-section of ducts of aspect ratio $\mathrm{AR}=1$
(square) and $\mathrm{AR}=3$, the aspect ratio being the width of the
cross-section divided by its height.  Each of the four walls has a thin layer like that of the channel, and
the layers meet at the corners.  There, weak swirling motions in the
cross-section, the secondary flow, carry fast fluid toward the corners, so the
lines of constant velocity bulge toward them (Fig.~\ref{fig:duct}a,b).  The
mean velocity is therefore a genuinely two-dimensional function, not a product
of two channel profiles.  We use the DNS of Vinuesa \emph{et al.}
\cite{Vinuesa2014duct,Vinuesa2018duct}, whose quarter-section data are mirrored
and interpolated to $[-1,1]^2$.  As for the profiles, this is an average extracted from a
three-dimensional state, here over the one homogeneous direction.  We truncate
on the isotropic total-degree simplex $\mathcal T_T$ of
Sec.~\ref{ssec:multivariate_analytic}, which tests the multivariate algorithm
without tuning its index set to the aspect ratio.

\squeezetable
\begin{table*}[t]
\caption{Mean velocity over the cross-section of rectangular
  ducts from DNS \cite{Vinuesa2014duct,Vinuesa2018duct}; $Re_\tau$ is
  averaged over the perimeter.  For each accuracy $\eps$, the measured number of
  Legendre coefficients in the simplex $\mathcal T_T$ (in parentheses, the
  oracle count), the measured number of cosine modes \cite{EfficientQST} in
  the best structured set, the hyperbolic cross, counted without a grid
  (Appendix~\ref{app:examples}; in parentheses, the oracle count), and the ratio $Q_{\rm cos}/Q_{\rm QLR}$ of the query counts,
  each method at its own optimal share.  $Q_{\rm QLR}$ is for
  $\eps=10^{-3}$, with the energy fraction $\phi=0.987$--$0.992$ included.
  The bottom row is the channel profile of Sec.~\ref{ssec:ex_profiles} at a comparable
  Reynolds number.  To check that the interpolation between DNS points does
  not affect the results, we recomputed the simplex counts after discarding
  every second DNS point.  $^\dagger$\,Only this case changes: the mesh is
  too coarse to certify $10^{-4}$, and the count becomes $2415$, which raises
  the ratio to about $1640$; we report the larger count and the smaller
  ratio.  The oracle sets, which are bookkeeping only, are less robust.}
\label{tab:duct}
\begin{ruledtabular}
\begin{tabular}{lc ccc ccc c ccc}
 & & \multicolumn{3}{c}{Legendre $\abs{\mathcal T_T}$ (oracle)} &
 \multicolumn{3}{c}{cosine $K$ (oracle)} & &
 \multicolumn{3}{c}{$Q_{\rm cos}/Q_{\rm QLR}$} \\
AR & $Re_\tau$ & $10^{-2}$ & $10^{-3}$ & $10^{-4}$ &
 $10^{-2}$ & $10^{-3}$ & $10^{-4}$ & $Q_{\rm QLR}$ &
 $10^{-2}$ & $10^{-3}$ & $10^{-4}$ \\
\hline
$1$ & $165$ & $91\,(27)$  & $325\,(72)$  & $630\,(141)$ &
 $1499\,(234)$ & $8675\,(1726)$  & $54770\,(11363)$  & $3.3\times10^{9}$ & $96$  & $290$ & $1911$ \\
$1$ & $342$ & $153\,(28)$ & $496\,(126)$ & $1128\,(266)$ &
 $1701\,(394)$ & $21261\,(3143)$ & $127266\,(21930)$ & $6.5\times10^{9}$ & $158$ & $572$ & $2743$ \\
$3$ & $164$ & $153\,(38)$ & $630\,(101)$ & $1326\,(235)$ &
 $2278\,(397)$ & $14427\,(2705)$ & $101195\,(18274)$ & $8.4\times10^{9}$ & $123$ & $302$ & $990$ \\
$3$ & $336$ & $276\,(28)$ & $946\,(139)$ & $2556^\dagger(398)$ &
 $1736\,(288)$ & $39524\,(5181)$ & $229185\,(35162)$ & $2.2\times10^{10}$ & $43$ & $477$ & $1509^\dagger$ \\
\hline
\multicolumn{2}{l}{1D, $182$} & $11$ & $23$ & $35$ & $65$ & $313$ & $1413$ &
 $2.9\times10^{7}$ & $28$ & $132$ & $820$ \\
\end{tabular}
\end{ruledtabular}
\end{table*}

\paragraph{Results.}
Across the four ducts QLR uses $91$--$2556$ coefficients over
$\eps=10^{-2}$--$10^{-4}$, and at $\eps=10^{-3}$ the cosine readout requires
$290$--$572$ times more queries (Table~\ref{tab:duct} and
Fig.~\ref{fig:duct}c,d).  Compared with the
channel at a similar Reynolds number ($Re_\tau=165$ and $182$, bottom row of
Table~\ref{tab:duct}), the advantage is $2.2$--$3.4$ times larger in the
square duct at every accuracy: the duct has wall layers in both directions and
the cosine readout pays for them in each, so the gap widens with the
dimension, as Sec.~\ref{sec:multivariate} predicts.  The comparison between oracle index sets also favors QLR, so the
result does not come from a convenient choice of truncation shape.  In the
duct of aspect ratio $3$ the near-wall scales differ between the two
directions, and an anisotropic simplex tuned to them lowers the count by a
modest factor (Appendix~\ref{app:ex_extended_results}); choosing its weights
with a guarantee would require direction-specific analyticity bounds, so
Table~\ref{tab:duct} keeps the isotropic set.  We read only the velocity
along the duct.  The secondary flow in the cross-section is also of physical
interest, but its velocities are only $1$--$2\%$ of $U_b$.  Since QLR's error
is measured relative to the norm of the whole state, reading them to a given
relative accuracy from a state that encodes the full velocity needs an $\eps$
about $50$--$100$ times smaller, unless the solver prepares a state that
encodes them alone.

\subsection{Guaranteed counts}
\label{ssec:ex_guaranteed}

\begin{figure*}[t]
  \centering
  \includegraphics[width=\textwidth]{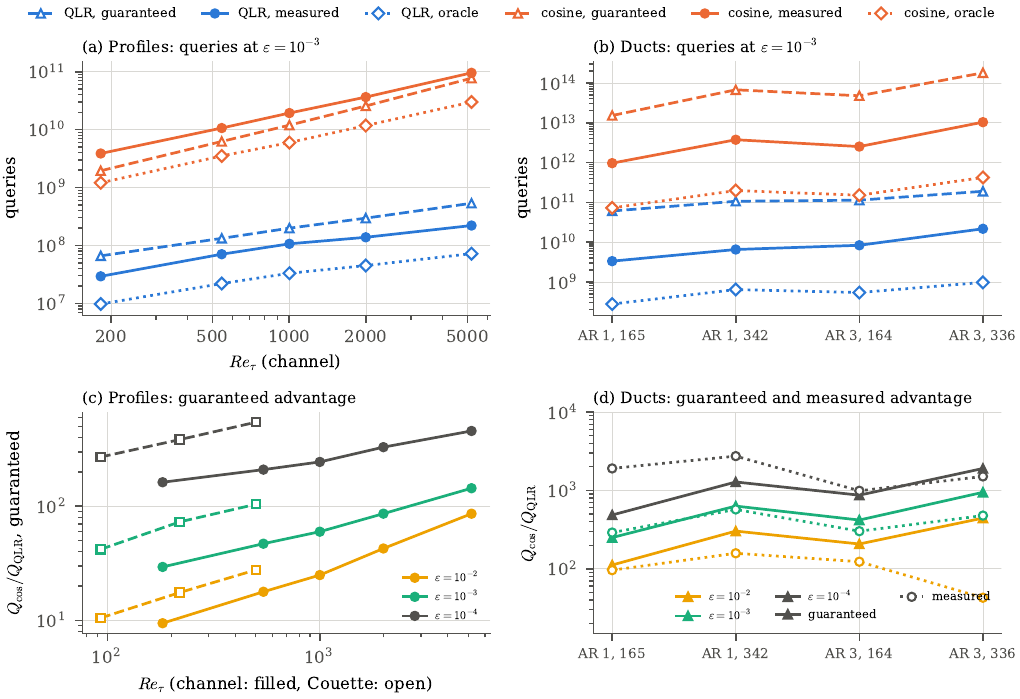}
  \caption{Guaranteed, measured and oracle counts.  (a, b) Queries at
  $\eps=10^{-3}$ for QLR (blue) and the cosine readout (orange): guaranteed
  by the exact bounds of Table~\ref{tab:guaranteed} (triangles), measured on
  the prescribed shape (circles) and oracle
  (diamonds), for the channel profiles of Sec.~\ref{ssec:ex_profiles} and the ducts of
  Sec.~\ref{ssec:ex_duct}.  In (a) the guaranteed cosine set, ordered by its own bound,
  can be smaller than the measured low-pass set, which keeps the modes that
  parity makes negligible; it always exceeds the cosine oracle on the same
  profile.  (c) Guaranteed advantage $Q_{\rm cos}/Q_{\rm QLR}$ for the channel
  (filled) and Couette flow (open) at three accuracies.  (d) Guaranteed
  (solid) and measured (dotted) advantage for the ducts.}
  \label{fig:guaranteed}
\end{figure*}

Measured counts use the observed DNS coefficients and cannot be chosen before
the readout.  Guaranteed counts use only regularity bounds available in
advance.  For the profiles these bounds are evaluated on analytic wall-flow models of the
profiles (Appendix~\ref{app:ex_bounds}) rather than on the finite DNS data;
for the ducts they use the weighted Korobov bounds, since the analytic bound of
Lemma~\ref{lem:simplex} needs the analyticity data of a function known only
on the real square.
Table~\ref{tab:guaranteed} compares each method with its own a priori
guarantee, and Fig.~\ref{fig:guaranteed} shows the three kinds of count side
by side.

\begin{table}[t]
\caption{Guaranteed against guaranteed (Sec.~\ref{ssec:ex_protocol}): ratio $Q_{\rm cos}/Q_{\rm QLR}$ of
  the query counts when each method keeps the coefficients its own a priori
  bound certifies.  ``Standard'' uses the bounds as stated in the theorems of
  Secs.~\ref{sec:reconstruction} and~\ref{sec:multivariate}; ``exact'' uses
  the sharpest bound the same regularity information gives; ``parity'' adds
  the known symmetry of the profile.  ``Standard'': QLR with the best of
  Theorems~\ref{thm:truncation_analytic} and~\ref{thm:truncation} (profiles) or
  the cross of \eqref{eq:cross_degree} (ducts),
  cosine with its first-order bound.  ``Exact'': QLR with the bound
  \eqref{eq:weighted_tail} (profiles) or the level set $\mathcal I_\tau$ of
  Lemma~\ref{lem:cross} (ducts), cosine
  with \eqref{eq:cos_ibp3} of Appendix~\ref{app:ex_bounds} (profiles) or
  its mixed bound (ducts).  ``Parity'': the
  same, with the parity of the profile, known a priori, used by both.  The
  last column repeats the measured ratio of Tables~\ref{tab:profiles}
  and~\ref{tab:duct}.  Every method and every kind of count uses its own
  optimal share.  Ranges are over the Reynolds numbers.  The profile entries depend
  on implementation details of the models and bounds
  (Appendix~\ref{app:ex_bounds}).}
\label{tab:guaranteed}
\begin{ruledtabular}
\begin{tabular}{ccccc}
 $\eps$ & standard & exact & parity & measured \\
\hline
\multicolumn{5}{l}{Channel profiles} \\
$10^{-2}$ & $3.2$--$3.9$ & $9.4$--$86$  & $14$--$91$   & $28$--$80$ \\
$10^{-3}$ & $29$--$33$   & $29$--$144$  & $64$--$187$  & $132$--$432$ \\
$10^{-4}$ & $252$--$296$ & $163$--$458$ & $419$--$906$ & $820$--$1995$ \\
\multicolumn{5}{l}{Couette profiles} \\
$10^{-2}$ & $7.9$--$12$  & $11$--$28$   & $21$--$42$   & $40$--$93$ \\
$10^{-3}$ & $70$--$106$  & $42$--$104$  & $124$--$227$ & $234$--$595$ \\
$10^{-4}$ & $600$--$908$ & $271$--$547$ & $800$--$1627$& $1920$--$4133$ \\
\multicolumn{5}{l}{Ducts} \\
$10^{-2}$ & $11$--$181$  & $112$--$443$ & $39$--$152$  & $43$--$158$ \\
$10^{-3}$ & $16$--$66$   & $250$--$946$ & $90$--$356$  & $290$--$572$ \\
$10^{-4}$ & $36$--$144$  & $486$--$1907$& $199$--$749$ & $990$--$2743$ \\
\end{tabular}
\end{ruledtabular}
\end{table}

\paragraph{Results.}
QLR keeps a query advantage in every case of Table~\ref{tab:guaranteed}.  With
the exact weighted bounds the advantage is at least $9.4$ for the profiles at
every accuracy, and reaches a few hundred at $\eps=10^{-4}$; for the duct
sections it is $110$--$1900$.  The exact weighted bounds are much tighter than
the standard ones, which are the theorems used as stated.  These results
support the Legendre representation for wall-bounded quantities, but the
guarantees remain conditional on the models and the smoothness data, and their
values depend on implementation details, which we quantify in
Appendix~\ref{app:ex_bounds}.

\subsection{End-to-end validation}
\label{ssec:ex_endtoend}

The counts above rest on the error analysis of Secs.~\ref{sec:qlr}
and~\ref{sec:reconstruction}.  To test that analysis as a whole we simulated
the complete algorithm classically, for the $2$-norm readout of functions of
one variable.  On an $n$-qubit closed uniform grid the
amplitudes, the weighted Legendre states $\ket{P_m^{w}}$, the factors
$\alpha_m^{w}$ and $\Lambda_m$ and the overlaps $\braket{P_m^{w}}{\psi}$ are
computed exactly, so that $\Delta_m=a_m-\Lambda_m\braket{P_m^{w}}{\psi}$ is the
exact residue.  Each amplitude-estimation run is sampled from its exact output
distribution \cite{Brassard2002} instead of being simulated gate by gate.  The rounds $Q_m$, the
repetitions $R$, the allocation \eqref{eq:budget_split} of Appendix~\ref{app:proofs_1d} and $\gamma=0.05$ are
those of Algorithm~\ref{alg:qlr}, with the share $\theta$ that minimizes the
count.  We tested two families of functions.  The first is realistic: channel
profiles from the eddy-viscosity model of Appendix~\ref{app:ex_bounds}, with
$Re_\tau$ drawn at random between $150$ and $600$, uniformly in
$\log Re_\tau$, on $n=18$ qubits; they are real, so each coefficient needs one
Hadamard test ($\nu=1$).  The second is a synthetic function, encoded directly
and not the output of any physical model, chosen to test the complex case
($\nu=2$) on $n=16$ qubits:
$f(x)=e^{i\chi}[\tanh(5x)e^{i\beta x}+0.4i/(1.3-x)]$, with a random phase
$\chi$ and frequency $\beta$, which changes sign through a steep step at $x=0$
and has a singularity just outside the interval, at $x=1.3$.  We drew $40$
functions of each family and ran the complete algorithm $250$ times on each,
at $\eps=10^{-2}$ and $10^{-3}$, and added $12\,000$ runs on fixed functions
with $n=12$--$18$, $52\,000$ runs in all.

\begin{figure}[tbp]
  \centering
  \includegraphics[width=\columnwidth]{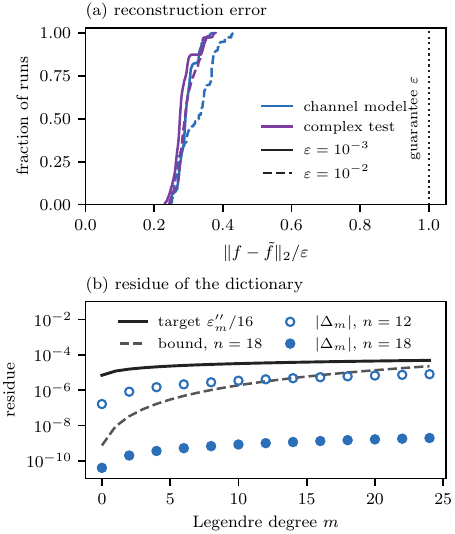}
  \caption{End-to-end classical simulation of QLR.  (a) Empirical distribution
  of the reconstruction error $\norm{f-\tilde f}_2/\eps$, $40$ instances
  $\times$ $250$ repetitions per curve ($40\,000$ runs in all; the other
  $12\,000$ of Sec.~\ref{ssec:ex_endtoend}, on fixed instances, also stay
  below $0.5\,\eps$),
  for the channel eddy-viscosity model
  ($Re_\tau=150$--$600$, $n=18$, blue) and a complex, sign-changing test family
  ($n=16$, $\nu=2$, purple), at $\eps=10^{-3}$ (solid) and $10^{-2}$ (dashed).
  Amplitude-estimation outcomes are sampled from their exact output
  law~\cite{Brassard2002}, with the rounds, medians and error allocation of
  Algorithm~\ref{alg:qlr} ($\gamma=0.05$); the dotted line is the guarantee.
  (b) Residue $\abs{\Delta_m}$ for the channel model at $Re_\tau=182$ and
  $\eps=10^{-3}$ on $12$ (open) and $18$ (filled) qubits, against the
  sufficient bound \eqref{eq:delta_bound} for $18$ qubits (dashed) and the
  target $\eps''_m/16$ (solid).  Odd $m$, whose residue vanishes by parity,
  are not shown.}
  \label{fig:endtoend}
\end{figure}

In every run $\norm{f-\tilde f}_2\le\eps$ (Fig.~\ref{fig:endtoend}a).
The observed error was $0.23$--$0.43\,\eps$, with a median near $0.3\,\eps$, of
which the truncation contributes $0.08$--$0.41\,\eps$ (shares
$\theta=0.08$--$0.42$).  A single amplitude-estimation run missed the bound
\eqref{eq:qae_error} of Appendix~\ref{app:proofs_qlr} in $4$--$15\%$ of the cases, against the $19\%$ allowed by
the success probability $8/\pi^{2}$, and medians of $R$ runs missed their target
in at most $3\times10^{-4}$ of the cases.  The residue lies far below its target
$\eps''_m/16$ even where the sufficient bound \eqref{eq:delta_bound} is not met
(Fig.~\ref{fig:endtoend}b).  For the channel at $Re_\tau=182$ and
$\eps=10^{-3}$, twelve qubits give $\abs{\Delta_m}\le0.16\,\eps''_m/16$, while
the bound exceeds the target by a factor $1.9\times10^{3}$ and is met with
eighteen.  The error guarantee is thus conservative by a factor of two to five,
and the sufficient grid condition by several qubits.

\section{Conclusions and outlook}
\label{sec:conclusion}

Quantum algorithms for partial differential equations store the solution in
the amplitudes of an $n$-qubit state, and extracting it by sampling takes of
order $2^{n}$ repetitions, which can negate the speedup of the solve step.  We
have shown that this readout can be done efficiently using only information
available before the equation is solved: the order of differentiability of
the solution, which the equation and its data determine, and the uniform grid
on which the solver works.  The grid fixes the basis.  QLR reads the Legendre
coefficients of the solution as overlaps with exactly prepared Legendre
states, recovers signs and phases, and needs no periodicity, sign or boundary
condition.  For a function of one variable whose $k$-th derivative has bounded
variation it reaches accuracy $\eps$ with $\tO(\eps^{-1-3/(2k+1)})$ queries in
the $2$-norm and $\tO(\eps^{-1-5/(2k-1)})$ in the uniform norm, with
$\calO(n+\log\eps^{-1})$ ancillas and a cost polylogarithmic in the number of
grid points, and it attains the Heisenberg limit $\tO(\eps^{-1})$ for analytic
functions.  In $d$ variables with bounded mixed derivatives the count is
$\tO(k^{3d/2}\eps^{-1-3/(2k)})$: the exponent does not depend on $d$, whereas
the best previously proved exponent on a uniform grid grows linearly with $d$.
Estimating the coefficients jointly lowers these exponents further, at the
price of one register per coefficient.  On three realistic problems from fluid
dynamics, the mean velocity of turbulent channel, Couette and duct flow taken
from direct numerical simulations, QLR needs at least $130$ times fewer queries
than the best published method at accuracy $10^{-3}$, and up to $4100$ times
fewer at $10^{-4}$.  Counts fixed in advance keep it ahead in every case, and a
classical simulation of the complete algorithm meets its error guarantee in all
runs, with errors two to five times below the bound.

The most important direction that this work opens is the readout of
\emph{quantities} of the solution rather than of the solution itself.  An
engineer needs the drag on a body, the heat flux through a wall or the stress
at a point; an economist, the price of an option and its sensitivities, or an
expected value under a density evolved by a Fokker--Planck equation; a
biologist, a total population or a local concentration; a physicist, energies,
moments and correlation functions, which involve products of fields such as
$\int u\,v$.  Every linear functional is available from the output of QLR,
since $L(f)=\sum_ma_mL(P_m)$, but reading the whole function is not the
cheapest way to obtain it: a smooth weighted integral depends mostly on a few
low-degree coefficients, a point value only on $f$ near that point, and a
boundary derivative amplifies the coefficient errors, as the wall shear stress
of Sec.~\ref{sec:examples} shows.  Tailoring the index set and the error
allocation to the functional should lower the query count.  Products of
functions can be obtained from the expansion of products of Legendre
polynomials or as overlaps of two solver states, and estimators of means and
moments with provable costs \cite{Henderson2024,MiyamotoKubo,Goldack2026} could
be combined with the a priori truncation of QLR.

A second direction is the optimality of the query count.  For readout from a
state-preparation oracle we know no lower bound in $\eps$ beyond the
$\Omega(1/\eps)$ of estimating a single amplitude, and the known bounds do
not settle the question.  The tomography bound
$\tilde\Theta(K/\eps)$ of Ref.~\cite{ApeldoornTomography} applies to the class
only for a number $K$ of degrees of freedom that does not grow as $\eps\to0$,
and the $\Omega(\sqrt K/\delta)$ of Ref.~\cite{Huggins2022} is a worst case over
observables, not over functions with $k$ derivatives.  A lower bound for
learning a function of this class to accuracy $\eps$, which would combine the
classical widths of the class with quantum query lower bounds, would tell
whether the exponents $1+3/(2k+1)$ and, with joint estimation, $1+2/(2k+1)$
can still be improved.

Some technical questions also remain.  In the uniform norm the rate $M^{-k}$
of best approximation is proved with explicit constants only when the
truncation error peaks inside the interval; a proof in general would lower the
exponent from $1+5/(2k-1)$ to $1+5/(2k)$.  In $d$ variables, a
bounded-variation analogue of the Korobov space would likely lower the
exponent from $1+3/(2k)$ to $1+3/(2k+1)$, as in one variable, and joint
estimation would become practical if the Legendre states could be prepared
together at a cost below that of preparing them one by one.  Finally, pairing
QLR with a specific solver, for instance a Carleman-linearized solver for a
dissipative nonlinear equation \cite{LiuPNAS2021,Krovi2023}, would give an
end-to-end count of a quantum PDE solver that returns the solution as a
function, and along periodic directions Fourier modes could replace Legendre
polynomials in a mixed basis.

\section*{Data availability}

The scripts and processed data that produce every table and figure of this
article are openly available \cite{QLRcode}.  The DNS mean profiles and
Reynolds stresses used in Sec.~\ref{sec:examples} are available from the
sources cited there
\cite{LeeMoser2015,LeeMoser2018,Vinuesa2014duct,Vinuesa2018duct}; the
repository includes a script that downloads them and checks them against the
versions used here.

\begin{acknowledgments}
The authors acknowledge support from the Basque Government BasQ initiative
under the Q-STREAM and Q-STREAM II projects. They also acknowledge support from
OpenSuperQ+100 (Grant No. 101113946) of the EU Flagship on Quantum
Technologies, from Project Grant No. PID2024-156808NB-I00 and Spanish Ram\'on y
Cajal Grant No. RYC-2020-030503-I funded by MICIU/AEI/10.13039/501100011033 and
by ``ERDF A way of making Europe'' and ``ERDF Invest in your Future'', and from
Basque Government through Grant No. IT1887-26. D. Aguirre acknowledges support
from the Spanish Ministry of Science, Innovation and Universities (MICIU)
through the predoctoral grant FPU23/02196 (Formaci\'on de Profesorado
Universitario).
\end{acknowledgments}

\appendix

\section{Exact amplification and the encoding of the grid}
\label{app:ramp}

\subsection{Exact amplitude amplification}
\label{ssec:exact_aa}

Amplitude amplification \cite{Brassard2002} raises the probability of a
flagged branch of a state towards one.  When the amplitude of that branch is
known exactly, it can be raised to exactly one \cite[Thm.~4]{Brassard2002}.
We use this to encode the grid and to prepare the Legendre states, and state it
once, in the form we need.

\begin{lemma}[Exact amplitude amplification]
\label{lem:exact_aa}
Let $\mathcal A$ be a unitary on $q$ qubits and let $\Pi$ be the projector
onto the computational basis states in which some of these qubits take
prescribed values.  Suppose that
\begin{equation}
  \label{eq:aa_split}
  \mathcal A\ket{0}=a\ket{g}+\ket{\perp},
  \qquad \Pi\ket{g}=\ket{g},\quad \Pi\ket{\perp}=0 ,
\end{equation}
with $\ket g$ normalized and $a\in(0,1]$ known exactly, and put
\begin{equation}
  \label{eq:aa_rounds}
  \theta=\arcsin a ,
  \qquad
  R_{\mathrm{aa}}=\Big\lceil\frac{\pi}{4\theta}-\frac12\Big\rceil\le\frac{\pi}{4a}+\frac12 .
\end{equation}
Then there is a unitary $\mathcal A^{\star}$, acting on the $q$ qubits and on
one further qubit $\mathsf y$, such that
\begin{equation}
  \label{eq:aa_exact}
  \mathcal A^{\star}\big(\ket{0}\otimes\ket{0}_{\mathsf y}\big)
  =\ket{g}\otimes\ket{0}_{\mathsf y}
\end{equation}
exactly.  It uses $R_{\mathrm{aa}}+1$ applications of $\mathcal A$, $R_{\mathrm{aa}}$ of
$\mathcal A^{\dagger}$, $2R_{\mathrm{aa}}+1$ rotations $R_y$ of $\mathsf y$ by an angle
computed from $a$, one $X$ gate, and $2R_{\mathrm{aa}}$ reflections, each of depth
$\calO(\log q)$ and size $\calO(q)$ with $\calO(q)$ work qubits returned to
$\ket0$.  If $\mathcal A$ is real, so is $\mathcal A^{\star}$.
\end{lemma}

The lemma is used in two regimes.  When $a$ is bounded below by a constant, so
is the number of rounds: for $\frac14\le a^{2}<1$ one has
$\pi/6\le\theta<\pi/2$ and $R_{\mathrm{aa}}=1$, which is the case of the
encoding of the grid below.  When $a$ is small, $R_{\mathrm{aa}}$ grows like
$1/a$, which for the Legendre states is $\calO(\sqrt m)$.

\begin{proof}[Proof of Lemma~\ref{lem:exact_aa}]
Let $K=2R_{\mathrm{aa}}+1$ and $\bar\theta=\pi/(2K)$.  By the choice of $R_{\mathrm{aa}}$,
$K\ge\pi/(2\theta)$, so $\bar\theta\le\theta$ and $\sin\bar\theta\le a$; we
may therefore define $\omega\in(0,\pi/2]$ by $\sin\omega=\sin\bar\theta/a$.
Put $\mathcal A'=\mathcal A\otimes R_y(2\omega)$, where
$R_y(2\omega)\ket0=\cos\omega\ket0+\sin\omega\ket1$, and
$\Pi'=\Pi\otimes\ket1\!\bra1_{\mathsf y}$.  By \eqref{eq:aa_split},
$\Pi'\mathcal A'\ket{0}=a\sin\omega\,\ket g\ket1_{\mathsf y}
=\sin\bar\theta\,\ket g\ket1_{\mathsf y}$, so
$\mathcal A'\ket0=\sin\bar\theta\,\ket{g'}+\cos\bar\theta\,\ket{b}$ with
$\ket{g'}=\ket g\ket1_{\mathsf y}$ and $\ket b$ normalized,
$\Pi'\ket b=0$.  When $a=1$, $R_{\mathrm{aa}}=0$ and
$\cos\bar\theta=0$; the choice of the orthogonal vector $\ket b$ is then
arbitrary and does not affect the argument.  The Grover iterate
$Q=-\mathcal A'(\mathds{1}-2\ket0\!\bra0)\mathcal A'^{\dagger}
(\mathds{1}-2\Pi')$ leaves the plane spanned by $\ket{g'}$ and $\ket b$
invariant and rotates it by $2\bar\theta$ \cite[Sec.~2]{Brassard2002}, so
$Q^{R_{\mathrm{aa}}}\mathcal A'\ket0=\sin(K\bar\theta)\ket{g'}+\cos(K\bar\theta)\ket b
=\ket g\ket1_{\mathsf y}$.  Hence
$\mathcal A^{\star}=X_{\mathsf y}Q^{R_{\mathrm{aa}}}\mathcal A'$ satisfies
\eqref{eq:aa_exact}.  The bound on $R_{\mathrm{aa}}$ in \eqref{eq:aa_rounds} follows from
$\theta=\arcsin a\ge a$.  The two reflections are multiply controlled $Z$
gates on at most $q+1$ qubits, realized by a balanced tree of Toffoli gates
that computes the conjunction of the controls into $\calO(q)$ work qubits, a
controlled $Z$, and the uncomputation of the tree, with depth $\calO(\log q)$
and size $\calO(q)$.  Every gate other than $\mathcal A$ and
$\mathcal A^{\dagger}$ is real ($R_y$ rotations, $X$, Toffoli gates, and
diagonal gates with entries $\pm1$), so $\mathcal A^{\star}$ is real when
$\mathcal A$ is.
\end{proof}

\subsection{Exact encoding of the grid}
\label{ssec:ramp_encoding}

\begin{definition}[(Symmetric) projected unitary encoding,
{\cite[Def.~1]{LogDepthPoly}}]
\label{def:spue}
Let $U$ be a unitary and let $\square_L,\square_R$ be partial isometries.  The
triple $(U,\square_L,\square_R)$ is a \emph{projected unitary encoding} (PUE)
of $A=\square_L^{\dagger}U\square_R$.  If moreover
$\square_L=\square_R=\square$ and $U$ is symmetric, $U^{T}=U$, then
$(U,\square)$ is a \emph{symmetric projected unitary encoding} (SPUE) of
$A=\square^{\dagger}U\square$.
\end{definition}

A PUE generalizes the block encoding, which is the particular case
$\square_L=\square_R=\ket{0}_{a}\otimes\mathds{1}$, the isometry that appends
the all-zero state of the ancilla register.  The encoding of the grid is
assembled from two circuits of \cite{LogDepthPoly}, which we use as black
boxes.  Let
\begin{equation}
  L_N=\sum_{j=0}^{N-1}\frac{j}{N-1}\,\ket{j}\!\bra{j} ,
  \label{eq:L_n}
\end{equation}
the diagonal matrix whose entries are the $N$ equispaced points of $[0,1]$.
Reference~\cite{LogDepthPoly} encodes $\mathds{1}-2L_N$ by a prepare--select
construction, built on the decomposition of $\mathds{1}-2L_N$ into $n$ Pauli
operators with positive weights.  The \emph{prepare} circuit $\Psi_n$ acts on
ancillas only (an $n$-qubit control register $\mathsf c$, a flag qubit
$\mathsf f$ and two work qubits), and the \emph{select} circuit $S_n$
acts on these, on $\calO(n)$ further work qubits and on the system register.
Both have depth $\calO(\log n)$ and size $\calO(n)$, all their gates are real,
$S_n$ is moreover symmetric, and their work qubits start and end in $\ket0$.
They satisfy \cite[Props.~3, 7 and~8, Cors.~1 and~2]{LogDepthPoly}
\begin{align}
  \label{eq:psi_n}
  \Psi_n\ket{0}&=\sqrt{p_n}\,\ket{\beta_n}\ket1_{\mathsf f}
  +\sqrt{1-p_n}\,\ket{\gamma_n}\ket0_{\mathsf f} ,\\
  \label{eq:sandwich}
  \mathds{1}-2p_nL_N&=\big(\bra{0}\Psi_n^{\dagger}\otimes\mathds{1}\big)\,S_n\,
  \big(\Psi_n\ket{0}\otimes\mathds{1}\big) ,
\end{align}
where $\ket{\beta_n}$ and $\ket{\gamma_n}$ are normalized states of
$\mathsf c$, $p_n\in(0,1)$, and $S_n$ does not change $\mathsf f$ and acts as
the identity when $\mathsf f$ is in $\ket0$.  The construction thus encodes the
grid only with weight $p_n$.  In \cite[Cors.~3 and~4]{LogDepthPoly} this weight
is raised by a generic amplitude amplification of $\Psi_n$, which encodes
$\mathds{1}-2(1-\eta)L_N$ for some unknown $\eta\in[0,\delta]$ with
$\calO(\log1/\delta)$ applications of $\Psi_n$.  The constant $p_n$, however,
is not unknown.

\begin{lemma}[Exact encoding of the grid]
\label{lem:exact_ramp}
For every $n\ge1$,
\begin{equation}
  \label{eq:pn}
  p_n=\big(1-2^{-n}\big)\prod_{j=1}^{n}\frac{2^{j}}{2^{j}+1} ,
\end{equation}
which increases with $n$ from $p_1=\tfrac13$ to
$p_\infty=\prod_{j\ge1}(1+2^{-j})^{-1}=0.41942\ldots$.  Consequently
Lemma~\ref{lem:exact_aa}, applied to $\Psi_n$ with flag $\ket1_{\mathsf f}$
and $a=\sqrt{p_n}$, gives in a single round a real unitary $\Psi^{\star}_n$,
built from two applications of $\Psi_n$ and one of $\Psi_n^{\dagger}$, with
\begin{equation}
  \label{eq:psi_star}
  \Psi^{\star}_n\ket{0}=\ket{\beta_n}\ket1_{\mathsf f}
\end{equation}
exactly, and $U^{\star}=\Psi_n^{\star\,\dagger}S_n\Psi^{\star}_n$ is a symmetric
projected unitary encoding, in the sense of Definition~\ref{def:spue}, of
$\mathds{1}-2L_N$ itself,
\begin{equation}
  \label{eq:U_encoding}
  \big(\bra{0}_{a}\otimes\mathds{1}\big)\,U^{\star}\,
  \big(\ket{0}_{a}\otimes\mathds{1}\big)=\mathds{1}-2L_N .
\end{equation}
Here the ancilla register $a$ comprises $\mathsf c$, $\mathsf f$, the qubit
$\mathsf y$ of Lemma~\ref{lem:exact_aa} and $\calO(n)$ work qubits, and
$U^{\star}$ has depth $\calO(\log n)$ and size $\calO(n)$.
\end{lemma}

The ancilla register is written first and the $n$-qubit system register
second.  Lemma~\ref{lem:exact_ramp} encodes the grid \eqref{eq:uniform_grid}
traversed in decreasing order, since the affine map $x\mapsto1-2x$ sends the
points of $[0,1]$ to $[-1,1]$ and the $j$-th diagonal entry of
$\mathds{1}-2L_N$ is $-x_j$.  The orientation is corrected by a single layer of
$X$ gates.  Since $X^{\otimes n}\ket{j}=\ket{N-1-j}$, conjugation by
$X^{\otimes n}$ reverses the diagonal of any diagonal operator, so that
\begin{equation}
  \label{eq:conjugation}
  X^{\otimes n}L_NX^{\otimes n}=\mathds{1}-L_N,
  \quad
  X^{\otimes n}\big(\mathds{1}-2L_N\big)X^{\otimes n}=2L_N-\mathds{1} .
\end{equation}
We therefore work with the conjugated encoding
\begin{equation}
  \label{eq:U_conj}
  \tilde U^{\star}=\big(\mathds{1}_{a}\otimes X^{\otimes n}\big)\,U^{\star}\,
  \big(\mathds{1}_{a}\otimes X^{\otimes n}\big) ,
\end{equation}
which is again a symmetric projected unitary encoding, since $X$ is real and
symmetric and $U^{\star\,T}=U^{\star}$, so that
$\tilde U^{\star\,T}=\tilde U^{\star}$, and which adds $2n$ gates in two
layers, leaving the depth and size of Lemma~\ref{lem:exact_ramp} unchanged.
Its encoded operator
\begin{align}
  \label{eq:A_def}
  A&=\big(\bra{0}_{a}\otimes\mathds{1}\big)\,\tilde U^{\star}\,
     \big(\ket{0}_{a}\otimes\mathds{1}\big)=2L_N-\mathds{1},\\
  A_{jj}&=-1+\frac{2j}{N-1}=x_j,\nonumber
\end{align}
is diagonal and carries the grid \eqref{eq:uniform_grid} exactly, in
increasing order.

\begin{proof}[Proof of Lemma~\ref{lem:exact_ramp}]
\emph{The constant $p_n$.}  The constant $p_n$ is defined in
\cite[Def.~7]{LogDepthPoly}, and \cite[Prop.~4]{LogDepthPoly} expresses it as
$p_n=\sum_{k=1}^{n}\abs{\braket{e_k}{\alpha_n}}^{2}$, where $\ket{e_k}$ is the
basis state of $\mathsf c$ whose only $1$ sits in position $k$ and
\begin{equation}
\ket{\alpha_n} = \bigotimes_{k=1}^{n} \left(\sqrt{1-\frac{1}{2^k+1}}\ket0 + \sqrt{\frac{1}{2^k+1}}\ket1\right),
\end{equation}
is the product state prepared by the layer of $R_y$ rotations of $\Psi_n$
\cite[Def.~5]{LogDepthPoly}.  Rewriting the amplitude of $\ket1$ as
$(2^{k}+1)^{-1/2}=2^{-k/2}\big(2^{k}/(2^{k}+1)\big)^{1/2}$, one recovers the
overlap of \cite[Eq.~(27)]{LogDepthPoly},
\begin{equation}
  \label{eq:ek_overlap}
  \braket{e_k}{\alpha_n}=2^{-k/2}\prod_{j=1}^{n}\Big(\frac{2^{j}}{2^{j}+1}\Big)^{1/2} ,
\end{equation}
whence $p_n=\big(\sum_{k=1}^{n}2^{-k}\big)\prod_{j}2^{j}/(2^{j}+1)$, which is
\eqref{eq:pn}; Ref.~\cite{LogDepthPoly} gives $p_n$ as this sum
\cite[Eq.~(30)]{LogDepthPoly} but not in closed form.  For the monotonicity put $t=2^{n}$; then
\begin{equation}
  \label{eq:pn_ratio}
  \frac{p_{n+1}}{p_n}=\frac{1-\frac{1}{2t}}{1-\frac1t}\cdot\frac{2t}{2t+1}
  =\frac{2t^{2}-t}{2t^{2}-t-1}>1 ,
\end{equation}
so $p_n\ge p_1=\tfrac12\cdot\tfrac23=\tfrac13$ for every $n$, and $p_n$
increases to $\prod_{j\ge1}(1+2^{-j})^{-1}=0.41942\ldots$.

\emph{Exact amplification.}  Apply Lemma~\ref{lem:exact_aa} to
$\mathcal A=\Psi_n$, acting on $\mathsf c$, $\mathsf f$ and its work qubits,
with $\Pi=\ket1\!\bra1_{\mathsf f}$, $\ket g=\ket{\beta_n}\ket1_{\mathsf f}$
and $a=\sqrt{p_n}$.  Since $\frac13\le p_n<1$, $\theta=\arcsin\sqrt{p_n}$ lies
in $[\pi/6,\pi/2)$, and \eqref{eq:aa_rounds} gives $R_{\mathrm{aa}}=1$.  The resulting
$\Psi^{\star}_n=\mathcal A^{\star}$ uses $\Psi_n$ twice and $\Psi_n^{\dagger}$
once and satisfies \eqref{eq:psi_star}, the qubit $\mathsf y$ and the work
qubits being back in $\ket0$.  The gates of $\Psi_n$ are $R_y$ rotations, which
are real, and multiply controlled $X$ and Toffoli gates \cite[Thm.~3]{LogDepthPoly},
which are permutation matrices, so $\Psi_n$ is
real, and by Lemma~\ref{lem:exact_aa} so is $\Psi^{\star}_n$.

\emph{The encoded operator.}  $\Psi^{\star}_n$ acts on ancillas only, so
\eqref{eq:psi_star} gives
$\big(\bra0_a\otimes\mathds{1}\big)U^{\star}\big(\ket0_a\otimes\mathds{1}\big)
=\bra{g}S_n\ket{g}$, the matrix element being taken over the ancilla qubits
only.  To compute it, insert \eqref{eq:psi_n} in \eqref{eq:sandwich}.  Since
$S_n$ does not change $\mathsf f$, the terms mixing the two values of the flag
vanish, and since it acts as the identity when $\mathsf f$ is in $\ket0$, the
term with $\mathsf f$ in $\ket0$ equals $(1-p_n)\mathds{1}$.  Hence
\begin{equation}
  \label{eq:gSg}
  \mathds{1}-2p_nL_N=p_n\bra{g}S_n\ket{g}+(1-p_n)\mathds{1} ,
\end{equation}
that is, $\bra{g}S_n\ket{g}=\mathds{1}-2L_N$, which is \eqref{eq:U_encoding}.

\emph{Symmetry.}  $\Psi^{\star}_n$ is real orthogonal, so
$\Psi_n^{\star\,\dagger}=\Psi_n^{\star\,T}$.  The select circuit consists of
the CNOT gates that fan the flag out and back, forming a permutation $F$, and
controlled-$Z$ gates, forming a diagonal $D$ with entries $\pm1$
\cite[Prop.~7]{LogDepthPoly}, so $S_n=F^{T}DF$ is real and symmetric. Therefore
$U^{\star\,T}=\Psi_n^{\star\,T}S_n^{T}\Psi^{\star}_n=U^{\star}$, and
$(U^{\star},\ket0_a\otimes\mathds{1})$ is a symmetric projected unitary
encoding.

\emph{Cost.}  $\Psi_n$ and $S_n$ have depth $\calO(\log n)$ and size $\calO(n)$
\cite[Prop.~6, Cor.~1 and Prop.~7]{LogDepthPoly}.  With $R_{\mathrm{aa}}=1$,
Lemma~\ref{lem:exact_aa} adds three $R_y$ rotations, one $X$ gate and two
reflections on $\calO(n)$ qubits of depth $\calO(\log n)$ and size $\calO(n)$.
$U^{\star}$ uses $\Psi^{\star}_n$ and its inverse once each around $S_n$, so it
has depth $\calO(\log n)$ and size $\calO(n)$, with $\calO(n)$ ancillas.
\end{proof}

\section{Proofs for Section~\ref{sec:qlr}}
\label{app:proofs_qlr}

The trapezoidal weights are the first of a family.  Gregory weights on $r$
nodes at each end, $(\frac5{12},\frac{13}{12})$ for $r=2$ and
$(\frac38,\frac76,\frac{23}{24})$ for $r=3$ with interior weights equal to one,
give a residue of order $h^{r+1}$, times a power of $m$ that grows with $r$,
when $f^{(r)}$ is of bounded variation.  Their states are prepared as in
Corollary~\ref{cor:weighted}, weights above one being encoded as
$W/\max_jw_j$, with the same query count and $\calO(nr)$ more gates per
preparation.  We do not use them in the theorems; for smooth enough $f$ they
would lower the grid further, at the price of a stronger regularity assumption
and a longer table of constants.

\begin{proof}[Proof of Theorem~\ref{thm:legendre_prep}]
The proof has three parts: the construction of $U_m$, the bound
\eqref{eq:success_prob} on its flagged amplitude, and the construction of
$V_m$.

\emph{The circuit $U_m$.}  Applying the generalized quantum eigenvalue transform of degree $m$
\cite[Thm.~5]{LogDepthPoly} to the symmetric projected unitary encoding
$\tilde U^{\star}$ of \eqref{eq:U_conj}, with the polynomial $P_m$, produces a
projected unitary encoding of $P_m(A)$ using $\calO(m)$ applications of the
\emph{controlled} encoding $\tilde U^{\star}$ and of reflections on the ancilla
register, and $\calO(m)$ single-qubit rotations on one additional ancilla,
which we include in $a$; adding the control leaves the depth and size of
Lemma~\ref{lem:exact_ramp} unchanged up to constant factors.
The transform realizes $P_m(A)/\beta(P_m)$, where the scaling factor
$\beta(P_m)\ge1$ measures how far the signal-processing polynomial
associated with $P_m$ exceeds $P_m$ itself on the unit circle, and
any $\beta(P_m)>1$ would be inherited by the success amplitude.  For the
Legendre polynomials $\beta(P_m)=1$, its optimal value, so that $P_m(A)$ is
encoded without rescaling; this is proved in Appendix~\ref{app:beta}.

By \eqref{eq:A_def} the operator $A$ is diagonal with entries exactly $x_j$,
so $P_m(A)=\sum_jP_m(x_j)\ket{j}\!\bra{j}$.  Let
$\ket{s}=H^{\otimes n}\ket{0^{n}}=N^{-1/2}\sum_{j}\ket{j}$ and let $U_m$ be the
circuit that prepares $\ket{s}$ and then applies the encoding of $P_m(A)$.  Its
component on the flagged ancilla subspace is
\begin{align}
  \label{eq:good_branch}
  \big(\bra{0}_{a}\otimes\mathds{1}\big)U_m
  \big(\ket{0}_{a}\otimes\ket{0^{n}}\big)
  &=\frac{1}{\sqrt N}\sum_{j=0}^{N-1}P_m(x_j)\ket{j}\\
  &=\alpha_m\ket{P_m},\nonumber
\end{align}
the last identity being the definition of $\ket{P_m}$ in \eqref{eq:P_m}
together with that of $\alpha_m$ in \eqref{eq:alpha_m}.  Writing $\ket{*}$ for
the component of $U_m\big(\ket{0}_{a}\otimes\ket{0^{n}}\big)$ orthogonal to the
flagged subspace gives \eqref{eq:Um}.  As for the cost, by
Lemma~\ref{lem:exact_ramp} each controlled application of $\tilde U^{\star}$,
and each reflection on the ancilla register, has depth $\calO(\log n)$ and size
$\calO(n)$, the conjugation \eqref{eq:U_conj} adding only two layers of
single-qubit gates; with $\calO(m)$ such applications, the $\calO(m)$
single-qubit rotations and the layer of Hadamard gates, $U_m$ has depth
$\calO(m\log n)$ and size $\calO(nm)$.

\emph{The bound \eqref{eq:success_prob}.}  Let
$\phi_m=\sqrt{m+\frac12}\,P_m$, normalized in $L^{2}([-1,1])$, and
$g=\phi_m^{2}$.  By \eqref{eq:alpha_m},
$\alpha_m^{2}=\norm{P_m}_{2,\Ngrid}^{2}/\Ngrid
=\big(h\sum_jg(x_j)\big)(\Ngrid-1)/\big((2m+1)\Ngrid\big)$.  Separating the two
half endpoint contributions, $h\sum_jg(x_j)=T_h(g)+\frac h2\big(g(-1)+g(1)\big)
\ge T_h(g)$, where $T_h$ is the composite trapezoidal rule.  Its error is
controlled by one integration by parts per cell.  On a cell
$[x_j,x_{j+1}]$ with midpoint $c_j=(x_j+x_{j+1})/2$, taking $x-c_j$ as an antiderivative of
$1$ gives $\int_{x_j}^{x_{j+1}}g=\frac h2\big(g(x_j)+g(x_{j+1})\big)
-\int_{x_j}^{x_{j+1}}(x-c_j)\,g'(x)\,dx$, and summing over the cells,
\begin{equation}
  \label{eq:trap_first_order}
  T_h(g)-\int_{-1}^{1}g=\sum_{j}\int_{x_j}^{x_{j+1}}(x-c_j)\,g'(x)\,dx ,
\end{equation}
for every absolutely continuous $g$, with $\abs{x-c_j}\le h/2$ on each cell.
As $\int g=1$, it follows that
$T_h(g)\ge1-\frac h2\int\abs{g'}$.  Here $g'=2\phi_m\phi_m'$, so
$\int\abs{g'}\le2\norm{\phi_m'}_{2}$ by Cauchy--Schwarz and
$\norm{\phi_m}_{2}=1$.  The norm of the derivative is known exactly: from the
expansion \cite[\S18.9]{DLMF}
\begin{equation}
  \label{eq:Pm_prime_expansion}
  P_m'=\sum_{l<m,\ l+m\ \mathrm{odd}}(2l+1)P_l
\end{equation}
and \eqref{eq:leg_ortho},
$\int_{-1}^{1}(P_m')^{2}=2\sum_{l}(2l+1)=2P_m'(1)=m(m+1)$, so that
$\norm{\phi_m'}_{2}^{2}=(m+\frac12)m(m+1)<(m+1)^{3}$.  Hence
$h\sum_jg(x_j)\ge1-h(m+1)^{3/2}$.  The hypothesis
$\Ngrid\ge8(m+1)^{3/2}+1$ gives
$h(m+1)^{3/2}=2(m+1)^{3/2}/(\Ngrid-1)\le\frac14$.  Moreover
$8(m+1)^{3/2}+1\ge8\cdot2^{3/2}+1>16$, and $\Ngrid=2^{n}$ is a power of two,
so $\Ngrid\ge32$ and $(\Ngrid-1)/\Ngrid\ge\frac{31}{32}$.  Therefore
$\alpha_m^{2}\ge\frac34\cdot\frac{31}{32}\cdot\frac1{2m+1}
=\frac{93}{128}\cdot\frac{1}{2m+1}>\frac{1}{2(2m+1)}$, which is
\eqref{eq:success_prob}.

\emph{The circuit $V_m$.}  By \eqref{eq:Um}, $U_m$ satisfies the
hypothesis \eqref{eq:aa_split} of Lemma~\ref{lem:exact_aa} with
$\Pi=\ket{0}_{a}\!\bra{0}_{a}\otimes\mathds{1}$,
$\ket g=\ket{0}_{a}\otimes\ket{P_m}$ and $a=\alpha_m$, which is computed
exactly from \eqref{eq:alpha_m}.  The lemma gives $V_m=U_m^{\star}$, which is
\eqref{eq:Vm} once the qubit $\mathsf y$ is counted in the ancilla register.
By \eqref{eq:aa_rounds} and \eqref{eq:success_prob} the number of rounds is
\begin{equation}
  \label{eq:R_rounds}
  R_{\mathrm{aa}}\le\frac{\pi}{4\alpha_m}+\frac12
  \le\frac{\pi}{4}\sqrt{2(2m+1)}+\frac12=\calO(\sqrt m) .
\end{equation}
Each round uses $U_m$ and $U_m^{\dagger}$ once and two reflections on
$\calO(n)$ qubits, of depth $\calO(\log n)$ and size $\calO(n)$, which are
dominated by the cost of $U_m$; multiplying the depth and size of $U_m$ by
\eqref{eq:R_rounds} gives those of $V_m$.
\end{proof}

\begin{proof}[Proof of Corollary~\ref{cor:weighted}]
Adjoin one qubit $\mathsf b$ and let $U_W$ apply to it the rotation
$R_y(2\pi/3)$, which maps $\ket0$ to $\frac12\ket0+\frac{\sqrt3}2\ket1$,
controlled on the system register being in $\ket{0^{n}}$, and the same rotation
controlled on it being in $\ket{1^{n}}$, that is on $j=0$ and on $j=\Ngrid-1$.
Each is a rotation controlled by $n$ qubits, of depth $\calO(\log n)$ and size
$\calO(n)$ with $\calO(n)$ work qubits, and
$\big(\bra0_{\mathsf b}\otimes\mathds{1}\big)U_W\big(\ket0_{\mathsf b}\otimes
\mathds{1}\big)=W$.  Put $U_m^{w}=U_WU_m$, with $\mathsf b$ counted in the
ancilla register $a$.  Its flagged component is, by \eqref{eq:Um},
\eqref{eq:P_m}, \eqref{eq:alpha_m} and \eqref{eq:Pmw},
\begin{equation}
  \label{eq:flag_w}
  W\alpha_m\ket{P_m}=\frac{1}{\sqrt\Ngrid}\sum_{j}w_jP_m(x_j)\ket j
  =\alpha_m^{w}\ket{P_m^{w}} .
\end{equation}
For the bound \eqref{eq:alpha_w_bound} at $m=0$, $\alpha_0=1$ and
\eqref{eq:alpha_w} give $(\alpha_0^{w})^{2}=1-\frac{3}{2\Ngrid}\ge\frac56>\frac12$,
since $\Ngrid\ge9$.  For $m\ge1$, the estimate
$\alpha_m^{2}\ge\frac{93}{128}(2m+1)^{-1}$ obtained in the proof of
Theorem~\ref{thm:legendre_prep}, \eqref{eq:alpha_w} and $\Ngrid>8(m+1)^{3/2}$ give
$(\alpha_m^{w})^{2}\ge\big(\frac{93}{128}-\frac{3(2m+1)}{16(m+1)^{3/2}}\big)
/(2m+1)$.  The subtracted term decreases with $m$, so for $m\ge1$ it is at most
$\frac{9}{16\cdot2^{3/2}}<\frac15$, and the bracket is at least
$\frac{93}{128}-\frac15>\frac12$.
Lemma~\ref{lem:exact_aa} now applies to $U_m^{w}$ with
$\ket g=\ket0_a\otimes\ket{P_m^{w}}$ and $a=\alpha_m^{w}$, which is known
exactly, and gives $V_m^{w}=U_m^{w\star}$ with
$R_{\mathrm{aa}}\le\frac\pi4\sqrt{2(2m+1)}+\frac12=\calO(\sqrt{m+1})$ rounds; at $m=0$ this
is a single round.  The circuit
$U_W$ adds $\calO(\log n)$ depth and $\calO(n)$ size to each application of
$U_m$, so for $m\ge1$ the complexities are those of $V_m$ in
Theorem~\ref{thm:legendre_prep}, and for $m=0$, where $U_0=H^{\otimes n}$ has
depth one, they are $\calO(\log n)$ and $\calO(n)$.
\end{proof}

\begin{proof}[Proof of Lemma~\ref{lem:dictionary}]
\emph{The dictionary.}  By \eqref{eq:amplitude_encoding} the amplitudes of
$\ket\psi$ are $f(x_j)/\norm{f}_{2,\Ngrid}$, and by \eqref{eq:Pmw} those of
$\ket{P_m^{w}}$ are the real numbers $w_jP_m(x_j)/(\sqrt\Ngrid\,\alpha_m^{w})$,
so that
\begin{equation}
  \label{eq:overlap_ratio}
  \braket{P_m^{w}}{\psi}
  =\frac{\sum_{j}w_jf(x_j)P_m(x_j)}
        {\sqrt\Ngrid\,\alpha_m^{w}\,\norm{f}_{2,\Ngrid}} .
\end{equation}
The grid \eqref{eq:uniform_grid} is closed with spacing $h$ and the $w_j$ are
the trapezoidal weights, so the numerator multiplied by $h$ is $T_h(fP_m)$.
By \eqref{eq:leg_coeff},
\begin{equation*}
  a_m=\Big(m+\tfrac12\Big)\int_{-1}^{1}fP_m
  =\Big(m+\tfrac12\Big)T_h(fP_m)+\Delta_m ,
\end{equation*}
with $\Delta_m$ as in \eqref{eq:delta_def}, and by \eqref{eq:overlap_ratio}
and $\sqrt h\,\norm{f}_{2,\Ngrid}=1$ the first term is
$(m+\frac12)\sqrt{h\Ngrid}\,\alpha_m^{w}\braket{P_m^{w}}{\psi}
=\Lambda_m\braket{P_m^{w}}{\psi}$.  This is \eqref{eq:dictionary}.

\emph{The size of $\Lambda_m$.}  Let $g=\phi_m^{2}=(m+\frac12)P_m^{2}$, as in
the proof of Theorem~\ref{thm:legendre_prep}.  By \eqref{eq:alpha_w},
$\Ngrid(\alpha_m^{w})^{2}=\sum_jP_m(x_j)^{2}-\frac32$, while the trapezoidal
rule gives $T_h(P_m^{2})=h\sum_jP_m(x_j)^{2}-h$, the endpoint values being
$P_m(\pm1)^{2}=1$; hence $h\Ngrid(\alpha_m^{w})^{2}=T_h(P_m^{2})-\frac h2$ and
\begin{equation*}
  \frac{2}{2m+1}\Lambda_m^{2}=\Big(m+\tfrac12\Big)h\Ngrid(\alpha_m^{w})^{2}
  =T_h(g)-\frac h2\Big(m+\tfrac12\Big) .
\end{equation*}
By \eqref{eq:trap_first_order},
$\abs{T_h(g)-1}\le\frac h2\int\abs{g'}\le h\norm{\phi_m'}_{2}<h(m+1)^{3/2}$,
and $\frac12(m+\frac12)<(m+1)^{3/2}$, so that
\begin{equation}
  \label{eq:Lambda_asymptotics}
  \Big|\frac{2}{2m+1}\Lambda_m^{2}-1\Big|\le2h(m+1)^{3/2}\le\frac12 ,
\end{equation}
the last step by the hypothesis $\Ngrid\ge8(m+1)^{3/2}+1$.  Then
$\frac{2m+1}{4}\le\Lambda_m^{2}\le\frac{3(2m+1)}{4}$, so
$\Lambda_m=\Theta(\sqrt{m+1})$.

\emph{The bound on the residue.}  In this part let $g=fP_m$.  If $f'$ is of
bounded variation, then $g$ is absolutely continuous and $g'=f'P_m+fP_m'$ is
of bounded variation, $f'$ standing for its representative of bounded
variation.  Let $c_j=(x_j+x_{j+1})/2$ be the midpoint of the $j$-th cell, as
in \eqref{eq:trap_first_order}.  Since $\int_{x_j}^{x_{j+1}}(x-c_j)\,dx=0$, the
constant $g'(c_j)$
may be subtracted in each cell of \eqref{eq:trap_first_order}:
\begin{equation*}
  T_h(g)-\int_{-1}^{1}g=\sum_{j}\int_{x_j}^{x_{j+1}}(x-c_j)
  \big(g'(x)-g'(c_j)\big)\,dx .
\end{equation*}
On each half of a cell, $\abs{g'(x)-g'(c_j)}$ is at most the variation of $g'$
on that half, and $\abs{x-c_j}$ integrates to $h^{2}/8$ over it.  Adding the
two halves and summing over the cells, the variations add up to that of $g'$
on $[-1,1]$, and
\begin{equation*}
  \Big|T_h(g)-\int_{-1}^{1}g\Big|\le\frac{h^{2}}{8}\,\mathcal V(g') .
\end{equation*}
The argument does not use that $g'$ is real, so it holds for complex $f$, with
the total variation of a complex function.  For the variation we
need the size of the first two derivatives of $P_m$.  Since $P_m=C^{(1/2)}_{m}$
and $\tfrac{d}{dx}C^{(\lambda)}_{k}=2\lambda\,C^{(\lambda+1)}_{k-1}$
\cite[\S\S18.7 and 18.9]{DLMF}, the derivatives of a Legendre polynomial are
again ultraspherical,
\begin{equation}
  \label{eq:gegenbauer_deriv}
  P_m'=C^{(3/2)}_{m-1},
  \qquad
  P_m''=3\,C^{(5/2)}_{m-2}\quad(m\ge2),
\end{equation}
with $P_1''=0$.  For $\lambda>0$ the ultraspherical polynomials have
nonnegative Chebyshev coefficients \cite{Askey1975,Szego1975} and therefore
attain their maximum modulus on $[-1,1]$ at $x=1$, where
$C^{(\lambda)}_{k}(1)=\binom{k+2\lambda-1}{k}$ \cite[\S18.6]{DLMF}.  Hence
\begin{align}
  \label{eq:Pm_prime}
  \norm{P_m'}_{\infty}&=P_m'(1)=\frac{m(m+1)}{2} ,\\
  \label{eq:Pm_second}
  \norm{P_m''}_{\infty}&=P_m''(1)=\frac{(m-1)m(m+1)(m+2)}{8} .
\end{align}
Moreover $\int_{-1}^{1}(P_m')^{2}=m(m+1)$, as shown in the proof of
Theorem~\ref{thm:legendre_prep}, so that
$\int\abs{P_m'}\le\sqrt{2m(m+1)}$ by Cauchy--Schwarz.

\emph{The variation of $P_m'$.}  We show that
\begin{equation}
  \label{eq:var_Pm_prime}
  \calV(P_m')=\int_{-1}^{1}\abs{P_m''}\le8(m+1)^{2} .
\end{equation}
For $m\le1$ the left-hand side vanishes.  Let $m\ge2$, put $\delta=4/m^{2}\le1$,
and split $[-1,1]$ into the two end intervals of length $\delta$ and the bulk
$I_\delta=[-1+\delta,1-\delta]$.  On the end intervals \eqref{eq:Pm_second}
gives
\begin{equation*}
  2\delta\norm{P_m''}_{\infty}=\frac{(m-1)(m+1)(m+2)}{m}\le(m+1)^{2} ,
\end{equation*}
since $(m-1)(m+2)\le m(m+1)$.  In the bulk we use the Legendre equation
$(1-x^{2})P_m''-2xP_m'+m(m+1)P_m=0$ \cite[\S18.8]{DLMF}, which gives
$\abs{P_m''}\le\big(2\abs{P_m'}+m(m+1)\abs{P_m}\big)/(1-x^{2})$, together with
two classical inequalities: Bernstein's inequality
$\abs{P_m'(x)}\le m(1-x^{2})^{-1/2}$, valid for every polynomial of degree $m$
bounded by one on $[-1,1]$ \cite{BorweinErdelyi}, and
$(1-x^{2})^{1/4}\abs{P_m(x)}\le\big(2/(\pi(m+\frac12))\big)^{1/2}$
\cite[Eq.~18.14.7]{DLMF}.  Hence
\begin{align*}
  \int_{I_\delta}\abs{P_m''}
  &\le2m\int_{I_\delta}\frac{dx}{(1-x^{2})^{3/2}}\\
  &\quad+m(m+1)\Big(\frac{2}{\pi(m+\frac12)}\Big)^{1/2}
   \int_{I_\delta}\frac{dx}{(1-x^{2})^{5/4}} .
\end{align*}
The first integral equals $2(1-\delta)/\sqrt{\delta(2-\delta)}\le2\delta^{-1/2}=m$.
For the second, $1-x^{2}\ge1-\abs{x}$, so it is at most
$2\int_{0}^{1-\delta}(1-x)^{-5/4}dx\le8\delta^{-1/4}=8\sqrt{m/2}$. The bulk
therefore contributes at most
$2m^{2}+8m(m+1)\big(m/(\pi(m+\frac12))\big)^{1/2}
\le2m^{2}+(8/\sqrt\pi)\,m(m+1)$, and adding the end intervals,
$\int_{-1}^{1}\abs{P_m''}\le(3+8/\sqrt\pi)(m+1)^{2}<8(m+1)^{2}$.

\emph{The variation of $g'$.}  With \eqref{eq:variation_product},
$\calV(u)=\int\abs{u'}$ for absolutely continuous $u$, and
$\norm{P_m}_{\infty}=1$,
\begin{align}
  \label{eq:var_g}
  \mathcal V(g')&\le\mathcal V(f')+\norm{f'}_{\infty}\int\abs{P_m'}
  +\norm{f}_{\infty}\int\abs{P_m''}\nonumber\\
  &\quad+\norm{P_m'}_{\infty}\int\abs{f'}\nonumber\\
  &\le\mathcal V(f')+\Big(\sqrt{2m(m+1)}+m(m+1)\Big)\norm{f'}_{\infty}
  \nonumber\\
  &\quad+8(m+1)^{2}\norm{f}_{\infty}\nonumber\\
  &\le8(m+1)^{2}\,C_f ,
\end{align}
using \eqref{eq:var_Pm_prime}, $\int\abs{f'}\le2\norm{f'}_{\infty}$ and
$\sqrt{2m(m+1)}+m(m+1)\le8(m+1)^{2}$.  Multiplying by $m+\frac12$ gives \eqref{eq:delta_bound}, and
\eqref{eq:delta_O} follows.
\end{proof}

\begin{proof}[Proof of Theorem~\ref{thm:coefficient}]
Let $\nu\in\{1,2\}$ be the number of Hadamard-test variants to be run: $\nu=1$
for real $f$ and $\nu=2$ for complex $f$.  Since the Legendre state is
prepared exactly, the algorithm makes a single approximation, the estimation of
the overlap, and we divide the target $\varepsilon$ into two shares:
$\tfrac{15}{16}\varepsilon$ for amplitude estimation and
$\tfrac1{16}\varepsilon$ for the bias $\Delta_m$.  The latter is kept small on
purpose, because making it small costs only qubits, whereas the former is paid
in queries to $\Upsi$.  Let $V_m^{w}$ be the circuit of
Corollary~\ref{cor:weighted} and put
$G=V_m^{w\dagger}\big(\mathds{1}_{a}\otimes\Upsi\big)$.  Since
$\big(\mathds{1}_{a}\otimes\Upsi\big)\ket{0}_{a}\otimes\ket{0^{n}}
=\ket{0}_{a}\otimes\ket\psi$, \eqref{eq:Vmw} gives
\begin{equation}
  \label{eq:G_element}
  \big(\bra{0}_{a}\otimes\bra{0^{n}}\big)G
  \big(\ket{0}_{a}\otimes\ket{0^{n}}\big)=\braket{P_m^{w}}{\psi} ,
\end{equation}
a complex number of modulus at most one.  A Hadamard test on $G$ (prepare a
control qubit in $\ket{+}$, apply a controlled $G$, and apply $H$ to the
control) succeeds with probability $\tfrac12(1+\Re\braket{P_m^{w}}{\psi})$, while
inserting the phase gate $S^{\dagger}$ on the control before the final $H$
replaces the real part by the imaginary one.
Writing $\mu^{\rm re}$ and $\mu^{\rm im}$ for the two success probabilities,
\begin{align}
  \label{eq:hadamard_prob}
  2\mu^{\rm re}-1&=\Re\braket{P_m^{w}}{\psi} ,\\
  2\mu^{\rm im}-1&=\Im\braket{P_m^{w}}{\psi} ,\nonumber
\end{align}
so that the two runs together return the complex overlap.  For real $f$ the
second test is unnecessary.  No post-selection on the ancilla register is
needed in either variant.

Let $\mathcal A_{H}$ denote either Hadamard-test circuit, and estimate the
corresponding $\mu^{\bullet}$, $\bullet\in\{\rm re,\rm im\}$, by amplitude
estimation \cite[Thm.~12]{Brassard2002} applied to $\mathcal A_{H}$ with the
control qubit in $\ket{0}$ as the good outcome.  Run with $Q$ Grover
iterations, that is with $Q$ applications of $\mathcal A_{H}$ and of
$\mathcal A_{H}^{\dagger}$, it returns an estimate $\hat\mu^{\bullet}$ obeying
\begin{equation}
  \label{eq:qae_error}
  \abs{\hat\mu^{\bullet}-\mu^{\bullet}}
  \le\frac{2\pi\sqrt{\mu^{\bullet}(1-\mu^{\bullet})}}{Q}+\frac{\pi^{2}}{Q^{2}}
\end{equation}
with probability at least $8/\pi^{2}$.  We ask for
$\abs{\hat\mu^{\bullet}-\mu^{\bullet}}\le\delta$, with
\begin{equation}
  \label{eq:delta_target}
  \delta=\frac{15\varepsilon}{32\sqrt\nu\,\Lambda_m} .
\end{equation}
Since $\sqrt{\mu^{\bullet}(1-\mu^{\bullet})}\le\tfrac12$, the right-hand side of
\eqref{eq:qae_error} is at most $\pi/Q+\pi^{2}/Q^{2}$.  The two terms are not
of the same order, the second being quadratically small, so rather than giving
them equal shares we take
\begin{equation}
  \label{eq:Q_rounds}
  Q=\Big\lceil\frac{\pi}{\delta}+\pi\Big\rceil
   =\calO\Big(\frac{\Lambda_m}{\varepsilon}\Big) ,
\end{equation}
for which $\pi/Q\le\delta/(1+\delta)$ and hence
$\pi/Q+\pi^{2}/Q^{2}\le\delta(1+2\delta)/(1+\delta)^{2}\le\delta$.  In
\cite[Thm.~12]{Brassard2002} the bound \eqref{eq:qae_error} carries the
dimension of the phase register, which is $Q+1$ for $Q$ iterations, in place
of $Q$; since the bound decreases with that dimension, the form with $Q$ is
valid.  With a phase register made of qubits, $Q+1$ is rounded up to a power
of two, which keeps \eqref{eq:qae_error} and at most doubles $Q$; the explicit
counts below are for a register of dimension $Q+1$.

A single run succeeds with the fixed probability $q_0=8/\pi^{2}>\frac34$, which
we boost with the median trick \cite[Lemma~6.1]{JerrumValiantVazirani},
\cite[Lemma~1]{Montanaro2015}: for each of the $\nu$ subroutines we take the
median $\hat\mu^{\bullet}$ of $R$ independent runs, $R$ odd.  It is within
$\delta$ of $\mu^{\bullet}$ unless at most $(R-1)/2$ runs succeed, which, as
this tail decreases with the success probability, happens with probability at
most
\begin{align}
  \label{eq:R_median}
  F_R&=\sum_{j=0}^{(R-1)/2}\binom{R}{j}q_0^{\,j}(1-q_0)^{R-j}\le e^{-R\xi} ,\\
  \xi&=-\tfrac12\ln\big(4q_0(1-q_0)\big)>0.2437 ,\nonumber
\end{align}
the inequality being Chernoff's bound.  We take $R$ to be the smallest odd integer with $F_R\le\gamma/\nu$, so that
$R\le4.11\ln(\nu/\gamma)+2=\calO(\log\gamma^{-1})$; all $\nu$ medians are then
within $\delta$ with probability at least $1-\gamma$.
We output
\begin{equation}
  \label{eq:am_output}
  \hat a_m=\Lambda_m\Big[(2\hat\mu^{\rm re}-1)+i\,(2\hat\mu^{\rm im}-1)\Big] ,
\end{equation}
the imaginary part being omitted when $f$ is real.

It remains to bound the error.  Write
$\hat z=(2\hat\mu^{\rm re}-1)+i(2\hat\mu^{\rm im}-1)$ for the estimated overlap.
Substituting the output \eqref{eq:am_output} and the dictionary
\eqref{eq:dictionary},
\begin{equation}
  \label{eq:am_split}
  \hat a_m-a_m
  =\Lambda_m\Big[\hat z-\braket{P_m^{w}}{\psi}\Big]-\Delta_m ,
\end{equation}
so the discretization bias enters additively, while the estimation error
made by the algorithm enters through the bracket and is magnified by
$\Lambda_m$.

The bracket compares the quantity actually measured, $\hat z$, with the one
wanted, $\braket{P_m^{w}}{\psi}$, and by \eqref{eq:hadamard_prob} the Hadamard
tests return that very overlap, so the bracket is the estimation error alone.
For complex $f$ it is
\begin{equation}
  \label{eq:am_budget}
  \Big|\hat z-\braket{P_m^{w}}{\psi}\Big|
  =2\Big(\sum_{\bullet}\abs{\hat\mu^{\bullet}-\mu^{\bullet}}^{2}\Big)^{1/2}
  \le2\sqrt\nu\,\delta=\frac{15\varepsilon}{16\Lambda_m}
\end{equation}
by \eqref{eq:delta_target}, the real and imaginary errors adding in quadrature
rather than in modulus; for real $f$ only the first test is run, $\hat z$ is
real, and the same bound holds with $\nu=1$ because $\braket{P_m^{w}}{\psi}$ is
then real.  Inserting this into \eqref{eq:am_split}, the estimation contributes
at most $\tfrac{15}{16}\varepsilon$ and the discretization bias at most
$\tfrac1{16}\varepsilon$ by hypothesis, which is \eqref{eq:am_error}.

It remains to count.  Each amplitude-estimation run uses $Q$ applications of
$\mathcal A_{H}$ and $Q$ of $\mathcal A_{H}^{\dagger}$, besides the initial one,
and each of these contains one controlled $\Upsi$ and one controlled $V_m^{w}$;
the extra $S^{\dagger}$ costs a single gate.  With $\nu$ tests and $R$ runs per
test, \eqref{eq:Q_rounds}, \eqref{eq:delta_target} and the bound on $R$ below
\eqref{eq:R_median} give the explicit count
\begin{align}
  \label{eq:am_explicit}
  \#\Upsi&\le\nu R(2Q+1) ,\qquad
  Q=\Big\lceil\frac{32\pi\sqrt\nu\,\Lambda_m}{15\varepsilon}+\pi\Big\rceil ,
  \nonumber\\
  R&\le4.11\ln(\nu/\gamma)+2\ \text{ odd},
\end{align}
for the number $\#\Upsi$ of controlled applications of $\Upsi$, and the same
number of controlled applications of $V_m^{w}$.  With
$\Lambda_m=\Theta(\sqrt{m+1})$ from Lemma~\ref{lem:dictionary} this is
\eqref{eq:am_queries}.  Each $V_m^{w}$ costs $\calO(\sqrt{m+1})$ applications
of $U_m$ by Corollary~\ref{cor:weighted}, hence
$\calO\big((m+1)\,\varepsilon^{-1}\log\gamma^{-1}\big)$ applications of $U_m$
in all.  The rounds are applied one after another, and each contains one
controlled $\Upsi$, of depth $\calO(D_\psi)$, and one controlled $V_m^{w}$, of
depth $\calO\big((m+1)^{3/2}\log n\big)$ by Corollary~\ref{cor:weighted}, besides
single-qubit gates; multiplying by the $\calO(\Lambda_m/\varepsilon)$ rounds of
one run gives its depth, and by the $\calO(\log(1/\gamma))$ runs the total sequential depth
\eqref{eq:am_cost}.  Counting gates instead, with size $C_\psi$ for $\Upsi$
and $\calO\big(n(m+1)^{3/2}\big)$ for $V_m^{w}$, gives the number of gates
stated after the theorem.
\end{proof}

\section{Proofs for Section~\ref{sec:reconstruction}}
\label{app:proofs_1d}

\begin{proof}[Proof of Corollary~\ref{cor:trunc_degree}]
If $\calV_k=0$, then $f^{(k)}$ is constant, $f$ is a polynomial of degree at
most $k$, and $f_M=f$ for every $M\ge k$; every degree of the statement is at
least $k$ and there is nothing to prove.  Let then $\calV_k>0$ and write
$M=k+t$.  Each of the three degrees has $t\ge\lceil x\rceil$ for a number
$x>0$, so $t\ge1$, $M\ge k+1$, and the bounds of
Theorem~\ref{thm:truncation} apply.

\emph{The $2$-norm.}  By \eqref{eq:trunc_error_2},
$\norm{f-f_M}_{2}\le\calV_k\big/\big(\sqrt{\pi(k+\frac12)}\,t^{(2k+1)/2}\big)$,
which is at most $\eta$ if and only if
\begin{equation*}
  t\ge\Big(\frac{\calV_k}{\sqrt{\pi(k+\frac12)}\,\eta}\Big)^{\frac{2}{2k+1}} .
\end{equation*}
The degree $M_2(\eta)$ takes for $t$ the smallest integer with this property.

\emph{The uniform norm.}  For $k=1$, \eqref{eq:trunc_error} reads
$\norm{f-f_M}_{\infty}\le4\calV_1/\sqrt{2\pi t}$.  For $k\ge2$, the factor
under the square root is $M+1-k=t+1>t$, and each factor of the product obeys
$M-i+\frac12=t+k-i+\frac12>t$ for $i\le k-1$, so that
\begin{equation*}
  \norm{f-f_M}_{\infty}\le\frac{2\calV_k}{(k-1)\sqrt{2\pi}}\,
  t^{-\frac12}\,t^{-(k-1)} .
\end{equation*}
In both cases $\norm{f-f_M}_{\infty}\le c_k\calV_k\,(2\pi)^{-1/2}\,
t^{-(2k-1)/2}$, which is at most $\eta$ as soon as
\begin{equation*}
  t\ge\Big(\frac{c_k\calV_k}{\sqrt{2\pi}\,\eta}\Big)^{\frac{2}{2k-1}} ,
\end{equation*}
and $M_\infty(\eta)$ takes for $t$ the smallest integer with this property.

\emph{The interior case.}  Let $M\ge\max\{M_0,k\}$ and let $x_M\in[-\tau,\tau]$
be a point at which $\abs{f-f_M}$ attains its maximum.  Since
$1-x_M^{2}\ge1-\tau^{2}$, the weighted bound \eqref{eq:trunc_weighted} gives
\begin{align*}
  &\norm{f-f_M}_{\infty}\\
  &\quad=(1-x_M^{2})^{-1/4}\,(1-x_M^{2})^{1/4}\abs{f(x_M)-f_M(x_M)}\\
  &\quad\le\frac{2\calV_k}{\pi k\,(1-\tau^{2})^{1/4}}
  \prod_{j=1}^{k}\Big(M-j+\tfrac12\Big)^{-1} .
\end{align*}
Each factor of the product is $t+k-j+\frac12>t$ for $j\le k$, so the right-hand
side is at most $2\calV_k\big/\big(\pi k(1-\tau^{2})^{1/4}\big)\,t^{-k}$, which
is at most $\eta$ as soon as
\begin{equation*}
  t\ge\Big(\frac{2\,\calV_k}{\pi k\,(1-\tau^{2})^{1/4}\,\eta}\Big)^{\frac1k} .
\end{equation*}
The degree $M^{\tau}_\infty(\eta)$ satisfies this and $M\ge M_0$ at once.

\emph{Complex $f$.}  The three bounds apply to $\Re f$ and to $\Im f$, whose
Legendre projections are the real and imaginary parts of $f_M$, so
$\norm{f-f_M}_{p}\le\norm{\Re f-(\Re f)_M}_{p}+\norm{\Im f-(\Im f)_M}_{p}$
is at most $\eta$ when each term is at most $\eta/2$.  In the interior case
the hypothesis on the location of the maximum is then made for $\Re f$ and
$\Im f$ separately.
\end{proof}

\begin{proof}[Proof of Theorem~\ref{thm:truncation_analytic}]
The bound \eqref{eq:trunc_analytic_inf} and its optimality are
\cite[Thm.~2]{WangFaster2020}.  For \eqref{eq:trunc_analytic_2},
\cite[Lem.~2]{WangFaster2020} gives $\abs{a_j}\le D_\rho\,j^{1/2}\rho^{-j}$ for
$j\ge1$, so that by \eqref{eq:leg_ortho}
\begin{equation}
  \label{eq:analytic_tail}
  \norm{f-f_M}_{2}^{2}=\sum_{j>M}\frac{2\,\abs{a_j}^{2}}{2j+1}
  \le D_\rho^{2}\sum_{j>M}\rho^{-2j}
  =\frac{D_\rho^{2}\,\rho^{-2M}}{\rho^{2}-1} ,
\end{equation}
using $2j/(2j+1)\le1$.  Solving either bound for $M$ gives
\eqref{eq:trunc_degree_analytic}.  When $D_\rho/\varepsilon\ge1$, the
algebraic prefactor in \eqref{eq:trunc_analytic_inf} adds at most a
$\calO_\rho(\log(1+\log(1+D_\rho/\varepsilon)))$ term, absorbed by the
displayed degree bound; when the ratio is below one, the additive constant in
that bound covers a bounded degree.
\end{proof}

\begin{proof}[Proof of Theorem~\ref{thm:readout}]
\emph{The degrees.}  By Corollary~\ref{cor:trunc_degree}, applied to $\Re f$
and $\Im f$ at accuracy $\theta\varepsilon/2$ when $f$ is complex, each of the
degrees $M_2$, $M_\infty$ and $M^{\tau}_\infty$ of the statement satisfies
$\norm{f-f_M}_{p}\le\theta\varepsilon$ in its norm.  Their orders follow from
\eqref{eq:trunc_degree} and \eqref{eq:trunc_degree_tau} with
$\lceil x\rceil\le1+x$, the exponents of $\calV_k/\varepsilon$ being
$2/(2k+1)$, $2/(2k-1)$ and $1/k$.

\emph{The algorithm.}  Let $M$ be any degree with
$\norm{f-f_M}_{p}\le\theta\varepsilon$.  We divide the target $\varepsilon$ into
$\theta\varepsilon$ for the truncation and
$(1-\theta)\varepsilon$ for the estimation of the coefficients.  Run the algorithm of Theorem~\ref{thm:coefficient} once for
each $m=0,\dots,M$, with the per-coefficient accuracy and failure probability
\begin{equation}
  \label{eq:budget_split}
  \begin{gathered}
  \varepsilon''_m=
  \begin{dcases}
    (1-\theta)\varepsilon\,\frac{(2m+1)^{1/4}}{\sum_{l\le M}(2l+1)^{1/4}} ,
    & p=\infty ,\\
    (1-\theta)\varepsilon\sqrt{\frac{2m+1}{2M+2}} , & p=2 ,
  \end{dcases}\\
  \gamma'=\frac{\gamma}{M+1} ,
  \end{gathered}
\end{equation}
and output the estimates $\hat a_m$.  By the union bound every one of the
$M+1$ runs meets its guarantee $\abs{\hat a_m-a_m}\le\varepsilon''_m$
simultaneously with probability at least $1-\gamma$; we work on that event.
The hypothesis $\abs{\Delta_m}\le\varepsilon''_m/16$ of
Theorem~\ref{thm:coefficient} holds, by \eqref{eq:delta_bound}, as soon as
$(m+\frac12)(m+1)^{2}h^{2}C_f\le\varepsilon''_m/16$.  In
both norms the ratio of the left-hand side to $\varepsilon''_m$ grows with
$m$, so it suffices to impose the condition at $m=M$.  For $p=\infty$,
$\varepsilon''_M\ge(1-\theta)\varepsilon/(M+1)$, each term of the sum in
\eqref{eq:budget_split} being at most $(2M+1)^{1/4}$, and the condition reads
$\Ngrid=\Omega\big(M^{2}(C_f/\varepsilon)^{1/2}\big)$; for $p=2$, where $\varepsilon''_M\ge(1-\theta)\varepsilon
\sqrt{(2M+1)/(2M+2)}$, it reads
$\Ngrid=\Omega\big(M^{3/2}(C_f/\varepsilon)^{1/2}\big)$.  This is
\eqref{eq:readout_grid}; the condition
$\Ngrid\ge8(m+1)^{3/2}+1$ of Corollary~\ref{cor:weighted} is assumed for
$m=M$, hence for every $m\le M$.

The algorithm estimates the Legendre coefficients $a_m$ themselves, so that
\begin{equation}
  \label{eq:readout_split}
  \norm{f-\tilde f}_{p}
  \le\norm{f-f_M}_{p}
  +\norm{\sum_{m=0}^{M}(\hat a_m-a_m)P_m}_{p} .
\end{equation}
The first term is at most $\theta\varepsilon$ by the hypothesis on $M$.  The second is at most
$\sum_{m\le M}\abs{\hat a_m-a_m}\le\sum_{m\le M}\varepsilon''_m$ when
$p=\infty$, since $\norm{P_m}_{\infty}=1$, and at most
$\big(\sum_{m\le M}\tfrac{2}{2m+1}\,\varepsilon''^{2}_m\big)^{1/2}$ when $p=2$,
by \eqref{eq:leg_ortho}; either way it is exactly $(1-\theta)\varepsilon$ by
\eqref{eq:budget_split}.  In both norms, \eqref{eq:budget_split} is the
allocation that minimizes the query count $\sum_m\Lambda_m/\varepsilon''_m$
under this constraint, with $\Lambda_m$ replaced by its leading behavior
$\sqrt{(2m+1)/2}$.  Adding the two contributions,
$\theta\varepsilon+(1-\theta)\varepsilon$, gives $\norm{f-\tilde f}_{p}\le\varepsilon$.

For the count, Theorem~\ref{thm:coefficient} uses
$\calO\big(\Lambda_m\varepsilon''^{-1}_m\log\gamma'^{-1}\big)$ controlled
queries to $\Upsi$ for the coefficient of degree $m$, run one after another,
and the total sequential depth carries in addition the Legendre-side term
$\calO\big((m+1)^{3/2}\log n\big)$, the depth of $V_m^{w}$, per query.  The total query
count is therefore of order $\sum_{m\le M}\Lambda_m/\varepsilon''_m$, and the
Legendre-side total sequential depth of order $\sum_{m\le M}(\Lambda_m/\varepsilon''_m)\,
(m+1)^{3/2}\log n$, up to the common factor $\log\gamma'^{-1}$.  For $p=\infty$,
$\Lambda_m=\Theta(\sqrt{m+1})$ by Lemma~\ref{lem:dictionary} and
$\sum_{l\le M}(2l+1)^{1/4}=\calO(M^{5/4})$ give
$\Lambda_m/\varepsilon''_m=\calO\big((m+1)^{1/4}M^{5/4}/\varepsilon\big)$; summing
over $m\le M$ gives $\calO(M^{5/2}/\varepsilon)$ queries, and with the extra
factor $(m+1)^{3/2}\log n$ in each term, $\calO(M^{4}\log n/\varepsilon)$.  For
$p=2$, $\Lambda_m/\varepsilon''_m=\big((1-\theta)\varepsilon\big)^{-1}\sqrt{2M+2}\,
\Lambda_m/\sqrt{2m+1}=\calO(\sqrt M/\varepsilon)$ for every $m$; summing over
$m\le M$ gives $\calO(M^{3/2}/\varepsilon)$ queries, and with the extra factor
$(m+1)^{3/2}\log n$ in each term, since $\sum_{m\le M}(m+1)^{3/2}=\calO(M^{5/2})$, the
Legendre-side total sequential depth is $\calO(M^{3}\log n/\varepsilon)$.
The deepest single circuit is one amplitude-estimation run for $m=M$, with
$\calO(\Lambda_M/\varepsilon''_M)$ rounds, that is $\calO(M^{3/2}/\varepsilon)$
for $p=\infty$ and $\calO(\sqrt M/\varepsilon)$ for $p=2$, each of depth
$\calO\big(D_\psi+(M+1)^{3/2}\log n\big)$; this gives the depths stated after
the theorem.
In both norms $\log\gamma'^{-1}=\log((M+1)/\gamma)$, and the factor
$1/(1-\theta)$ is carried explicitly; this gives \eqref{eq:readout_queries}
and \eqref{eq:readout_cost}.  Because they are written with $M+1$, the counts
stay positive when $\calV_k$ is small or zero, where the degree reduces to
its base value $k$; when $\calV_k/\varepsilon\ge1$, inserting the orders of
the degrees gives the powers of $\calV_k/\varepsilon$ quoted after the
theorem.  The runs are performed
one after another on the same registers, so the qubit count is that of a single
run: the $n$-qubit register, the $\calO(n)$ ancillas of
Theorem~\ref{thm:legendre_prep}, the two extra qubits of
Corollary~\ref{cor:weighted}, the Hadamard-test control, and the phase
register of the amplitude estimation, of
$\lceil\log_2(Q_M+1)\rceil=\calO\big(\log((M+1)/\varepsilon)\big)$ qubits,
$Q_M=\calO(\Lambda_M/\varepsilon''_M)$ being the largest number of rounds in
\eqref{eq:Q_rounds}.  This is the number of ancillas in the statement.

\emph{The share $\theta$.} Nothing above uses the value of $\theta$: the
argument holds for every $\theta\in(0,1)$, and only the count depends on it.
The explicit degree grows like $(\theta\varepsilon)^{-2/(2k+1)}$ for $M_2$,
like $(\theta\varepsilon)^{-2/(2k-1)}$ for $M_\infty$ and like
$(\theta\varepsilon)^{-1/k}$ for $M^{\tau}_\infty$, and the count is of order
$M^{3/2}$, respectively $M^{5/2}$, divided by $(1-\theta)\varepsilon$. As a
function of $\theta$ its leading algebraic factor is therefore proportional to
$\theta^{-a}(1-\theta)^{-1}$, with $a=3/(2k+1)$, $5/(2k-1)$ and $5/(2k)$
respectively. Its logarithmic derivative, $-a/\theta+1/(1-\theta)$, vanishes at
$\theta=a/(1+a)$, which minimizes the leading factor and gives
\eqref{eq:theta_opt}. The logarithmic repetition overhead can shift the exact
finite-precision optimum.
\end{proof}

\begin{proof}[Proof of Corollary~\ref{cor:readout_analytic}]
The proof of Theorem~\ref{thm:readout} uses the regularity of $f$ only to fix
$M$ and through the constant $C_f$ of \eqref{eq:delta_bound}, which is finite
for an analytic $f$: every subsequent step (the budget \eqref{eq:budget_split}, the union
bound and the counting) is stated in terms
of $M$ alone, for any share $\theta$.  The degree \eqref{eq:trunc_degree_analytic}
depends on $\theta$ only through a logarithm, so every fixed share is within a
constant of the best, and we take $\theta=\tfrac13$.  Taking for $M$ the
degree \eqref{eq:trunc_degree_analytic} at accuracy $\theta\varepsilon$, which
serves both norms at once by Theorem~\ref{thm:truncation_analytic}, and leaving
the counting unchanged gives, in terms of $M=M_\rho$,
$\calO\big((M_\rho+1)^{5/2}\varepsilon^{-1}
\log((M_\rho+1)/\gamma)\big)$ and
$\calO\big((M_\rho+1)^{3/2}\varepsilon^{-1}
\log((M_\rho+1)/\gamma)\big)$ queries, and Legendre-side total sequential
depths with $(M_\rho+1)^{4}\log n$ and $(M_\rho+1)^{3}\log n$ in place of
$(M_\rho+1)^{5/2}$ and $(M_\rho+1)^{3/2}$. Inserting
$M_\rho=\calO_\rho\big(1+\log(1+D_\rho/\varepsilon)/\log\rho\big)$
gives \eqref{eq:readout_analytic} and \eqref{eq:readout_cost_analytic}.
\end{proof}

\section{Several variables: lemmas and proofs}
\label{app:proofs_multi}

\subsection{Tensor states and the residue in \texorpdfstring{$d$}{d} variables}

\begin{lemma}[Tensor Legendre states]
\label{lem:tensor_prep}
Let $\mathbf m\in\N_0^{d}$ and let
$\Ngrid\ge8(\max_\ell m_\ell+1)^{3/2}+1$.  The state
\begin{equation}
  \label{eq:tensor_state}
  \ket{P_{\mathbf m}^{w}}=\bigotimes_{\ell=1}^{d}\ket{P_{m_\ell}^{w}}
\end{equation}
has amplitude proportional to
$w_{\mathbf j}P_{\mathbf m}(\mathbf x_{\mathbf j})$ on $\ket{\mathbf j}$, with
$w_{\mathbf j}=\prod_\ell w_{j_\ell}$, and the circuits $V_{m_\ell}^{w}$ of
Corollary~\ref{cor:weighted}, applied to the $d$ registers \emph{separately},
produce it exactly and deterministically.  Register $\ell$ needs
$\calO\big(\sqrt{2m_\ell+1}\big)$ rounds of amplification, and the $d$
amplified preparations run in parallel.  The circuit therefore has depth
\begin{equation}
  \label{eq:tensor_depth}
  \calO\Big(\max_\ell\,(m_\ell+1)^{3/2}\log n\Big) ,
\end{equation}
size $\calO\big(n\sum_\ell(m_\ell+1)^{3/2}\big)$, and uses
$\calO(dn)$ ancillas.
\end{lemma}

For $\ell\in\{1,\dots,d\}$ and a point $\mathbf y\in[-1,1]^{d}$, let
\begin{equation*}
  f_{\ell,\mathbf y}(t)=f(y_1,\dots,y_{\ell-1},t,y_{\ell+1},\dots,y_d) ,
  \qquad t\in[-1,1],
\end{equation*}
be the restriction of $f$ to the line through $\mathbf y$ parallel to the
$\ell$-th axis, a function of one variable whose derivative is
$\partial_\ell f$ along that line.

\begin{lemma}[Residue in $d$ variables]
\label{lem:tensor_residue}
Suppose that the derivative $f_{\ell,\mathbf y}'$ of every restriction is of
bounded variation, in the sense of Sec.~\ref{ssec:encoding}, and that
\begin{equation}
  \label{eq:Cfd}
  \begin{aligned}
  C_{f,d}=\max_{\ell}\Big(&\sup_{\mathbf y}\norm{f_{\ell,\mathbf y}}_{\infty}
  +\sup_{\mathbf y}\norm{f_{\ell,\mathbf y}'}_{\infty}\\
  &+\sup_{\mathbf y}\calV(f_{\ell,\mathbf y}')\Big)<\infty ,
  \end{aligned}
\end{equation}
the constant $C_f$ of \eqref{eq:delta_bound} with each of its three terms
maximized separately over the lines parallel to the $\ell$-th axis.
Then the residue obeys the bound \eqref{eq:delta_tensor_bound},
\begin{equation*}
  \abs{\Delta_{\mathbf m}}\le2^{d-1}h^{2}
  \prod_{\ell=1}^{d}\Big(m_\ell+\tfrac12\Big)
  \sum_{\ell=1}^{d}(m_\ell+1)^{2}\;C_{f,d} .
\end{equation*}
\end{lemma}

The proof writes the $d$-dimensional rule as a telescoping sum of
one-dimensional ones and applies the bound of Lemma~\ref{lem:dictionary} to
each.

\begin{proof}[Proof of Lemma~\ref{lem:tensor_prep}]
By \eqref{eq:Pmw}, the amplitude of \eqref{eq:tensor_state} at
$\mathbf x_{\mathbf j}$ is $\prod_\ell w_{j_\ell}P_{m_\ell}(x_{j_\ell})
/\big(\sqrt\Ngrid\,\alpha^{w}_{m_\ell}\big)
=w_{\mathbf j}P_{\mathbf m}(\mathbf x_{\mathbf j})/
\prod_\ell\big(\sqrt\Ngrid\,\alpha^{w}_{m_\ell}\big)$.  Each factor is prepared
by the circuit $V_{m_\ell}^{w}$ of Corollary~\ref{cor:weighted} on its own
register, with $\calO\big(\sqrt{2m_\ell+1}\big)$ rounds by
\eqref{eq:alpha_w_bound}, and is left there exactly and deterministically with
its ancillas returned to $\ket0$; the joint flag, of amplitude
$\prod_\ell\alpha^{w}_{m_\ell}$, is never amplified.  The $d$ circuits act on
disjoint registers, so they commute and may be applied simultaneously, which
gives the depth as a maximum and the size as a sum.
\end{proof}

\begin{proof}[Proof of Lemma~\ref{lem:tensor_residue}]
For a function $u$ on $[-1,1]^{d}$ let $T_\ell$ and $I_\ell$ act on the
variable $x_\ell$ alone, $T_\ell$ by the trapezoidal rule
$h\sum_jw_ju(\dots,x_j,\dots)$ and $I_\ell$ by the integral over $x_\ell$.
The tensor-product trapezoidal rule is $T=T_1\cdots T_d$ and the integral is
$I=I_1\cdots I_d$, the operators acting on different variables commuting.

\emph{The dictionary.}  Let $g=fP_{\mathbf m}$.  By
\eqref{eq:multivariate_encoding} and Lemma~\ref{lem:tensor_prep},
$\braket{P^{w}_{\mathbf m}}{\psi}=h^{-d}\,T(g)\big/\big(\norm{f}_{2,\Ngrid^{d}}
\prod_\ell\sqrt\Ngrid\,\alpha^{w}_{m_\ell}\big)$, exactly as in the proof of
Lemma~\ref{lem:dictionary}.  By \eqref{eq:tensor_legendre},
\begin{align*}
  a_{\mathbf m}&=\prod_\ell\Big(m_\ell+\tfrac12\Big)
  \Big(T(g)+\big(I(g)-T(g)\big)\Big)\\
  &=\Lambda_{\mathbf m}\braket{P^{w}_{\mathbf m}}{\psi}+\Delta_{\mathbf m} ,
\end{align*}
with $\Lambda_{\mathbf m}=\prod_\ell(m_\ell+\frac12)\sqrt{h\Ngrid}\,
\alpha^{w}_{m_\ell}=\prod_\ell\Lambda_{m_\ell}$ and
\begin{equation*}
  \Delta_{\mathbf m}=\prod_\ell\Big(m_\ell+\tfrac12\Big)
  \big(I(g)-T(g)\big) ,
\end{equation*}
which is \eqref{eq:tensor_dictionary}.

\emph{Telescoping.}  For $i=0,\dots,d$ let
\begin{equation*}
  S_i=T_1\cdots T_i\,I_{i+1}\cdots I_d ,
\end{equation*}
the rule that uses the trapezoidal sum in the first $i$ variables and the
integral in the others, so that $S_0=I$ and $S_d=T$.  Consecutive rules differ
only in the factor acting on $x_\ell$,
$S_\ell-S_{\ell-1}=T_1\cdots T_{\ell-1}(T_\ell-I_\ell)I_{\ell+1}\cdots I_d$,
and the sum telescopes:
\begin{equation*}
  T(g)-I(g)=\sum_{\ell=1}^{d}\big(S_\ell(g)-S_{\ell-1}(g)\big) .
\end{equation*}
Since operators acting on different variables commute, in
$S_\ell(g)-S_{\ell-1}(g)$ we may first apply those acting on the variables
other than $x_\ell$, and $P_{m_\ell}(x_\ell)$ does not depend on them.
Therefore
\begin{equation*}
  S_\ell(g)-S_{\ell-1}(g)=T_h(F_\ell P_{m_\ell})-\int_{-1}^{1}F_\ell P_{m_\ell},
\end{equation*}
the error of the one-dimensional trapezoidal rule for the function of one
variable $F_\ell P_{m_\ell}$, where
\begin{equation}
  \label{eq:F_ell}
  \begin{aligned}
  F_\ell(t)={}&h^{\ell-1}\!\!\sum_{j_1,\dots,j_{\ell-1}}\!\!
  w_{j_1}\cdots w_{j_{\ell-1}}\\
  &\times\int_{[-1,1]^{d-\ell}}
  c_\ell(\mathbf y)\,f_{\ell,\mathbf y}(t)\;dy_{\ell+1}\cdots dy_d .
  \end{aligned}
\end{equation}
Here $\mathbf y=(x_{j_1},\dots,x_{j_{\ell-1}},0,y_{\ell+1},\dots,y_d)$, whose
$\ell$-th coordinate plays no role, $f_{\ell,\mathbf y}$ is the restriction of
Lemma~\ref{lem:tensor_residue}, and
$c_\ell(\mathbf y)=\prod_{\ell'\ne\ell}P_{m_{\ell'}}(y_{\ell'})$ satisfies
$\abs{c_\ell}\le1$, because $\abs{P_m}\le1$ on $[-1,1]$.  We abbreviate
\eqref{eq:F_ell} as $F_\ell(t)=\int c_\ell(\mathbf y)\,f_{\ell,\mathbf y}(t)\,
d\mu_\ell(\mathbf y)$, where the positive measure $\mu_\ell$ puts the weights
$hw_j$ on the grid in each of the first $\ell-1$ variables and is the Lebesgue
measure in the last $d-\ell$.  Since $h\sum_jw_j=h(\Ngrid-1)=2$ and
$\int_{-1}^{1}dt=2$, the total mass of $\mu_\ell$ is $2^{d-1}$.

\emph{The constant of $F_\ell$.}  Let $A$, $B$ and $V$ be the suprema over
$\mathbf y$ of $\norm*{f_{\ell,\mathbf y}}_{\infty}$,
$\norm*{f_{\ell,\mathbf y}'}_{\infty}$ and $\calV(f_{\ell,\mathbf y}')$, so
that $A+B+V\le C_{f,d}$ by \eqref{eq:Cfd}.  As the representative of
$f_{\ell,\mathbf y}'$ we take the right derivative
$\lim_{s\downarrow t}\big(f_{\ell,\mathbf y}(s)-f_{\ell,\mathbf y}(t)\big)/(s-t)$
(the left one at $t=1$).  It exists at every $t$ and equals the right limit of
any representative of bounded variation, so it is itself such a
representative, with no larger supremum or variation; being a limit of
difference quotients of $f$, it depends measurably on $\mathbf y$.  We bound
the supremum, the derivative and the variation of $F_\ell$ in turn.

Since $\abs{c_\ell}\le1$ and $\mu_\ell$ has total mass $2^{d-1}$, for every $t$
\begin{equation*}
  \abs{F_\ell(t)}\le\int\abs{f_{\ell,\mathbf y}(t)}\,d\mu_\ell
  \le2^{d-1}A .
\end{equation*}
Next let $G_\ell(t)=\int c_\ell(\mathbf y)\,f_{\ell,\mathbf y}'(t)\,
d\mu_\ell(\mathbf y)$.  Each $f_{\ell,\mathbf y}$ is absolutely continuous, so
$f_{\ell,\mathbf y}(t)-f_{\ell,\mathbf y}(s)=\int_s^tf_{\ell,\mathbf y}'$.
Multiplying by $c_\ell(\mathbf y)$, integrating against $\mu_\ell$ and
exchanging the two integrals by Fubini's theorem, which applies because the
integrand is bounded by $B$, gives $F_\ell(t)-F_\ell(s)=\int_s^tG_\ell$.  Hence
$F_\ell$ is absolutely continuous, $F_\ell'=G_\ell$ almost everywhere, and
$\abs{G_\ell(t)}\le2^{d-1}B$ for every $t$.  Finally, for every partition
$-1=t_0<t_1<\dots<t_r=1$,
\begin{align*}
  &\sum_{i=1}^{r}\abs{G_\ell(t_i)-G_\ell(t_{i-1})}\\
  &\quad\le\int\abs{c_\ell}\sum_{i=1}^{r}
  \abs{f_{\ell,\mathbf y}'(t_i)-f_{\ell,\mathbf y}'(t_{i-1})}\,d\mu_\ell\\
  &\quad\le\int\calV(f_{\ell,\mathbf y}')\,d\mu_\ell\le2^{d-1}V ,
\end{align*}
and the supremum over partitions gives $\calV(G_\ell)\le2^{d-1}V$.  Thus
$F_\ell'$ is of bounded variation in the sense of Sec.~\ref{ssec:encoding},
with representative $G_\ell$, and the constant $C_{F_\ell}$ of
\eqref{eq:delta_bound} for $F_\ell$ satisfies
$C_{F_\ell}\le2^{d-1}(A+B+V)\le2^{d-1}C_{f,d}$.

\emph{The one-dimensional bound.}  The proof of Lemma~\ref{lem:dictionary}
shows that $\abs{T_h(uP_m)-\int uP_m}\le h^{2}(m+1)^{2}C_u$ for
every $u$ on $[-1,1]$ with $u'$ of bounded variation, the normalization of $u$
playing no role at that stage; for $m=0$ this is the first inequality of that
proof with $\calV(u')\le C_u$.  Applied to the $\ell$-th term of the
telescoping sum, with $u=F_\ell$ and $m=m_\ell$,
\begin{equation*}
  \abs{T(g)-I(g)}\le\sum_{\ell=1}^{d}h^{2}(m_\ell+1)^{2}\,
  2^{d-1}C_{f,d} .
\end{equation*}
Multiplying by $\prod_\ell(m_\ell+\frac12)$ gives \eqref{eq:delta_tensor_bound}.
\end{proof}

\subsection{Hyperbolic cross and multivariate readout}

\begin{proof}[Proof of Lemma~\ref{lem:cross}]
\emph{The identity.}  Shen and Wang \cite{ShenWang2010} expand in the
orthonormal Jacobi polynomials, which for $\alpha=\beta=0$ are
$\sqrt{(2m+1)/2}\,P_m$, so their coefficients are
$\hat u_{\mathbf m}=a_{\mathbf m}\norm{P_{\mathbf m}}_{2}$.  For these
polynomials their factor \cite[Eqs.~(2.10) and (2.13)]{ShenWang2010} is
$\chi_{m,j}=m!\,(m+j)!/\big((m-j)!\,m!\big)=\lambda_j(m)$, and their
Eq.~(2.19), $\norm{\partial^{\mathbf k}f}_{\omega^{\mathbf k}}^{2}
=\sum_{\mathbf m}\prod_\ell\chi_{m_\ell,k_\ell}\abs{\hat u_{\mathbf m}}^{2}$,
reads $\int\abs{\partial^{\mathbf k}f}^{2}\omega^{\mathbf k}
=\sum_{\mathbf m}\abs{a_{\mathbf m}}^{2}\norm{P_{\mathbf m}}_{2}^{2}
\prod_\ell\lambda_{k_\ell}(m_\ell)$.  Summing over $\abs{\mathbf k}_\infty=k$
gives \eqref{eq:weighted_identity}; this is their Eq.~(2.40), and their space
(2.37) with $\alpha=\beta=0$ is $\calK^{k}$.

\emph{The truncation error.} For $\tau>0$, since
$\norm{f-f_{I}}_{2}^{2}=\sum_{\mathbf m\notin I}\abs{a_{\mathbf m}}^{2}
\norm{P_{\mathbf m}}_{2}^{2}$ for any index set $I$ and
$\kappa_{\mathbf m}\ge\tau$ off $\mathcal I_\tau$, \eqref{eq:weighted_identity}
gives
$\norm{f-f_{\mathcal I_\tau}}_{2}^{2}\le
\tau^{-1}\sum_{\mathbf m\notin\mathcal I_\tau}
\abs{a_{\mathbf m}}^{2}\norm{P_{\mathbf m}}_{2}^{2}\kappa_{\mathbf m}
\le\calV_{k,d}^{2}/\tau$, which is \eqref{eq:cross_error}. If $\tau=0$ and
$\calV_{k,d}=0$, the same identity forces every coefficient with
$\kappa_{\mathbf m}>0$ to vanish; hence $\mathcal I_0$ contains all possibly
nonzero coefficients and the truncation error is zero.

\emph{The containment.}  Let $M$ be as in the statement and let
$\mathbf m\notin\hc{M}$, so that $\prod_\ell\max\{1,m_\ell\}>M$.  Since
$M\ge\max\{1,k-1\}^{d}$, some $m_\ell$ is at least $k$.  Choose the
derivative index $\mathbf k$ with $k_\ell=k$ where $m_\ell\ge k$ and
$k_\ell=m_\ell$ where $m_\ell<k$; then $\abs{\mathbf k}_\infty=k$, and
$\kappa_{\mathbf m}$ is at least the corresponding term of
\eqref{eq:kappa}.  For $m\ge k$, $\lambda_k(m)$ is a product of $2k$ factors,
each at least $m-k+1\ge m/k$, so $\lambda_k(m)\ge(m/k)^{2k}$; for $m<k$,
$\lambda_m(m)=(2m)!\ge1\ge\big(\max\{1,m\}/k\big)^{2k}$.  Hence
\begin{equation*}
  \kappa_{\mathbf m}\ge k^{-2kd}\Big(\prod_\ell\max\{1,m_\ell\}\Big)^{2k}
  >k^{-2kd}M^{2k}\ge\tau ,
\end{equation*}
so $\mathbf m\notin\mathcal I_\tau$.  In particular $\mathcal I_\tau$ is
finite.

\emph{The cardinality.}  Let $N_d(M)=\abs{\hc{M}}$.  In one variable
$N_1(M)=M+1\le2M$.  For $d\ge2$, split on the last index: $m_d=0$ and $m_d=1$
both have $\max\{1,m_d\}=1$ and leave the cross of size $M$ in $d-1$
variables, and $m_d=v\ge2$ leaves the cross of size $\lfloor M/v\rfloor$, so
\begin{equation*}
  N_d(M)=2N_{d-1}(M)+\sum_{v=2}^{M}N_{d-1}\big(\lfloor M/v\rfloor\big) .
\end{equation*}
If $N_{d-1}(x)\le2x(2+\ln x)^{d-2}$ for every integer $x\ge1$, then, using
$\lfloor M/v\rfloor\le M/v$ and $\sum_{v=2}^{M}1/v\le\ln M$,
\begin{align*}
  N_d(M)&\le2M(2+\ln M)^{d-2}\Big(2+\sum_{v=2}^{M}\frac1v\Big)\\
  &\le2M(2+\ln M)^{d-1} ,
\end{align*}
which is \eqref{eq:cross_card} by induction on $d$.

\emph{One variable.}  Here $\kappa_m=\lambda_k(m)$, which vanishes for $m<k$
and increases with $m\ge k$, so the level sets are initial segments, and
$\tau=\lambda_k(M+1)>0$ for $M\ge k-1$ gives
$\mathcal I_\tau=\{0,\dots,M\}$ and \eqref{eq:weighted_tail}.
\end{proof}

\begin{proof}[Proof of Theorem~\ref{thm:multivariate}]
As in one dimension, we divide the target $\varepsilon$ into
$\theta\varepsilon$ for the truncation and $(1-\theta)\varepsilon$ for the
estimation.  Recall
$\norm{P_{\mathbf m}}_{2}^{2}=\prod_\ell2/(2m_\ell+1)$ from \eqref{eq:kappa}, and run
the algorithm of Theorem~\ref{thm:coefficient} once for every
$\mathbf m\in\mathcal I_\tau$, replacing the weighted state $\ket{P_m^{w}}$ by the
tensor state of Lemma~\ref{lem:tensor_prep}, the dictionary
\eqref{eq:dictionary} by \eqref{eq:tensor_dictionary} and $\Lambda_m$ by
$\Lambda_{\mathbf m}$, with
per-coefficient accuracy and failure probability
\begin{equation}
  \label{eq:multi_budget}
  \varepsilon''_{\mathbf m}=(1-\theta)\varepsilon\,
  \big(\abs{\mathcal I_\tau}\,\norm{P_{\mathbf m}}_{2}^{2}\big)^{-1/2} ,
  \qquad
  \gamma'=\frac{\gamma}{\abs{\mathcal I_\tau}} .
\end{equation}
Nothing in that proof uses the dimension: the Hadamard test is performed on
$G=V_{\mathbf m}^{\dagger}(\mathds{1}_a\otimes\Upsi)$ exactly as before, the
tensor state being again prepared exactly, and the error budget
\eqref{eq:am_budget} is unchanged.  Its hypothesis
$\abs{\Delta_{\mathbf m}}\le\varepsilon''_{\mathbf m}/16$ holds on all of
$\mathcal I_\tau$.  Indeed, by \eqref{eq:delta_tensor_bound} and
\eqref{eq:multi_budget} it asks for
\begin{align*}
  2^{d-1}h^{2}&\prod_\ell\sqrt{m_\ell+\tfrac12}
  \sum_\ell(m_\ell+1)^{2}\,C_{f,d}\\
  &\le\frac{(1-\theta)\varepsilon}{16}\abs{\mathcal I_\tau}^{-1/2} ,
\end{align*}
using $(m+\frac12)\sqrt{2/(2m+1)}=\sqrt{m+\frac12}$.  By
Lemma~\ref{lem:cross}, $\mathcal I_\tau\subseteq\hc{M}$, so on
$\mathcal I_\tau$ every $m_\ell\le M$ and $\prod_\ell\max\{1,m_\ell\}\le M$; with
$m+\frac12\le\frac32\max\{1,m\}$,
$\prod_\ell\sqrt{m_\ell+\frac12}\le(3/2)^{d/2}\sqrt M$ and
$\sum_\ell(m_\ell+1)^{2}\le d(M+1)^{2}$, and the condition holds under
\eqref{eq:multi_Ngrid}.  The hypothesis $\Ngrid\ge4\max\{2,d\}(M+1)^{3/2}+1$
contains the condition $\Ngrid\ge8(M+1)^{3/2}+1$ of
Lemma~\ref{lem:tensor_prep} and gives $h(M+1)^{3/2}\le1/(2d)$, which is used
below.

The two contributions to $\norm{f-\tilde f}_{2}$ are the truncation and the
estimation. If $\calV_{k,d}>0$, the first is at most
$\theta\varepsilon$ by \eqref{eq:cross_error} and the choice of $\tau$; if
$\calV_{k,d}=0$, the set $\mathcal I_0$ gives zero truncation error.  For the second, the tensor
Legendre polynomials are orthogonal, so the errors add in quadrature and
\begin{align*}
  &\Big(\sum_{\mathbf m\in\mathcal I_\tau}\norm{P_{\mathbf m}}_{2}^{2}
  \abs{\hat a_{\mathbf m}-a_{\mathbf m}}^{2}\Big)^{1/2}\\
  &\quad\le\Big(\sum_{\mathbf m\in\mathcal I_\tau}\norm{P_{\mathbf m}}_{2}^{2}
  \varepsilon''^{2}_{\mathbf m}\Big)^{1/2}=(1-\theta)\varepsilon
\end{align*}
by \eqref{eq:multi_budget}.  The two sum to $\varepsilon$.

For the count, Theorem~\ref{thm:coefficient} uses
$\calO\big(\Lambda_{\mathbf m}\varepsilon''^{-1}_{\mathbf m}\log\gamma'^{-1}\big)$
controlled queries for the coefficient $\mathbf m$.  By
\eqref{eq:multi_budget},
$\Lambda_{\mathbf m}/\varepsilon''_{\mathbf m}=\big((1-\theta)\varepsilon\big)^{-1}
\abs{\mathcal I_\tau}^{1/2}\,\Lambda_{\mathbf m}\norm{P_{\mathbf m}}_{2}$, and
$\Lambda_{\mathbf m}\norm{P_{\mathbf m}}_{2}=\prod_\ell\Lambda_{m_\ell}
\sqrt{2/(2m_\ell+1)}\le\prod_\ell\big(1+2h(m_\ell+1)^{3/2}\big)^{1/2}
\le\exp\big(dh(M+1)^{3/2}\big)\le e^{1/2}<2$ by
\eqref{eq:Lambda_asymptotics}, $\sqrt{1+2x}\le e^{x}$ and
$h(M+1)^{3/2}\le1/(2d)$: the normalization of each tensor Legendre polynomial
is compensated exactly by the norm of its basis function, and every overlap is
resolved to the same precision, of order $\varepsilon\abs{\mathcal I_\tau}^{-1/2}$.
This is also why \eqref{eq:multi_budget} is the allocation that minimizes the
count under the constraint above.  Summing over the $\abs{\mathcal I_\tau}$
coefficients and inserting $\abs{\mathcal I_\tau}\le\abs{\hc{M}}$ and
\eqref{eq:cross_card},
\begin{align}
  \label{eq:multi_count}
  &\calO\Big(\frac{\abs{\mathcal I_\tau}^{3/2}}{\varepsilon}
  \log\tfrac{\abs{\mathcal I_\tau}}{\gamma}\Big)\nonumber\\
  &\quad=\calO\Big(\frac{M^{3/2}}{\varepsilon}
  (2+\ln M)^{\frac{3(d-1)}{2}}\;
  \log\tfrac{\abs{\mathcal I_\tau}}{\gamma}\Big) ,
\end{align}
and with
$M=\max\{\lceil k^{d}(\calV_{k,d}/(\theta\varepsilon))^{1/k}\rceil,
\max\{1,k-1\}^{d}\}$ from \eqref{eq:cross_degree}, this is
\eqref{eq:multi_queries}.

The queries are made one after another.  The total sequential depth adds $D_\psi$ per query
and, on the Legendre side, the depth \eqref{eq:tensor_depth} of
$V_{\mathbf m}$ from Lemma~\ref{lem:tensor_prep}, which on $\mathcal I_\tau$ is
$\calO\big(\max_\ell(m_\ell+1)^{3/2}\log n\big)=\calO\big(M^{3/2}\log n\big)$
since every $m_\ell\le M$, which is the total sequential depth in the statement.  One
amplitude-estimation run uses $\calO\big(\abs{\mathcal I_\tau}^{1/2}\varepsilon^{-1}\big)$
of these queries, which gives the depth of a single circuit.  The $\abs{\mathcal I_\tau}$ runs are performed one after
another on the same registers, so the qubit count is that of a single run.

\emph{The share $\theta$.} As in one dimension, the proof holds for
every $\theta\in(0,1)$. In the regime
$\calV_{k,d}/(\theta\varepsilon)\ge1$, the leading algebraic count is
proportional to $\theta^{-a}(1-\theta)^{-1}$ with $a=3/(2k)$, minimized at
$\theta=a/(1+a)=3/(2k+3)$. Logarithmic factors can shift the exact
finite-precision optimum.
\end{proof}

\subsection{Analytic functions of \texorpdfstring{$d$}{d} variables}

\begin{proof}[Proof of Lemma~\ref{lem:simplex}]
\emph{The coefficients.}  For $r>1$ let $\bar\Omega_r$ be the closed region
bounded by $E_r$ and $c_r=2L(E_r)/\big(\pi\sqrt{r^{2}-1}\big)$, so that
$D_{\rho,d}=c_\rho^{d}\max_{E_\rho^{\times d}}\abs{f}$.  For a function $u$
analytic inside and on $E_r$, \cite[Lem.~2]{WangFaster2020} bounds the $k$-th
Legendre coefficient of $u$ by $\frac{c_r}{2}\max_{E_r}\abs{u}$ if $k=0$ and by
$c_r\,k^{1/2}r^{-k}\max_{E_r}\abs{u}$ if $k\ge1$, hence in both cases, since
$\frac12\le(\frac12)^{1/2}$ and $k^{1/2}\le(k+\frac12)^{1/2}$, by
\begin{equation}
  \label{eq:wang_lemma2}
  c_r\,\big(k+\tfrac12\big)^{1/2}\,r^{-k}\max_{E_r}\abs{u} .
\end{equation}
Its proof only estimates on $E_r$ the contour integral of
\cite[Lem.~1]{WangFaster2020}, which is linear in $u$, so the bound holds for
complex-valued $u$ as well.  We apply it to $f=\Re f+i\Im f$.  By hypothesis $f$
is analytic in each variable separately on the product of the open regions
bounded by $E_\rho$, and bounded there; by Osgood's lemma it is then jointly
analytic, in particular continuous.  Fix $\rho'\in(1,\rho)$, so that
$\bar\Omega_{\rho'}^{\,d}$ lies inside that product.

We integrate out one variable at a time.  For $\ell=0,\dots,d$ let
\begin{equation*}
  \begin{aligned}
  g_\ell(z_1,\dots,z_\ell)={}&\int_{[-1,1]^{d-\ell}}
  f(z_1,\dots,z_\ell,t_{\ell+1},\dots,t_d)\\
  &\times\prod_{\ell'>\ell}\Big(m_{\ell'}+\tfrac12\Big)P_{m_{\ell'}}(t_{\ell'})
  \,dt_{\ell+1}\cdots dt_d ,
  \end{aligned}
\end{equation*}
so that $g_d=f$ and $g_0=a_{\mathbf m}$.  For fixed $z_1,\dots,z_{\ell-1}$,
the number $g_{\ell-1}(z_1,\dots,z_{\ell-1})$ is the $m_\ell$-th Legendre
coefficient of the one-variable function $z_\ell\mapsto
g_\ell(z_1,\dots,z_\ell)$.  Each $g_\ell$ is continuous on
$\bar\Omega_{\rho'}^{\,\ell}$, being the integral over a compact set of a
continuous function, and it is analytic in each variable: if $\gamma$ is a
closed curve in the plane of one variable $z_{\ell'}$, Fubini's theorem allows
integrating over $\gamma$ first, that integral vanishes by Cauchy's theorem,
and Morera's theorem gives analyticity in $z_{\ell'}$.  Therefore
\eqref{eq:wang_lemma2} with $r=\rho'$ applies in the variable $z_\ell$ for
every fixed $(z_1,\dots,z_{\ell-1})\in\bar\Omega_{\rho'}^{\,\ell-1}$, and gives
\begin{equation*}
  \max_{\bar\Omega_{\rho'}^{\,\ell-1}}\abs{g_{\ell-1}}
  \le c_{\rho'}\big(m_\ell+\tfrac12\big)^{1/2}\rho'^{-m_\ell}
  \max_{\bar\Omega_{\rho'}^{\,\ell}}\abs{g_\ell} .
\end{equation*}
Chaining these $d$ inequalities from $\ell=d$ down to $\ell=1$, bounding
$\max_{\bar\Omega_{\rho'}^{\,d}}\abs{f}\le\max_{E_\rho^{\times d}}\abs{f}$ by the
maximum principle in each variable, and letting $\rho'\to\rho$ gives
\begin{equation}
  \label{eq:analytic_coeff_d}
  \abs{a_{\mathbf m}}\le D_{\rho,d}\prod_{\ell=1}^{d}\big(m_\ell+\tfrac12\big)^{1/2}
  \rho^{-m_\ell} .
\end{equation}

\emph{The truncation error.}  By \eqref{eq:analytic_coeff_d} and
\eqref{eq:leg_ortho}, the factors $(m_\ell+\frac12)$ of
$\abs{a_{\mathbf m}}^{2}$ cancel the squared norms $2/(2m_\ell+1)$ of the
Legendre polynomials exactly, and grouping the multi-indices by
$s=\abs{\mathbf m}_{1}$, of which there are $\binom{s+d-1}{d-1}$,
\begin{equation}
  \label{eq:simplex_tail}
  \norm{f-f_{\mathcal T_{T}}}_{2}^{2}
  \le D_{\rho,d}^{2}\sum_{s>T}\binom{s+d-1}{d-1}\rho^{-2s} .
\end{equation}
To bound the sum, write $s=T+1+t$ with $t\ge0$ and set $q=\rho^{-2}$.  Two
elementary facts suffice.  First, the number of multi-indices of size $a+t$
is at most the number of size $a$ times the number of size $t$, because every
multi-index of size $a+t$ is the sum of one of size $a$ and one of size $t$:
\begin{equation*}
  \binom{a+t+d-1}{d-1}\le\binom{a+d-1}{d-1}\binom{t+d-1}{d-1} .
\end{equation*}
Second, $\binom{t+d-1}{d-1}$ is the number of ways of writing $t$ as a sum of
$d$ nonnegative integers, that is, the coefficient of $q^{t}$ in
$(1+q+q^{2}+\cdots)^{d}$, so
\begin{equation*}
  \sum_{t\ge0}\binom{t+d-1}{d-1}q^{t}=(1-q)^{-d},\qquad 0\le q<1 .
\end{equation*}
With $a=T+1$, \eqref{eq:simplex_tail} becomes
\begin{equation*}
  \norm{f-f_{\mathcal T_{T}}}_{2}^{2}
  \le\frac{D_{\rho,d}^{2}}{(1-\rho^{-2})^{d}}\binom{T+d}{d-1}\rho^{-2(T+1)} .
\end{equation*}
Taking the square root and using
$\binom{T+d}{d-1}=\prod_{i=1}^{d-1}\frac{T+1+i}{i}\le(T+2)^{d-1}$, since
$T+1+i\le i(T+2)$ for $i\ge1$, gives \eqref{eq:simplex_error}.

\emph{The degree.}  Two bounds on $c_\rho$ absorb the dependence on $\rho$ of
the prefactor of \eqref{eq:simplex_error} into $D_{\rho,d}$.  The
circumference of an ellipse is at least $\pi$ times the sum of its semiaxes,
so $L(E_\rho)\ge\pi\rho$ and $c_\rho\ge2(1-\rho^{-2})^{-1/2}$; and
$1-\rho^{-2}\le2\log\rho$.  Hence
\begin{equation*}
  (1-\rho^{-2})^{-d/2}\le(c_\rho/2)^{d},\qquad
  \frac1{\log\rho}\le\frac{c_\rho^{2}}{2} .
\end{equation*}
We may assume $\max_{E_\rho^{\times d}}\abs{f}\ge2^{-d/2}\varepsilon$, since
otherwise $\norm{f-f_{\mathcal T_{T}}}_{2}\le\norm{f}_{2}
\le2^{d/2}\max_{[-1,1]^{d}}\abs{f}<\varepsilon$ for every $T$; then
$c_\rho^{d}\le2^{d/2}D_{\rho,d}/\varepsilon$.  This case split implies
$D_{\rho,d}/\varepsilon\ge2^{d/2}\ge1$ in the branch where logarithms of this
ratio are taken.  With the first bound, and
taking logarithms, \eqref{eq:simplex_error} is at most $\varepsilon$ as soon
as
\begin{equation*}
  (T+1)\log\rho\ge2\log\frac{D_{\rho,d}}{\varepsilon}
  +b\log(T+2),
\end{equation*}
with $b=(d-1)/2$.
The logarithm on the right is removed with $\log y\le y-1$ at
$y=(T+2)\log\rho/(2b)$, which gives
$b\log(T+2)\le\frac12(T+2)\log\rho+b\log(2b/\log\rho)-b$; the condition
therefore holds for every
\begin{equation*}
  T\ge\frac{2}{\log\rho}\Big(2\log\frac{D_{\rho,d}}{\varepsilon}
  +\frac{d-1}{2}\log\frac{d-1}{\log\rho}\Big),
\end{equation*}
the last term being absent when $d=1$.  Finally,
$\frac{d-1}{2}\log\frac{1}{\log\rho}\le d\log c_\rho
\le\log\frac{D_{\rho,d}}{\varepsilon}+\frac d2\log2$ by the second bound,
and $\frac{d-1}{2}\log(d-1)\le d\log d$, so the
admissible $T$ is
$\calO_\rho\big(1+(\log(1+D_{\rho,d}/\varepsilon)+d\log d)/\log\rho\big)$, which is
\eqref{eq:simplex_degree}.
\end{proof}

\begin{proof}[Proof of Corollary~\ref{cor:multivariate_analytic}]
By Lemma~\ref{lem:simplex} and the choice of $T$, the truncation contributes
at most $\theta\varepsilon$, as the hyperbolic cross does in the proof of
Theorem~\ref{thm:multivariate}.

\emph{The grid.}  The proof of Theorem~\ref{thm:multivariate} uses the
hyperbolic cross in one more place, to bound the left-hand side of the residue
condition $\abs{\Delta_{\mathbf m}}\le\varepsilon''_{\mathbf m}/16$, and there
the bound $\prod_\ell\sqrt{m_\ell+\frac12}\le(3/2)^{d/2}\sqrt M$ is specific to
the cross: on $\mathcal T_{T}$ all the $m_\ell$ may be of order $T/d$ at once.
Instead, $\sum_\ell(m_\ell+\frac12)\le T+\frac d2$ on $\mathcal T_{T}$, so the
inequality between the arithmetic and geometric means gives
\begin{equation*}
  \prod_{\ell}\sqrt{m_\ell+\tfrac12}\le\Big(\frac12+\frac Td\Big)^{d/2},
\end{equation*}
while $\sum_\ell(m_\ell+1)^{2}\le d(T+1)^{2}$ because every $m_\ell\le T$.
Inserting both bounds in the residue condition, with $\abs{\mathcal T_{T}}$ in
place of $\abs{\mathcal I_\tau}$ and $h=2/(\Ngrid-1)$, shows that the condition holds
under \eqref{eq:simplex_Ngrid}, since
$2^{d/2}(\tfrac12+T/d)^{d/4}=(2+4T/d)^{d/4}$.  The condition
$\Ngrid\ge4\max\{2,d\}(T+1)^{3/2}+1$ plays the same role as in
Theorem~\ref{thm:multivariate}, with $T$ in place of $M$: it contains the
condition of Lemma~\ref{lem:tensor_prep} and gives $h(T+1)^{3/2}\le1/(2d)$.  Taking logarithms, and using
$\log\binom{T+d}{d}\le d\log\big(e(1+T/d)\big)$, gives the stated $n$.

\emph{The count.}  The proof of Theorem~\ref{thm:multivariate} otherwise uses
the index set only through its cardinality: with the allocation
\eqref{eq:multi_budget},
$\mathcal I_\tau$ replaced by $\mathcal T_{T}$, every coefficient costs
$\calO\big(\abs{\mathcal T_{T}}^{1/2}\varepsilon^{-1}\log\gamma'^{-1}\big)$
queries, because the bound $\Lambda_{\mathbf m}\norm{P_{\mathbf m}}_{2}\le e^{1/2}$
holds on $\mathcal T_{T}$ by the same argument, every $m_\ell$ being at most
$T$.  Summing over the $\binom{T+d}{d}$ coefficients gives
\eqref{eq:multi_analytic}.  Since \eqref{eq:simplex_degree} makes $T$
logarithmic in $1/\varepsilon$, every factor besides $1/\varepsilon$ is
polylogarithmic in $1/\varepsilon$.
\end{proof}

\subsection{Joint estimation}

We use the following result, Theorem~6 of the Supplemental Material of
Ref.~\cite{Huggins2022} (Appendix~H of its arXiv version) with every norm
bound equal to one; it rests on the gradient algorithm of
Ref.~\cite[Thm.~25]{GilyenGradient}.  \emph{Let $O_1,\dots,O_K$ be Hermitian
operators with $\norm{O_j}\le1$ on the register of a state $\ket\Psi$
prepared by a unitary $U_\Psi$, and let $\delta\in(0,1)$ and
$\gamma\in(0,1)$.  There is an algorithm that outputs $\tilde o_1,\dots,\tilde
o_K$ with $\abs{\tilde o_j-\bra\Psi O_j\ket\Psi}\le\delta$ for all $j$
simultaneously, with probability at least $1-\gamma$, using
$Q=\calO\big(\sqrt K\delta^{-1}\log^{3/2}(\sqrt K/\delta)\log\log(\sqrt
K/\delta)\log(K/\gamma)\big)$ applications of $U_\Psi$ and $U_\Psi^{\dagger}$,
controlled evolutions $e^{-itO_j}$, and
$\calO\big(N_\Psi+K\log(1/\delta)+\log\log(Q/\delta)\big)$ qubits, $N_\Psi$
being the size of the register.}  Each call of its probability oracle applies
$U_\Psi$ once and the product $\prod_je^{-2ix_jO_j}$, the $x_j$ being held in
registers of $\calO(\log(1/\delta))$ qubits, under the control of one
Hadamard-test qubit \cite{Huggins2022}.

\begin{proof}[Proof of Corollary~\ref{cor:joint}]
\emph{The observables.}  Let $a$ be the ancilla register of
Corollary~\ref{cor:weighted}, taken of the size needed for $m=M$, the circuits
of smaller degree leaving the rest idle, and let
$C_m=\ket0\!\bra0_{\mathsf c}\otimes\mathds{1}+\ket1\!\bra1_{\mathsf c}\otimes
V_m^{w\dagger}$, a controlled inverse of $V_m^{w}$.  Then
$O_m^{\rm re}=C_m(X_{\mathsf c}\otimes\mathds{1})C_m^{\dagger}$ is the operator
$O_m$ of \eqref{eq:joint_obs}, and
$O_m^{\rm im}=-C_m(Y_{\mathsf c}\otimes\mathds{1})C_m^{\dagger}
=-i\ket1\!\bra0_{\mathsf c}\otimes V_m^{w\dagger}+i\ket0\!\bra1_{\mathsf
c}\otimes V_m^{w}$.  Both are Hermitian and square to the identity, so their
norm is one.  The state
$\ket\Psi=\frac1{\sqrt2}(\ket0_{\mathsf c}\ket\psi+\ket1_{\mathsf
c}\ket{0^{n}})\ket0_a$ is prepared by a Hadamard gate on $\mathsf c$ followed
by $\Upsi$ controlled on $\mathsf c$ being in $\ket0$, one controlled query.
By \eqref{eq:Vmw},
$\big(\bra0_a\bra{0^{n}}\big)V_m^{w\dagger}\big(\ket0_a\ket\psi\big)
=\braket{P_m^{w}}{\psi}=:z_m$, so
\begin{align*}
  \bra\Psi O_m^{\rm re}\ket\Psi&=\tfrac12(z_m+\bar z_m)=\Re z_m ,\\
  \bra\Psi O_m^{\rm im}\ket\Psi&=\tfrac{i}{2}(\bar z_m-z_m)=\Im z_m .
\end{align*}
We take the $K=\nu(M+1)$ operators $O_m^{\rm re}$, and $O_m^{\rm im}$ when $f$
is complex.  Since $e^{-itO_m^{\rm re}}=C_me^{-itX_{\mathsf c}}C_m^{\dagger}$
and $e^{-itO_m^{\rm im}}=C_me^{itY_{\mathsf c}}C_m^{\dagger}$, only the
single-qubit rotation in the middle has to be controlled, and in the product
$\prod_je^{-2ix_jO_j}$ the factors with the same $m$ share one $C_m$ and one
$C_m^{\dagger}$.  Each call of the probability oracle therefore applies one
controlled $V_m^{w}$ and one controlled inverse for every $m\le M$, of depth
$\calO\big((m+1)^{3/2}\log n\big)$ by Corollary~\ref{cor:weighted}, and
$\calO\big(K\log(1/\delta)\big)$ controlled rotations of $\mathsf c$, all in
sequence, of total depth
$\calO\big(\sum_{m\le M}(m+1)^{3/2}\log n+K\log(1/\delta)\big)$.

\emph{The precision.}  On the event, of probability at least $1-\gamma$, that
every estimate is within $\delta$, put
$\hat z_m=\tilde o_m^{\rm re}+i\,\tilde o_m^{\rm im}$ (only the real part for
real $f$), so that $\abs{\hat z_m-z_m}\le\sqrt\nu\,\delta$, and output
$\hat a_m=\Lambda_m\hat z_m$.  By \eqref{eq:dictionary},
$\hat a_m-a_m=\Lambda_m(\hat z_m-z_m)-\Delta_m$, and as in
\eqref{eq:readout_split}
\begin{align*}
  \norm{f-\tilde f}_{p}\le{}&\norm{f-f_M}_{p}
  +\norm{\textstyle\sum_m\Lambda_m(\hat z_m-z_m)P_m}_{p}\\
  &+\norm{\textstyle\sum_m\Delta_mP_m}_{p} .
\end{align*}
The first term is at most $\theta\eps$.  The grid hypothesis of
Theorem~\ref{thm:readout} is the one that gives
$\abs{\Delta_m}\le\eps''_m/16$ with $\eps''_m$ of \eqref{eq:budget_split}, so
the third term is at most $\sum_m\eps''_m/16=(1-\theta)\eps/16$ for $p=\infty$
and at most
$\frac1{16}\big(\sum_m\frac{2}{2m+1}\eps''^{2}_m\big)^{1/2}=(1-\theta)\eps/16$
for $p=2$.  For the second term, \eqref{eq:Lambda_asymptotics} gives
$\sum_{m\le M}\frac{2}{2m+1}\Lambda_m^{2}\le\frac32(M+1)$, and with
$\Lambda_m^{2}\le\frac34(2m+1)$ and
$\sum_{m\le M}(2m+1)^{1/2}\le\int_0^{M+1}(2x+1)^{1/2}dx\le\sqrt3\,(M+1)^{3/2}$
it gives $\sum_{m\le M}\Lambda_m\le\frac32(M+1)^{3/2}$.  The second term is
therefore at most $\sqrt\nu\,\delta\,s_p$, with
$s_2=\big(\frac32(M+1)\big)^{1/2}$ and $s_\infty=\frac32(M+1)^{3/2}$, and we
take $\delta=\frac{15}{16}(1-\theta)\eps/(\sqrt\nu\,s_p)$.  The three terms
add up to at most $\eps$.

\emph{The count.}  With these choices
$\sqrt K/\delta=\frac{16}{15}\nu\,s_p\sqrt{M+1}/((1-\theta)\eps)$, which is
$\calO\big((M+1)/((1-\theta)\eps)\big)$ for $p=2$ and
$\calO\big((M+1)^{2}/((1-\theta)\eps)\big)$ for $p=\infty$.  Every application
of $U_\Psi$ or $U_\Psi^{\dagger}$ is one controlled query to $\Upsi$ or
$\Upsi^{\dagger}$, and $\log(K/\gamma)=\calO(\log((M+1)/\gamma))$, which gives
\eqref{eq:joint_queries}.  The register of the operators holds $\mathsf c$,
the $n$-qubit register and $a$, $\calO(n)$ qubits by
Theorem~\ref{thm:legendre_prep} and Corollary~\ref{cor:weighted}, and
$K\log(1/\delta)=\calO\big((M+1)\log((M+1)/\eps)\big)$, which gives the
ancillas; inserting $\log(1/\delta)$ and
$\sum_{m\le M}(m+1)^{3/2}=\calO((M+1)^{5/2})$ in the depth per call gives the
stated depth.

\emph{Several variables.}  On $I=\mathcal I_\tau$ or $I=\mathcal T_T$ the same
construction uses the tensor circuits of Lemma~\ref{lem:tensor_prep}, each of
depth $\calO\big((M+1)^{3/2}\log n\big)$ since every $m_\ell\le M$, with
$K=\nu\abs{I}$.  The truncation contributes at most $\theta\eps$ by
Lemma~\ref{lem:cross} or Lemma~\ref{lem:simplex}.  The grid hypotheses give
$\abs{\Delta_{\mathbf m}}\le\eps''_{\mathbf m}/16$ with $\eps''_{\mathbf m}$
of \eqref{eq:multi_budget}, so the residue contributes at most
$\frac1{16}\big(\sum_{I}\norm{P_{\mathbf m}}_{2}^{2}\eps''^{2}_{\mathbf
m}\big)^{1/2}=(1-\theta)\eps/16$, and the bound
$\Lambda_{\mathbf m}\norm{P_{\mathbf m}}_{2}\le e^{1/2}$ of the proof of
Theorem~\ref{thm:multivariate} bounds the estimation term by
$\sqrt\nu\,\delta\,(e\abs{I})^{1/2}$.  With
$\delta=\frac{15}{16}(1-\theta)\eps/(e\nu\abs{I})^{1/2}$ one gets
$\sqrt K/\delta=\calO\big(\abs{I}/((1-\theta)\eps)\big)$, and the ancillas and
depth follow as in one variable.

\emph{Groups.}  For the trade-off described after the corollary, the
coefficients are split into groups of $B$, and the algorithm above is run on
each group in turn, with the same $\delta$ and with $\gamma$ divided by the
number of groups, $\lceil(M+1)/B\rceil$ or $\lceil\abs{I}/B\rceil$.  By the
union bound every estimate is within $\delta$ with probability at least
$1-\gamma$, so the error analysis is unchanged.  Each run uses
$\tO(\sqrt{\nu B}/\delta)$ queries and $\calO(\nu B\log(1/\delta))$ register
qubits, which the next run reuses; multiplying the queries by the number of
groups and inserting $\delta$ gives the counts stated in the text.
\end{proof}

\subsection{Averages}

\begin{proof}[Proof of Corollary~\ref{cor:average}]
Write $\Pi f=\bar f\otimes1$ for the orthogonal projection of
$L^{2}([-1,1]^{d})$ onto the functions of $\mathbf t$ alone.  Since
$P_0\equiv1$, the coefficients of $f$ and of $\Pi f$ coincide on $I$, and
$\norm{\bar f\otimes1}_{2}^{2}=2^{d-p}\norm{\bar f}_{2}^{2}$.  The estimation
and residue parts of the proof of Theorem~\ref{thm:multivariate} use only the
coefficients in $I$, so they hold unchanged and give
$\big(\sum_{I}\norm{P_{\mathbf0,\mathbf m}}_{2}^{2}\abs{\hat a_{\mathbf0,\mathbf m}-a_{\mathbf0,\mathbf m}}^{2}\big)^{1/2}
\le(1-\theta)\eps$, while the truncation part is applied to $\Pi f$ instead of
$f$: $\norm{\Pi f-(\Pi f)_I}_{2}=2^{(d-p)/2}\norm{\bar f-\bar f_J}_{2}\le\theta\eps$.
Hence $\norm{\Pi f-\tilde{\bar f}\otimes1}_{2}\le\eps$, and dividing by
$2^{(d-p)/2}$ gives \eqref{eq:average_error}.  The count is
\eqref{eq:am_explicit} summed over the $\abs{J}$ elements of $I$, with the
allocation \eqref{eq:multi_budget}; since
$\Lambda_{\mathbf m}\norm{P_{\mathbf m}}_{2}=1+\calO(dM^{3/2}h)$, every
coefficient takes $Q_{\mathbf m}\simeq(32\pi/15)\sqrt\nu\abs{J}^{1/2}/((1-\theta)\eps)$
rounds, and $2\cdot32\pi/15=13.4$.
\end{proof}

\section{The scaling factor of the Legendre polynomials is optimal}
\label{app:beta}

The generalized quantum eigenvalue transform of
Theorem~\ref{thm:legendre_prep} does not accept an arbitrary polynomial
bounded by one on $[-1,1]$: the bound it requires is placed on the associated
signal-processing polynomial, evaluated on the whole unit circle.  A general
polynomial must therefore first be divided by a \emph{scaling factor} $\beta$
\cite{MotlaghWiebe,Sunderhauf2023}, and since the transform is applied to the
uniform superposition, $\beta$ divides the amplitude of the flagged branch and
$\beta^{2}$ divides the success probability.  The best bound available for a
general polynomial of degree $t$ is $\beta=\calO(\log t)$
\cite{Sunderhauf2023}.  We show here that for the Legendre family the scaling
factor equals exactly $1$, its smallest possible value, so that no logarithmic
overhead is paid.

\begin{definition}[Signal-processing polynomial and scaling factor,
{\cite[Defs.~2 and 3]{LogDepthPoly}}, {\cite{Sunderhauf2023}}]
\label{def:beta}
Let $\upsilon(x)=\sum_{k=0}^{t}a_k T_k(x)$ be a degree-$t$ polynomial written
in the Chebyshev basis.  Its \emph{signal-processing polynomial} is
$\Upsilon(z)=\sum_{k=0}^{t}a_k z^{k}$, and its \emph{scaling factor} is
\begin{equation}
  \label{eq:beta_def}
  \beta(\upsilon)
  =\frac{\max_{\abs{z}=1}\abs{\Upsilon(z)}}
        {\max_{x\in[-1,1]}\abs{\upsilon(x)}} .
\end{equation}
\end{definition}

The transform implements $\upsilon(A)$ whenever
$\max_{\abs{z}=1}\abs{\Upsilon(z)}\le1$; a polynomial with $\beta>1$ can only
be implemented in the rescaled form $\upsilon/\beta$
\cite[Thm.~5]{LogDepthPoly}.

\begin{lemma}[Universal lower bound]
\label{lem:beta_ge_one}
$\beta(\upsilon)\ge1$ for every nonzero polynomial $\upsilon$.
\end{lemma}

\begin{proof}
Writing $x=\cos\theta$ and using
$T_k(\cos\theta)=\cos k\theta=\tfrac12\big(e^{ik\theta}+e^{-ik\theta}\big)$,
\begin{equation}
  \label{eq:upsilon_real_part}
  \upsilon(\cos\theta)
  =\tfrac12\big(\Upsilon(e^{i\theta})+\Upsilon(e^{-i\theta})\big),
\end{equation}
so $\abs{\upsilon(\cos\theta)}\le\max_{\abs{z}=1}\abs{\Upsilon(z)}$ for every
$\theta$.  As $\theta$ runs over $[0,\pi]$ the point $\cos\theta$ covers
$[-1,1]$, whence
$\max_{[-1,1]}\abs{\upsilon}\le\max_{\abs{z}=1}\abs{\Upsilon}$.
\end{proof}

For real $\upsilon$, Eq.~\eqref{eq:upsilon_real_part} identifies
$\upsilon(\cos\theta)$ with the real part of $\Upsilon$ on the unit circle, so
that $\Upsilon$ is the analytic completion of $\upsilon$.  In the worst case
the gap between the two sides of \eqref{eq:beta_def} is genuine and one can
only guarantee $\beta=\calO(\log t)$ \cite{Sunderhauf2023}, but particular
families do better.  The next two lemmas give a condition under which the gap
closes entirely, and show that the Legendre polynomials satisfy it.

\begin{lemma}[Nonnegative Chebyshev coefficients]
\label{lem:beta_positive}
Let $\upsilon=\sum_{k=0}^{t}a_kT_k$ be nonzero with $a_k\ge0$ for every $k$.
Then
\begin{equation}
  \label{eq:beta_positive}
  \max_{\abs{z}=1}\abs{\Upsilon(z)}
  =\max_{x\in[-1,1]}\abs{\upsilon(x)}=\upsilon(1)=\sum_{k}a_k ,
\end{equation}
and consequently $\beta(\upsilon)=1$.
\end{lemma}

\begin{proof}
For $\abs{z}=1$ the nonnegativity of the $a_k$ gives
$\abs{\Upsilon(z)}\le\sum_k a_k\abs{z}^{k}=\sum_k a_k=\Upsilon(1)$, so the
maximum over the circle is attained at $z=1$.  Since $T_k(1)=1$ for every $k$,
that value is $\sum_k a_k=\upsilon(1)$.  Therefore
\begin{equation*}
  \max_{\abs{z}=1}\abs{\Upsilon(z)}=\upsilon(1)
  \le\max_{[-1,1]}\abs{\upsilon}
  \le\max_{\abs{z}=1}\abs{\Upsilon(z)} ,
\end{equation*}
the last step by Lemma~\ref{lem:beta_ge_one}; all three quantities coincide.
\end{proof}

As a by-product, a polynomial with nonnegative Chebyshev coefficients attains
its supremum norm on $[-1,1]$ at $x=1$.  This is the fact used twice in the
proof of Lemma~\ref{lem:dictionary}, for $P_m'$ and $P_m''$ in
\eqref{eq:Pm_prime} and \eqref{eq:Pm_second}.

The Legendre--Chebyshev connection coefficients are classical, and in the form
in which fast-transform algorithms use them their positivity is explicit.  We
quote the statement rather than reproving it.

\begin{lemma}[Legendre--Chebyshev connection,
{\cite[Eq.~(2.18) and Lem.~2.6]{AlpertRokhlin1991}}]
\label{lem:leg_cheb}
For every $m\ge0$,
\begin{equation}
  \label{eq:leg_cheb}
  P_m=\sum_{\substack{k=0\\ k\equiv m\ (2)}}^{m}a^{(m)}_k\,T_k ,
  \qquad
  a^{(m)}_k=\frac{\nu_k}{\pi}\,
    g\Big(\tfrac{m-k}{2}\Big)\,g\Big(\tfrac{m+k}{2}\Big),
\end{equation}
where $g(z)=\Gamma(z+\tfrac12)/\Gamma(z+1)$, $\nu_0=1$ and $\nu_k=2$ for
$k\ge1$; the remaining coefficients vanish.  Since $g>0$ on
$[0,\infty)$, every nonvanishing Chebyshev coefficient of $P_m$ is strictly
positive.
\end{lemma}

Equation~\eqref{eq:leg_cheb} is the Legendre-to-Chebyshev connection matrix of
Alpert and Rokhlin in their normalization, which underlies their
$\calO(N\log N)$ Legendre transform and its modern descendants
\cite{Mortensen2025}; the $\Gamma$-quotient form is what makes the positivity
immediate.  Evaluating \eqref{eq:leg_cheb} at $x=1$ gives
$\sum_k a^{(m)}_k=P_m(1)=1$.

\begin{theorem}[Optimal scaling factor]
\label{thm:beta_legendre}
For every $m\ge0$,
\begin{equation}
  \label{eq:beta_legendre}
  \beta(P_m)=1 ,
\end{equation}
the smallest value permitted by Lemma~\ref{lem:beta_ge_one}.  Equivalently,
the signal-processing polynomial $\Upsilon_m$ of $P_m$ satisfies
$\max_{\abs{z}=1}\abs{\Upsilon_m(z)}=\Upsilon_m(1)=1=\norm{P_m}_{\infty}$.
\end{theorem}

\begin{proof}
By Lemma~\ref{lem:leg_cheb} the Chebyshev coefficients of $P_m$ are
nonnegative, so Lemma~\ref{lem:beta_positive} applies and gives
$\beta(P_m)=1$ together with
$\max_{\abs{z}=1}\abs{\Upsilon_m}=P_m(1)=\norm{P_m}_{\infty}=1$.
\end{proof}

With a general polynomial the flagged amplitude of
Theorem~\ref{thm:legendre_prep} would be $\alpha_m/\beta$ and the success
probability $\alpha_m^{2}/\beta^{2}$.  Relative to the bound
$\beta=\calO(\log m)$ of Ref.~\cite{Sunderhauf2023},
Theorem~\ref{thm:beta_legendre} therefore removes the factor of up to
$\calO(\log^{2}m)$ in the success probability, and of up to $\calO(\log m)$ in
the number of amplitude-amplification rounds, hence in the depth and size of
the preparation circuit, that the general bound would allow.  It does not
remove the factor $\alpha_m^{2}=\Theta(1/m)$ of \eqref{eq:alpha_m}, which is
intrinsic to the method: a block encoding of $P_m(A)$ is subnormalized by
$\norm{P_m}_{\infty}=1$, while $\norm{P_m}_{2}=\sqrt{2/(2m+1)}$, because
$\abs{P_m}$ peaks at the endpoints and is small in between.

\section{Details of the examples}
\label{app:examples}

This appendix collects the technical details behind the comparisons of
Sec.~\ref{sec:examples}: coefficient calculations, the competitors, the a
priori bounds and the models they are evaluated on, data processing, resource
accounting, and further results.

\subsection{Cosine coefficients without a grid}
\label{app:ex_cosine}

In one variable the cosine coefficients are computed by the discrete cosine
transform on uniform grids of at least $2^{16}$ points, and the counts change
by less than $1\%$ when the grid is refined sixteen-fold.  An independent
computation with a converged transform, including Euler--Maclaurin end
corrections, was repeated on the channel at $Re_\tau=182$ and the three
Couette flows of Table~\ref{tab:profiles}.  It gives cosine counts and ratios
within $0.2\%$ of the tabulated ones at $\eps\ge10^{-3}$ and within about $2\%$
at $\eps=10^{-4}$, so the converged cosine counts at $\eps=10^{-4}$ are
accurate to about $2\%$.  In two
variables the grid transform is not converged at $\eps\le10^{-3}$, and we
compute the cosine coefficients exactly instead, from the Legendre ones.  With
the cosine modes $\phi_k(x)=\cos\big(k\pi(x+1)/2\big)$ and $j_n$ the
spherical Bessel function, the
identity $\int_{-1}^{1}P_n(x)e^{\mathrm iax}\,dx=2\mathrm i^{n}j_n(a)$
\cite[\S18.17]{DLMF} gives
\begin{equation}
  \label{eq:cos_legendre}
  \int_{-1}^{1}P_n\,\phi_k\,dx=2\,j_n\big(\tfrac{k\pi}{2}\big)\,
  \cos\big(\tfrac{(k+n)\pi}{2}\big),
\end{equation}
so that the cosine coefficients are a matrix product with the converged
Legendre coefficients, and Parseval's identity gives the truncation error of
any set of modes exactly from the modes inside it.

\subsection{CDF--Chebyshev extraction}
\label{app:ex_cdf}

CDF--Chebyshev extraction estimates an integral of a shifted positive profile,
then differentiates an interpolant and takes a square root
\cite{ExponentiallyImproved,RendonSmid}.  It needs about as many nodes as QLR
needs Legendre coefficients, but the differentiation step demands much higher
precision per node, and the resulting count is
$5.2\times10^{3}$--$6.3\times10^{5}$ times that of QLR for channels and
$1.6\times10^{4}$--$7.2\times10^{5}$ times for Couette flow
(Fig.~\ref{fig:profiles}d).  The method needs a positive function.  The preconditioning shift of \cite{RendonSmid} interferes
$\ket\psi$ with the uniform state to encode $a(\psi+c)$; we take the shift
that minimizes the count, $c=0.71$ for the channel and $c=5.0$--$8.0$ for
Couette flow.  The truncation part of its error is measured with exact
samples, as for QLR, in the relative $2$-norm, and its estimation part is
asked for the sup-norm accuracy $(1-\theta)\eps/\sqrt2$ on $\psi$, each method
with its own optimal share $\theta$.  All $\calO(\cdot)$ constants of the
method are set to one, and the error amplification of its proof is kept:
differentiating the degree-$M$ interpolant of the cumulative multiplies the
node errors by $\sqrt2M^{3}$, the square root divides them by
$2\min\tilde\psi$, and undoing the shift divides them by $a$.  The shift
accounts for a factor $2.8$ of the ratio of Fig.~\ref{fig:profiles}d for the
channel and $10$--$16$ for Couette flow.  Replacing $\sqrt2M^{3}$ by the
Markov-optimal factor $M^{2}$, which any differentiation of a degree-$M$
polynomial incurs, still leaves QLR ahead by factors $190$--$3700$ for the
channel and $650$--$7900$ for Couette flow, that is, by two to four orders of
magnitude.  In two variables the nodes form a
rectangular grid of degrees $M_s$ and $M_t$ in the two coordinates $s$ and $t$
of the cross-section (Appendix~\ref{app:ex_numerics}), and the differentiation in each direction multiplies the
amplification to $2(M_sM_t)^{3}$ \cite{RendonSmid}; for the ducts the
resulting count is $2\times10^{7}$--$1.3\times10^{10}$ times that of QLR.
On the three-dimensional state the method would first have to project the
averaged registers onto the uniform state, which we do not charge.

\subsection{Skin friction from the coefficients}
\label{app:ex_wall}

The skin-friction coefficient $c_f=2\tau_w/(\rho U_b^{2})$ is not one of the
scale-free ratios of Sec.~\ref{ssec:ex_profiles}: it changes when $u$ is
replaced by $cu$, so besides the coefficients the solver must supply one
physical number.  There are two routes.

\emph{The Reynolds number of the run.}  The coefficients give the
dimensionless wall slope
$S=h(dU/dy)_w/U_b=\abs{\sum_ma_{0,0,m}P_m'(\pm1)}/a_{\mathbf 0}$, with $h$ the
half-gap.  If the run has a known bulk Reynolds number $Re_b=U_bh/\nu$ (fixed
flow rate), then $c_f=2S/Re_b$; if it has a known $Re_\tau$ (fixed pressure
gradient), then $c_f=2(S/Re_\tau)^{2}$.  No norm is needed, but the wall slope
is the badly conditioned quantity of Sec.~\ref{ssec:ex_profiles}.

\emph{The norm of the state.}  At fixed pressure gradient the momentum
balance gives $u_\tau$, so $c_f=2(u_\tau/U_b)^{2}$ needs only
$U_b=\norm{u}\,a_{\mathbf 0}$, with no derivative.  This requires $\norm{u}$
in physical units, which the readout cannot give but the solver often can: for
a solver built on a block-encoded linear system, it follows from the success
amplitude $a_\psi$ of Sec.~\ref{ssec:encoding} and the known normalizations,
at the cost of one more amplitude estimation, of order $1/\eps$ solver runs.
The relative error of $c_f$ is then twice that of $U_b$.

For Couette flow, whose walls move at $\pm U_w$ and whose bulk velocity
vanishes, the wall velocity
$U_w/\norm{u}=\sum_ma_{0,0,m}$ takes the place of $U_b$.  The cost of
$a_{\mathbf 0}$ quoted in Sec.~\ref{ssec:ex_profiles} uses $R=7$ repetitions,
because the median of five fails with probability $0.0501>\gamma$.

\subsection{A priori bounds and analytic wall-flow models}
\label{app:ex_bounds}

\paragraph{QLR.}  The standard bounds are the best of
Theorems~\ref{thm:truncation_analytic} and~\ref{thm:truncation} in one
variable, with $\rho$ and $k$ chosen to minimize the count, and the cross
\eqref{eq:cross_degree} that contains $\mathcal I_\tau$ in two.  The analytic
bound of Lemma~\ref{lem:simplex} is not used in two variables: for DNS data the
Bernstein parameter $\rho$ and the maximum of $\abs{U}$ on the polyellipse can
only be estimated from the coefficients themselves, so the resulting count
would not be a priori.  The exact bounds are the one-variable tail
\eqref{eq:weighted_tail} and the level set $\mathcal I_\tau$ of
Lemma~\ref{lem:cross}, with $\tau=\calV_{k,d}^{2}/(\theta\eps)^{2}$.  Every
smoothness order $k$ gives a valid bound, and we use the one that needs the
fewest coefficients, trying $k=1,\dots,7$ in one variable and $k=1,\dots,4$
in two (for the standard bound of Theorem~\ref{thm:truncation},
$k=1,\dots,5$).  The range is limited only by the derivatives available, so
larger $k$ could only lower the QLR counts.  On $\mathcal I_\tau$ the grid
hypothesis is adjusted to the largest degree in the set, as in
Corollary~\ref{cor:multivariate_analytic}.

\paragraph{Cosine readout.}  The cosine readout expands the profile,
normalized to $\norm{f}_2=1$, in the orthonormal cosine modes of
Appendix~\ref{app:ex_cosine}, $\phi_0=1/\sqrt2$ and
$\phi_k(x)=\cos\big(\omega_k(x+1)\big)$ with $\omega_k=k\pi/2$, and reads the
coefficients $c_k=\int_{-1}^{1}f\,\phi_k\,dx$.  Integrating by parts twice
brings a factor $1/\omega_k^{2}$ and the values of the derivative $f'$ at the
walls $x=\pm1$; the terms with $f$ and $f''$ vanish, because
$\sin\big(\omega_k(x+1)\big)$ is zero at both walls.  Repeating this three
times gives, with $f^{(j)}$ the $j$-th derivative of $f$,
\begin{equation}
  \label{eq:cos_ibp3}
  c_k=\frac{B_{1,k}}{\omega_k^{2}}-\frac{B_{3,k}}{\omega_k^{4}}
  +\frac{B_{5,k}}{\omega_k^{6}}
  -\frac{1}{\omega_k^{6}}\int_{-1}^{1}f^{(6)}\phi_k\,dx ,
\end{equation}
where $B_{j,k}=f^{(j)}(1)(-1)^{k}-f^{(j)}(-1)$ combines the $j$-th derivative
at the two walls.  Stopping after the first, second or third term and
bounding the remaining integral by $\int\abs{f''}$, $\int\abs{f^{(4)}}$ or
$\int\abs{f^{(6)}}$ gives three bounds on $\abs{c_k}$.  The first, which needs
only that $f'$ has bounded variation, is the standard bound; the exact bound
takes the smallest of the three for each $k$.  We order the modes by that
bound and keep the fewest whose bounded tail is at most $\theta\eps$.  The
leading term $B_{1,k}/\omega_k^{2}$ comes from the wall slopes: the even
extension of the profile implied by the cosine modes has a kink at each wall,
so the coefficients decay only as $k^{-2}$.  In two variables, with the modes
$\phi_i(s)\phi_j(t)$, integrating by parts twice in each variable gives
$\abs{c_{ij}}\le W/(\omega_i^{2}\omega_j^{2})$, with $W$ collecting the values
of the mixed derivatives at the corners and edges and the integral of
$\abs{\partial_s^{2}\partial_t^{2}f}$ inside the square; on the axes ($i=0$ or
$j=0$) we use the one-variable bounds of the profile averaged over the other
variable.

\paragraph{The models.}  A DNS profile is known only on the real interval, so
the guaranteed counts of the profiles are computed, for both methods, on
analytic eddy-viscosity models of the DNS profiles, whose derivatives of every
order and whose analytic continuation are available exactly.  Both models solve
the mean momentum balance: the total shear stress, viscous plus turbulent, is
known, linear in $s$ for the channel and constant for Couette flow, and the
turbulent part is described by an eddy viscosity $\nu_T$, an effective
viscosity that represents the mixing of momentum by the turbulent eddies.
Velocities are in wall units, $U^{+}=U/u_\tau$, and the coordinate is
$s=y/h-1\in[-1,1]$, with the walls at $s=\pm1$, so that a point at distance
$1+s$ from a wall lies $(1+s)Re_\tau$ viscous lengths $\nu/u_\tau$ from it.
Near each wall the eddies are suppressed over a layer of about $A$ viscous
lengths, the van Driest damping length, which both models describe with the
damping function
\begin{equation}
  \label{eq:damping}
  D(s)=\big(1-e^{-(1+s)Re_\tau/A}\big)\big(1-e^{-(1-s)Re_\tau/A}\big) ,
\end{equation}
which differs from the van Driest factor $1-e^{-(1-\abs{s})Re_\tau/A}$ of the
nearer wall by at most $e^{-Re_\tau/A}$ and, unlike it, is analytic across the
center.  We use the von K\'arm\'an constant $\kappa=0.426$ and $A=25.4$, the
values of del~\'Alamo and Jim\'enez~\cite{delAlamoJimenez2006}.  For the
channel we use the eddy viscosity of Cess in the form of Reynolds and
Tiederman~\cite{ReynoldsTiederman1967}: with
$w(s)=(\kappa Re_\tau/3)(1-s^{2})(1+2s^{2})D(s)$,
\begin{align}
  \label{eq:channel_model}
  \frac{\nu_T}{\nu}&=\frac{\sqrt{1+w^{2}}-1}{2} ,\\
  \frac{dU^{+}}{ds}&=-\frac{Re_\tau\,s}{1+\nu_T/\nu} ,
  \qquad U^{+}(-1)=0 .\nonumber
\end{align}
For plane Couette flow, whose total stress is constant, we use a van Driest
mixing length $l^{+}$~\cite{VanDriest1956}, the typical size of the eddies in
viscous lengths, with the same constants,
\begin{align}
  \label{eq:couette_model}
  l^{+}&=\frac{\kappa Re_\tau}{2}\,(1-s^{2})\,D(s) ,\\
  \frac{dU^{+}}{ds}&=\frac{2Re_\tau}{1+\sqrt{1+4(l^{+})^{2}}} ,
  \qquad U^{+}(0)=0 ,\nonumber
\end{align}
which makes the profile odd.  Both models are analytic on a neighborhood of
$[-1,1]$; their nearest singularities are the branch points of the square
roots, at about $(3.8\pm4.2\mathrm i)\,\nu/u_\tau$ from the wall.  Both are
implemented in \texttt{wall\_model.py} of the code repository~\cite{QLRcode}.  To check
that the models are fair stand-ins, we compared the measured counts of the
model and DNS profiles, at the shares of Table~\ref{tab:profiles}.  For the
channel, the cosine counts agree within $1.3\%$ at $\eps\le10^{-3}$ and $4\%$
at $\eps=10^{-2}$, because they are set by the wall slopes, which the model
reproduces; the Legendre counts of the model are $5$--$43\%$ larger than those
of the DNS, so the guaranteed QLR counts computed on it are, if anything,
pessimistic.  The Couette model is cruder: its cosine counts are $10$--$16\%$
smaller and its Legendre counts up to $35\%$ larger than the DNS ones, both in
favor of the cosine readout.  The Couette model's analytic mixing length,
which the bounds require, departs from the DNS profile by tens of percent, so its guaranteed
counts illustrate the bounds rather than certify the DNS.  For the ducts the
seminorms $\calV_{k,2}$ are taken from the DNS splines, where interpolation
noise inflates $\calV_{2,2}$ by up to $22\%$, against QLR, and $W$ is taken from
the noise-free Legendre polynomial, in favor of the cosine readout.

\paragraph{Sensitivity to the implementation.}  The guaranteed counts depend
on details that the bounds leave open, such as the damping function, the
largest order $k$, the normalization of $\calV_{k,1}$ and the treatment of the
infinite cosine tail.  An independent implementation of the models and bounds
above reproduces the profile ratios of Table~\ref{tab:guaranteed} for the exact and
parity bounds at $\eps=10^{-2}$, and gives ratios up to two times lower for the
standard bounds and at $\eps\le10^{-3}$, with QLR ahead in every case.  Every
range we quote for the profiles in the text holds for both implementations.

\subsection{Data processing and numerical protocol}
\label{app:ex_numerics}

\paragraph{DNS data and interpolation.}
The measured and oracle counts use the published DNS means without replacing
any part of the profiles by a model: Lee and Moser's channel and plane-Couette
data~\cite{LeeMoser2015,LeeMoser2018}, and Vinuesa \emph{et al.}'s
rectangular-duct data~\cite{Vinuesa2014duct,Vinuesa2018duct}.  For the profiles, the
half-gap values and slopes are reflected to the full interval (evenly for the
channel and oddly for Couette flow) and joined by cubic Hermite pieces; the
omitted Couette center value is extrapolated using $U''(0)=0$.  The source
meshes contain $64$--$768$ wall-clustered points per half gap.  For the ducts, a DNS
quadrant on meshes from $150\times150$ to $279\times384$ is reflected to the
full section, mapped to $[-1,1]^2$ by $s=y/h$ and $t=z/(\mathrm{AR}\,h)$,
with $h$ the half-height of the duct, and interpolated by quintic tensor
splines.  The Reynolds numbers quoted, $Re_\tau\approx165$--$340$, use the
friction velocity averaged over the perimeter; the database labels the cases
by their center-plane values, about $180$ and $360$.  The energy fraction
\eqref{eq:norm_fraction} is computed from the published Reynolds stress as
$\phi=\int U^{2}\big/\!\int\big(U^{2}+\overline{u'u'}\big)$: it is
$0.991$--$0.996$ for the channel, $0.987$--$0.992$ for the ducts and $0.82$,
$0.75$ and $0.66$ for Couette flow.

\paragraph{Coefficient calculation and robustness.}
Legendre coefficients are evaluated by Gauss quadrature to degree $2500$ in
one variable and to degree $200$ in $s$ and $200\,\mathrm{AR}$ in $t$ in two; the energy beyond the
retained degree is below $10^{-15}$ of the total.  The two-dimensional cosine
coefficients are obtained from the converged Legendre coefficients using
\eqref{eq:cos_legendre}.  Counts were also recomputed after retaining every
second DNS point, with the outcome reported in the table captions.  The overlap
normalization includes the energy fraction $\phi$ of the mean profile in the
three-dimensional velocity state, computed from the DNS Reynolds stresses as in
\eqref{eq:norm_fraction}.

\paragraph{Uniform-grid assumption.}
The grid of Sec.~\ref{ssec:ex_protocol} resolves the viscous sublayer, the
region within about five viscous lengths $\nu/u_\tau$ of the wall: its spacing
in these units, $\Delta y^{+}=2Re_\tau/(\Ngrid-1)$ for $\Ngrid$ grid points
across the gap, is at most about one.  The residue can ask for a finer grid:
for the channel at $Re_\tau=5186$ and $\eps=10^{-4}$ it needs $16$ qubits, a
spacing $\Delta y^{+}\approx0.16$.  These estimates use the averaged profile,
whereas the constant $C_f$ of the residue bound belongs to the instantaneous
three-dimensional field, fluctuations included; it enters the number of qubits
only logarithmically.  For a diffusive operator the condition number of the
solver grows as $h^{-2}$ on the uniform grid, a cost not included here.

\paragraph{Query accounting.}
All query counts are controlled calls to $\Upsi$, each representing one run
of the state-preparation solver.  The profiles are real, so $\nu=1$ in the
median bound.  The error budget assigns $\theta\eps$ to truncation, measured
relative to the averaged quantity, and $(1-\theta)\eps$ to coefficient
estimation in the units of the encoded state, and $R$ is the smallest odd
number of repetitions meeting the binomial-tail failure bound
\eqref{eq:R_median}.  Each method uses its own share: the numerical scan tests
$\theta\in\{0.02,0.04,\ldots,0.98\}$, and the optimum ranges from $0.08$ to
$0.54$ for QLR and from $0.44$ to $0.82$ for the cosine readout.

\paragraph{Competitor conventions.}
Neither competitor is used exactly as published, and we adapt both in their
favor.  The Chebyshev tomography of \cite{EfficientQST} is designed for data
sampled at Chebyshev nodes; on the uniform grid of the solver it computes
cosine coefficients (Sec.~\ref{ssec:prior}), which is the cosine readout we
compare with.  The Fourier space readout of
\cite{FourierReadout,Huang2025comparison} works on the uniform grid, through
the even extension for non-periodic functions, but it estimates the modes by
sampling.  We give both the Hadamard tests, amplitude-estimation constants,
median amplification and error allocation of QLR, which can only lower their
cost, so that the comparison isolates the index set: it is with the strongest
version of the published methods.  In one variable the cosine set is low-pass; in two, we choose the best
among total-degree, tensor and hyperbolic-cross shapes over 21 anisotropic
weights, and also report the oracle set that assumes the coefficients known.
CDF--Chebyshev is counted as detailed above, with its own optimal shift and
share.  For reference, real-space sampling costs $\Ngrid/\eps^2$ shots, and the
stated $\ell_2$ tomography bound is $C_T\Ngrid/\eps$ with
$C_T=12\pi(2\lceil10\ln(\Ngrid/\gamma)\rceil+1)\approx2\times10^4$
\cite{ApeldoornTomography}.  These baselines exceed the number of grid points
of the DNS considered here, up to $1.2\times10^{11}$.

\subsection{Further results}
\label{app:ex_extended_results}

\paragraph{Profiles: trends.}
The coefficient counts of Table~\ref{tab:profiles} need not grow
monotonically with $Re_\tau$, because each method optimizes its own error
share and the truncation target changes between entries.  Fourier readout
gives no benefit for the channel beyond the low-pass cosine set; for Couette
flow, whose walls move at $\pm U_w$, the periodic extension jumps by $2U_w$
where the two walls meet, so its Fourier coefficients decay
only as $\abs{k}^{-1}$ and essentially every grid mode is needed.  For the
cosine readout, the wall-slope term of \eqref{eq:cos_ibp3} leaves, after the
first $K$ modes, a truncation tail of order
$\abs{U'(\pm1)}K^{-3/2}/\norm{U}_2$.  Since the slope in outer
units scales as $Re_\tau$ while $\norm{U}_2$ grows only logarithmically, this
predicts $K\propto(Re_\tau/\eps)^{2/3}$ up to logarithms.  The measured cosine
count grows as $Re_\tau^{0.55\text{--}0.58}$ for channels and
$Re_\tau^{0.75\text{--}0.84}$ for Couette flow, and by about $10^{0.66}$ per
decade in accuracy.  For QLR, a singularity at distance $\delta$ from an
endpoint limits the Bernstein ellipse to $\rho-1=\calO(\sqrt\delta)$; with the
singularities of the models (Appendix~\ref{app:ex_bounds}) this gives
$\rho-1\approx1.4\,Re_\tau^{-1/2}$ and asymptotically
$M\propto Re_\tau^{1/2}\ln(1/\eps)$.  The measured Legendre count grows more
slowly, as $Re_\tau^{0.2\text{--}0.5}$, because the outer profile still
contributes.  The query ratio is therefore asymptotically of order
$Re_\tau^{1/4}$ and nearly $\eps^{-1}$; the measured exponents at
$\eps=10^{-3}$ are $0.36$ for the channel and $0.55$ for Couette flow, with a
factor $3.6$--$8.2$ per decade of accuracy.

\paragraph{Ducts: trends.}
For $\eps\le10^{-3}$, doubling $Re_\tau$ multiplies the advantage of QLR by
$1.4$--$1.9$ in the ducts, against $1.1$--$1.5$ for the profiles: the measured
Legendre-simplex counts grow approximately as $Re_\tau^{0.6\text{--}0.9}$ and
the cosine-cross counts as $Re_\tau^{1.1\text{--}1.4}$, both estimated from
the two Reynolds numbers of each aspect ratio.  At $\eps=10^{-2}$ the optimal
shares leave the cosine count nearly flat or even decreasing; in the duct of
aspect ratio $3$ the advantage then falls from $123$ to $43$, because the
higher-Reynolds cosine case has an unusually large optimal share,
$\theta=0.72$.  With oracle index sets for both methods the cosine readout
still costs $60$--$1800$ times more, and Fourier readout needs $2.3$--$3.7$
times as many modes as the cosine one, even in the oracle comparison, because
its periodic extension is continuous but kinked at each wall.

\paragraph{Anisotropic index sets.}
In the duct of aspect ratio $3$ the wall layers at the short walls are three
times thinner in the mapped variable $t$, which suggests the weighted simplex
$\{m_s+m_t/w\le T\}$.  The naive weight $w=3$ costs $1.2$--$1.3$ times more
queries than the isotropic simplex for $\eps\ge10^{-3}$ and slightly fewer at
$\eps=10^{-4}$.  The best weight is about $w=1.7$, because the thin layers
occur only near the two short walls, and it saves a factor $1.2$--$1.7$ in
queries.  The cosine readout, offered the same weighted shapes, preferred the
hyperbolic cross.

\paragraph{Tightness of the guaranteed counts.}
For the profiles, the standard bounds of
Theorems~\ref{thm:truncation_analytic} and~\ref{thm:truncation} need
$2.4$--$10$ times as many QLR coefficients as the exact weighted tail
\eqref{eq:weighted_tail}, which is within a factor $1.2$--$1.7$ of the
measured count.  The cosine guarantee is within $0.9$--$2.5$ of the oracle
count of the DNS profile; the values below one occur for Couette flow at
$\eps=10^{-4}$, where the model departs most from the DNS
(Appendix~\ref{app:ex_bounds}).  For the ducts both guarantees are looser:
they exceed the measured QLR count by factors $3.4$--$10$ and the cosine
oracle count by $26$--$58$, and in eight of the twelve cases the guaranteed
advantage is larger than the measured one.

\end{document}